\documentclass[pre, twocolumn,floats,aps, superscriptaddress,nofootinbib,floatfix,showkeys]{revtex4-2}
\usepackage{natbib}
\usepackage{times} 
\usepackage{amssymb,amsmath}
\usepackage{csquotes}
\usepackage{physics}
\usepackage{bm}
\usepackage{nicefrac}
\usepackage{mathtools}
\usepackage{setspace}
\usepackage{booktabs}
\usepackage{upgreek}
\usepackage[per-mode=fraction]{siunitx}
\usepackage{dsfont}
\usepackage{xcolor}
\usepackage{enumitem}

\usepackage[pdftex]{epstopdf}
\usepackage[pdftex]{graphicx}
\usepackage{hyperref}
\hypersetup{pdftitle={Manuscript on } %ADAPT TEXT 
    pdfauthor={Florian Voss},  %ADAPT TEXT 
pdfproducer={lateX},
pdfview=FitV,       % FitH
pdfstartview=FitB,
linkcolor=blue,     % links to same page
citecolor=blue,     % citations
urlcolor=blue,      % links to URLs
breaklinks=true,    % links may be split onto 2 lines
colorlinks=true,
citebordercolor=0 0 0,  % color for \cite
filebordercolor=0 0 0,
linkbordercolor=0 0 0,
menubordercolor=0 0 0,
urlbordercolor=0 0 0,
pdfhighlight=/I,
pdfborder=0 0 0,   % no box around links
bookmarksopen=true,
bookmarksnumbered=true
}
\DeclareGraphicsExtensions{.jpg, .pdf, .tif, .png}
\usepackage[normalem]{ulem}
\newcommand{\subref}[2]{\hyperref[#1]{\ref{#1}#2}}

\newcommand{\vecg}[1]{\boldsymbol{#1}}

\newcommand{\tensg}[1]{\boldsymbol{\underline{#1}}}

\usepackage{booktabs}
\usepackage{multirow}
\makeatletter
\renewcommand{\p@subsection}{}
\renewcommand{\p@subsubsection}{}
\renewcommand{\@seccntformat}[1]{\csname the#1\endcsname\quad}
\makeatother

\newcommand{\leftromanlabel}[1]{\makebox[2em][l]{(#1)}}

\newcommand{\diff}{\mathrm{d}}
\newcommand{\nab}{\vec{\nabla}}
\newcommand{\kbt}{k_\mathrm{B}T}
\newcommand{\funcd}[2]{\frac{\delta #1}{\delta #2}}
\newcommand{\mrm}[1]{\mathrm{#1}}

\newcommand{\xt}{(\vec{x},t)}
\renewcommand{\div}{\nab\cdot}
\newcommand{\ddt}{\diff_t}
\begin{document}
\count\footins = 1000 % fixes behavior with long footnotes

\title{From Marangoni swimmers to chemically fueled gels: Nonequilibrium thermodynamics of open chemomechanical systems}

\author{Florian Voss}
\email{f\_voss09@uni-muenster.de}
\thanks{ORCID ID: 0009-0003-9679-035X}
\affiliation{Institute of Theoretical Physics, University of M\"unster, Wilhelm-Klemm-Str.\ 9, 48149 M\"unster, Germany}

\author{Uwe Thiele}
\email{u.thiele@uni-muenster.de}
\homepage{http://www.uwethiele.de}
\thanks{ORCID ID: 0000-0001-7989-9271}
\affiliation{Institute of Theoretical Physics, University of M\"unster, Wilhelm-Klemm-Str.\ 9, 48149 M\"unster, Germany}
\affiliation{Center for Data Science and Complexity (CDSC), University of M\"unster, Corrensstr.\ 2, 48149 M\"unster, Germany}

\begin{abstract}
We present a nonequilibrium thermodynamics framework for general open chemomechanical systems as commonly encountered in living and active matter. Leveraging Onsager's variational principle, we show how to obtain deterministic thermodynamically consistent continuum descriptions of systems comprising local detailed balanced chemical reactions and various mechanical effects such as hydrodynamic flows, surface tension and capillarity, and elasticity. We discuss how nonequilibrium driving can be incorporated via constraints in the variational formulation and apply this to general chemostatted chemomechanical systems. We then derive a corresponding formulation of the second law of thermodynamics, including an identification of the proper thermodynamic potential in the open setting, the entropy production rate, and the chemostat work rates which are in turn linked to the chemical reaction network topology. We thereby generalize analogous insights gained for open chemical reaction networks (in well-mixed reactors) to broad classes of systems with coupled chemical and mechanical degrees of freedom. We apply our framework to thick liquid films covered by insoluble reactive surfactants, Marangoni-driven microswimmers, as well as chemically fueled reactive poroelastic gels. We derive the governing equations and provide select illustrative numerical simulations for each example.
\end{abstract}

\maketitle

\section{Introduction}
Living and active matter comprises systems that are continuously kept away from thermodynamic equilibrium and can thereby exhibit rich dynamical behavior \cite{VrLC2026rmp}. Classical examples range from individual molecular motors \cite{JAP1997rmp} to active nematics and gels \cite{JKPJ2007pr,DIYS2018nc}, living cells \cite{FKLW2019rmp}, and colonies of bacteria, flocks of birds, or other ensembles of self-propelled agents \cite{ToTR2005ap,MJRL2013rmp}. By now, a myriad of intriguing emerging phenomena have been reported and studied,~e.g., flocking transitions \cite{VCBC1995prl,ToTu1995prl}, topological defect dynamics in active materials \cite{KJJP2004prl,GBMM2013prl, Pism2013pre,ThGY2014epl}, active turbulence \cite{DCCG2004prl, WDHD2012pnasusa,DHDW2013prl}, motility-induced phase separation \cite{CaTa2015arcmp} and nonreciprocal interactions \cite{AgGo2019prl,SaAG2020prx,FrWT2021pre, FrTh2023prl, BrMa2024prx,GLFT2025prl}. A key property of such systems is the \textit{local} injection of energy without breaking global symmetries, as opposed to (symmetry-breaking) nonequilibrium driving via boundaries (e.g., as in Taylor-Couette flow). Usually, such local driving is related to chemical reactions, for example, in living systems energy is commonly provided via ATP hydrolysis \cite{FKLW2019rmp}. For genuine nonequilibrium driving, some of the reacting species must be continuously supplied and removed by chemical reservoirs (chemostats),~i.e., living and active systems are always \textit{open}. Their complex dynamical behavior is then facilitated by a coupling of the chemical degrees of freedom (e.g. local concentrations) to mechanical properties such as elastic stresses and interfacial tensions \cite{KhSa2023e,RaEB2014po,Mich2023arfm,MKHB2016arcmp,VoTh2025prf, VoTh2026arxiv},~i.e., there is normally a form of \textit{chemomechanical coupling}. In theoretical descriptions, such coupling and the injection of energy are often assumed to exist at a lower microscopic level which is  incorporated only phenomenologically,~e.g., by the introduction of an active stress \cite{DIYS2018nc, KhSa2023e,RaEB2014po, LoEL2020sm,StJT2022sm}, an intrinsic self-propulsion force \cite{VCBC1995prl, ToTu1995prl,WDHD2012pnasusa,CoEL2016el,LoEL2020sm} or nonreciprocal interaction terms \cite{AgGo2019prl,SaAG2020prx}. In some cases, such phenomenological choices can be justified by coarse-graining techniques \cite{CaTa2013el,FrTh2023prl,BeRS2025prx,BlTG2026sp}.

Recently, interest has shifted toward obtaining a more comprehensive understanding of the dissipation and energetic cost that is associated with such forms of nonequilibrium driving,~e.g., focusing on structures of the entropy production rate \cite{FNCT2016prl,NFTW2017prx,MaKD2017prl, MFTC2021prx}, bridging dissipation across scales \cite{BeRS2025prx}, and identifying thermodynamic constraints on active dynamics \cite{QiRe2005prl,BaSe2015prl,GHPE2016prl,PeRE2019nc,LiDB2024prl,LiDB2026prx}. Specifically for (deterministic) open chemical reaction networks, corresponding to chemostatted well-mixed reactors, much progress has been made in this regard. In particular, a rather detailed understanding of the connection between, inter alia, the nonequilibrium driving associated with the chemostats, the (broken) chemical conservation laws and the topology of the reaction network has emerged \cite{HoJa1972arma,QiBe2005bc,PoEs2014jcp,RaEs2016prx,RaEs2018njp,Feinberg2019}. Some of these results have also been extended to open nonideal reaction-diffusion systems (e.g., where species may phase separate) \cite{FaRE2018prl,AvFE2019tjcp,APFE2021jcp, AAFE2023prl, AAFE2024jcp}. However, on a continuum level, there are only comparatively limited results for open systems that feature both chemical reactions \textit{and} mechanical effects beyond diffusion,~e.g., hydrodynamic advection, capillarity and surface tension effects, and different forms of elasticity. In some special cases, corresponding theoretical descriptions can be cast into the form of a \enquote{generalized} reaction-diffusion system \cite{VoTh2025prf, VoTh2026arxiv, NiVT2026epjst} and frameworks such as Ref.~\cite{AAFE2024jcp} apply. Yet, it is an open issue if and to which degree thermodynamic statements that apply to open chemical reaction networks can be transferred to general open chemomechanical systems as often encountered in living and active matter.

A central issue in the endeavor of passing from open chemical reaction networks in well-mixed reactors to spatially extended systems that also feature other complex dissipative processes lies already in the formulation of the passive dynamics,~i.e., the description of the closed system. In particular, identifying an appropriate thermodynamic potential (e.g., a free energy) and the corresponding entropy production rate of the system are nontrivial tasks if one is simply presented with a set of dynamic equations. This is further complicated by the presence of boundaries or interfaces and, in the active case, by the presence of nonequilibrium driving which should be distinguished from entropy production. Therefore, it would be preferable to obtain dynamical descriptions of closed, intricately coupled chemomechanical systems from a general framework that enables the correct identification of a free energy and the entropy production rate without much additional effort. In a second step, one may then include the open exchange with chemostats or other forms of external work as a source of nonequilibrium driving. On the deterministic continuum level, there are several such frameworks,~e.g., standard linear nonequilibrium thermodynamics  close to thermodynamic equilibrium \cite{GrootMazur1984}, the GENERIC framework \cite{GrOe1997pre,OeGr1997pre, Oettinger2005}, irreversible port-Hamiltonian systems \cite{RaMS2013ces}, and generalized gradient flows \cite{MiPR2014pa,Pele2014arxiv,MiRP2016jnt}. The latter are directly related to what is known in the physics literature as \enquote{Onsager's variational principle} (OVP) \cite{Onsa1931pr,OnMa1953pr,Doi2011jpcm} and can be seen as providing the irreversible part of GENERIC for quite general dynamics, possibly far from equilibrium \cite{Grme2018jpc}. That is, it corresponds to the overdamped limit where inertia is negligible. Historically, as first noted by Onsager \cite{Onsa1931pr}, OVP is based on the observation that the dynamic equations of linear nonequilibrium thermodynamics can be obtained from the minimization of a so-called Rayleighian $R = \ddt{F}+\Phi$ which is constructed directly from the time derivative of the free energy $\ddt{F}$ (or some other appropriate thermodynamic potential) and a dissipation potential $\Phi$. Under certain assumptions on $\ddt{F}$ and $\Phi$ (details are given further below), the second law is then automatically fulfilled for the resulting dynamic equations, and an identification of the entropy production in terms of $\Phi$ is also possible. This approach was later generalized to irreversible dynamics beyond the linear regime \cite{Gyarmati1970, MiRP2016jnt}, as normally required for a thermodynamically consistent description of chemical reactions \cite{GrootMazur1984}. We remark that from the perspective of statistical physics, OVP is justified by its relation to large-deviation principles and yields the corresponding most likely time evolution of an underlying stochastic process with detailed balance \cite{OnMa1953pr,MaNe2008epl, MiPR2014pa}. OVP has emerged as a useful modeling tool to derive deterministic dynamic equations  that are automatically thermodynamically consistent. It has been applied,~e.g., to reaction-diffusion dynamics \cite{Miel2011n}, Stokes flows and contact line motion at low Reynolds numbers \cite{QiWS2006jfm, Pesc2018pf}, thin-film flows of binary mixtures \cite{XuTQ2015jpcm}, lipid membranes \cite{ToWA2019njp,ToMA2019jfm}, viscoelastic fluids and nematic materials \cite{QYZZ2026cpb, MTVA2025njp}, and polymer gels \cite{Doi2009jpsj, Doi2011jpcm}.

Our present aim is to provide a framework based on OVP that allows for a thermodynamically consistent description of general open chemomechanical systems in a similar manner as established for open chemical reaction networks in well-mixed reactors and open nonideal reaction-diffusion systems, see Refs.~\cite{RaEs2016prx, APFE2021jcp, AAFE2024jcp}. Typically, this comprises systems in contact with chemostats, with some chemical reactions taking place, and where various other (usually mechanical) effects are present,~e.g., hydrodynamic advection, dynamic deformable boundaries (e.g., a liquid-gas or liquid-liquid interface), surface tension effects, and (poro-)elasticity. Of course, particularly interesting scenarios arise when chemomechanical coupling is present, either via energetic couplings (e.g., when an elastic free energy depends on the chemical concentrations) or via dynamic effects (e.g., because the chemical species are advected with a hydrodynamic flow) or, very often, both. Further, chemical reactions need not be restricted to bulk phases and may also occur between several species adsorbed on an interface, or they may represent a bulk-surface transfer. For such systems, we are interested in generalizing (parts of) the relations between the nonequilibrium driving via the chemostats, the conservation laws of the closed and open system, and the reaction network topology, as established for open chemical reaction networks. This includes insight into what the appropriate thermodynamic potential is, when an open system is driven out of equilibrium and when it is not, and a quantification of the entropy production and the chemical work performed by the chemostats (i.e., the source of nonequilibrium driving). For many of these points, we shall see that while the additional complexity due to mechanical effects presents a technical hurdle, many of the underlying physical concepts recognized for open chemical reaction networks remain the same.

The structure of this work is as follows. At the beginning of Section \ref{sec:OVP} we review Onsager's variational principle. In Section \ref{sec:first_examples}, we derive a few well-established thermodynamically consistent models via OVP to illustrate the basic procedure. This includes a description of closed reaction-diffusion dynamics with local detailed balance,~i.e., beyond the regime of linear nonequilibrium thermodynamics. In Sections \ref{sec:general_recipe} and \ref{sec:proof}, we then provide a general formulation of OVP for isothermal closed systems. We show that under certain conditions, it yields thermodynamically consistent dynamic equations where the appropriate thermodynamic potential is a Lyapunov functional, reflecting the second law of thermodynamics. In Sections \ref{sec:broken_OVP} and \ref{sec:proof_w_constraints}, we turn to systems that are driven away from thermodynamic equilibrium (usually, by virtue of being open) and show how nonequilibrium driving can be incorporated in OVP via \textit{constrained minimization},~i.e., via Lagrange multipliers.  Building on this, in Section \ref{sec:chemostats_RD} we illustrate for reaction-diffusion systems how chemostatting can be realized via constraints and in this way use OVP recover results from Ref.~\cite{AAFE2024jcp}. In Section \ref{sec:chemostats_general}, we then extend our approach to general classes of chemostatted open systems (possibly including a variety of mechanical effects) and provide, in particular, a statement of the second law of thermodynamics valid for the open setting. This includes an identification of the entropy production and work rates, and links this to the broken and unbroken chemical conservation laws of the open system (which are in turn related to the reaction network topology). To this end, we heavily draw on concepts introduced in Refs.~\cite{PoEs2014jcp,RaEs2016prx,APFE2021jcp, AAFE2024jcp}, and the results of Section \ref{sec:chemostats_general} should be seen as a (partial) extension to more general classes of open reactive systems. In Section \ref{sec:applications}, we then apply our results to various chemomechanical systems such as liquid films covered by chemostatted reactive insoluble surfactants, Marangoni-driven microswimmers, and chemostatted poroelastic gels. In each case, we derive the governing equations, show that the general results from Section \ref{sec:chemostats_general} apply, and indicate how nonequilibrium driving connects to the choice of chemostatted species and the broken chemical conservation laws. We illustrate our results with direct numerical simulations for the respective open settings. In Section \ref{sec:conclusion}, we recapitulate our main results and give an outlook on possible extensions and future work.

\section{Onsager's variational principle}\label{sec:OVP}

In this section, we review a common formulation of Onsager's variational principle, show how constraints can encode nonequilibrium driving and then apply this to the description of general chemostatted open systems. We begin with a few examples to illustrate the basic procedure of OVP and then provide a rigorous general formulation afterwards. Before we proceed, a remark regarding terminology is in order. As also stated below, each of the following examples is a \textit{gradient dynamics} on a corresponding free energy functional. By this we mean, loosely speaking, dynamical models where the derivatives of a free energy (or some other lower-bounded functional) enter the dynamic equations directly as \enquote{driving forces}, possibly in a nonlinear manner, in a way that ensures that this functional is a Lyapunov functional. For a sharper notion, we refer to the definition of generalized gradient flows in Refs.~\cite{MiPR2014pa, MiRP2016jnt}.

We remark that most of the contents of Sections \ref{sec:first_examples} to \ref{sec:proof_w_constraints} are well-established. However, we believe that a self-contained coherent reiteration of the underlying arguments and results is conducive to the overall aim of this work. For other general treatments of OVP, we refer to Refs.~\cite{Doi2011jpcm,Gyarmati1970}. For details on the directly related generalized gradient flows, see Refs.~\cite{MiPR2014pa,MiRP2016jnt, Pele2014arxiv}. A brief discussion on the absence of work associated with \textit{(homogeneous) linear} constraints in OVP is given in Refs.~\citep{ArroyoWalaniTorresKaurin2017, MTVA2025njp}, also see Ref.~\cite{Gyarmati1970}. For a different approach of incorporating nonequilibrium driving directly into the without constraints, see Ref.~\cite{WaQX2021sm}. To our knowledge, a detailed discussion of the external work associated with enforcing constraints, as presented in Section \ref{sec:proof_w_constraints}, has not yet been given in the context of OVP.

\subsection{Motivating examples} \label{sec:first_examples}
\subsubsection{Simple diffusion}\label{sec:simple_diffusion}
As a first simple example, we consider the diffusion equation
\begin{equation}
\partial_t c = D \nab^2 c, \label{eq:simple_diffusion}
\end{equation}
where $c(\vec{x},t)$ is some chemical concentration profile (particles per unit volume) in space $\vec{x}$ and time $t$, $D>0$ is a diffusion constant and $\nab$ is the spatial gradient operator. We denote by $\partial_t\equiv \frac{\partial}{\partial t}$ the partial derivative with respect to time. Eq.~(\ref{eq:simple_diffusion}) can be recast into the form
\begin{equation}
\partial_t c  = \nab\cdot\left(\frac{Dc}{\kbt}\nab\funcd{F}{c}\right), \label{eq:simple_diffusion_gd}
\end{equation}
where the dot denotes the scalar product in position space, $\kbt$ is the thermal energy and $\funcd{F}{c}$ is the functional derivative of the free energy $F$ with respect to $c$. The free energy is given by
\begin{equation}
F\left[c\right]=\int_\Omega \kbt c\left(\ln \frac{c}{c_0}- 1 \right)\diff V, 
\end{equation}
with the reference concentration $c_0$ on the static (i.e., time-independent) spatial domain $\Omega$. In the following, we assume no-flux boundary conditions on the domain boundary $\partial\Omega$. Using the chain rule of variational calculus, we obtain
\begin{equation}
\begin{aligned}
\ddt{F}[c] &= \int_\Omega \funcd{F}{c}\partial_t c\:\diff V \\
&= -\int_\Omega \frac{Dc}{\kbt} \left(\nab \funcd{F}{c}\right)\cdot\left(\nab\funcd{F}{c}\right)\diff V \\
&\leq 0, \end{aligned}\label{eq:Fdot_diff}
\end{equation}
where $\ddt \equiv \frac{\diff}{\diff t}$ denotes the total derivative with respect to time. In the second line we have used Eq.~(\ref{eq:simple_diffusion_gd}), partial integration and no-flux boundary conditions. The final inequality follows from $D>0$, where equality holds only at $\nab \funcd{F}{c}=0$,~i.e., at thermodynamic equilibrium. Therefore, the structure of Eq.~(\ref{eq:simple_diffusion_gd}) directly accounts for the second law of thermodynamics and the free energy $F$ is a Lyapunov functional, if it is bounded from below (we shall always assume this in the following). 

As noted by Onsager \cite{Onsa1931pr}, the general form of the dynamic equations of linear nonequilibrium thermodynamics can also be derived from a variational principle. It corresponds to the minimization of the Rayleighian
\begin{equation}
R = \ddt{F}+\Phi, \label{eq:rayleighian}
\end{equation}
with respect to the thermodynamic fluxes that occur in the system, where $\Phi$ is a so-called dissipation potential that is a functional of the thermodynamic fluxes. We note that in Eq.~(\ref{eq:rayleighian}) also $\ddt{F}$ must be expressed as a functional of these fluxes (see Section \ref{sec:general_recipe} for the general case). We now set out to derive Eq.~(\ref{eq:simple_diffusion_gd}) from this variational principle. As a first step, we assume that the dynamical equation takes the form of a continuity equation, 
\begin{equation}
\partial_t c = -\nab \cdot \vec{j}, \label{eq:continuity_simple}
\end{equation}
where $\vec{j}$ is the diffusive flux. In the present case, it is also the thermodynamic flux associated with diffusion. Next, we  define the dissipation potential as
\begin{equation}
\Phi = \int_\Omega \frac{1}{2}\frac{\kbt}{Dc}j^2\:\diff V.
\end{equation}
Employing no-flux boundary conditions, we also have
\begin{equation}
\ddt{F}=\int_\Omega \left(\nab\funcd{F}{c}\right)\cdot \vec{j}\:\diff V, \label{eq:Fdot_simple_diff}
\end{equation}
and therefore obtain the Rayleighian
\begin{equation}
R = \int_\Omega \left(\nab \funcd{F}{c}\right)\cdot \vec{j}\:\diff V + \int_\Omega \frac{1}{2}\frac{\kbt}{Dc}j^2\:\diff V. \label{eq:R_simple_diff}
\end{equation}
We now proceed with the minimization of $R$ with respect to $\vec{j}$. Variation of $R$ yields
\begin{equation}
\delta R = \int_\Omega \left(\nab \funcd{F}{c}\right)\cdot \delta\vec{j}\:\diff V + \int_\Omega \frac{\kbt}{Dc}\vec{j}\cdot\delta\vec{j}\:\diff V,
\end{equation}
where $\delta R$ is the variation of $R$ and $\delta\vec{j}$ is the arbitrary variation of the diffusive flux. Then, the condition $\delta R=0$ yields the flux-force relation
\begin{equation}
\vec{j} = -\frac{Dc}{\kbt}\nab\funcd{F}{c}, \label{eq:OVP_diffusion_flux}
\end{equation}
which actually corresponds to the general diffusion law
\begin{equation}
\vec{j}\propto -\nab \mu,
\end{equation}
where $\nab\funcd{F}{c}$ is the chemical potential gradient $\nab \mu$,~i.e., the (negative of the) associated thermodynamic force. By inserting (\ref{eq:OVP_diffusion_flux}) into (\ref{eq:continuity_simple}), we recover Eq.~(\ref{eq:simple_diffusion_gd}).
\subsubsection{$N$-field linear gradient dynamics }\label{sec:example_n_field_gd}
The foregoing approach can be straightforwardly generalized to derive coupled dynamic equations of $N$ fields $\psi_i\xt$ (with $i=1, \ldots, N$) with an additional inclusion of nonconserved terms in continuity equations like Eq.~(\ref{eq:continuity_simple}), which then become balance equations
\begin{equation}
\partial_t \psi_i = -\nab\cdot \vec{j}^\mathrm{c}_i + j^\mathrm{nc}_i, \label{eq:n_field_balance_eq}
\end{equation}
where $\vec{j}^{c}_i, j^\mathrm{nc}_i$  are the conserved and nonconserved fluxes of the $i$-th field, respectively. We define the dissipation potential
\begin{equation}
\Phi = \frac{1}{2}\int_\Omega \sum_{i,k} \vec{j}^\mathrm{c}_{i}\cdot\left(Q_{ik}\vec{j}^{c}_k\right)\diff V + \frac{1}{2}\int_\Omega \sum_{i,k} j^\mathrm{nc}_iM_{ik}j^\mathrm{nc}_k\diff V,
\end{equation}
where the matrices $\tensg{Q}=(Q_{ik})$ and $\tensg{M}=(M_{ik})$ are positive definite and symmetric.

For the time derivative of the free energy, we have
\begin{equation}
\ddt{F} = \int_\Omega \sum_{i}\left(\nab\funcd{F}{\psi_i}\right)\cdot \vec{j}^\mathrm{c}_{i}\:\diff V + \int_\Omega \sum_{i}\funcd{F}{\psi_i} j^\mathrm{nc}_{i}\:\diff V, \label{eq:Fdot_n_field_gd}
\end{equation}
where we have again used no-flux boundary conditions. Minimization of the Rayleighian then yields the flux-force relations
\begin{equation}
\begin{aligned}
\vec{j}^{c}_k &= -\sum_{i}\widehat{Q}_{ki}\left(\nab\funcd{F}{\psi_i}\right),\\
j^\mathrm{nc}_k &= -\sum_{i}\widehat{M}_{ki}\funcd{F}{\psi_i},
\end{aligned} \label{eq:flux_force_n_field_gd}
\end{equation}
where we have used the symmetry of $\tensg{Q}$ and $\tensg{M}$ with the respective inverse matrices $\tensg{\widehat{Q}}=(\widehat{Q}_{ki})$ and $\tensg{\widehat{M}}=(\widehat{M}_{ki})$. Note that they are also positive definite and symmetric. From Eq.~(\ref{eq:flux_force_n_field_gd}), we see that the functional derivative of $F$ and their spatial gradients act as thermodynamic forces that respectively drive the fluxes $j^\mathrm{nc}_k$ and $\vec{j}^{c}_k$. Inserting Eqs.~(\ref{eq:flux_force_n_field_gd}) into Eqs.~(\ref{eq:n_field_balance_eq}) then yields the dynamic equations
\begin{equation}
\partial_t \psi_i = \nab\cdot\left[\sum_{k}\widehat{Q}_{ik}\nab\funcd{F}{\psi_k}\right]-\sum_{k}\widehat{M}_{ik}\funcd{F}{\psi_k}, \label{eq:general_n_field_gd}
\end{equation}
corresponding to the general form of an $N$-field gradient dynamics with linear flux-force relations on a static domain \citep{Thie2018csa}. It is straightforwardly shown from the positive definiteness of $\tensg{\widehat{Q}}$ and $\tensg{\widehat{M}}$ that Eqs.~(\ref{eq:general_n_field_gd}) are a gradient dynamics with $\ddt{F}\leq 0$ \citep{VoTh2024jem}. We remark that the symmetry of $\tensg{\widehat{Q}}$ and $\tensg{\widehat{M}}$ corresponds to the Onsager relations \citep{Onsa1931prb, Onsa1931pr}.

\subsubsection{The Stokes equations}
\label{sec:example_stokes}

It is also possible to derive hydrodynamic equations such as the Stokes equations via OVP: we consider an incompressible and highly viscous (i.e., overdamped) fluid with the dynamic viscosity $\eta$ and the velocity field $\vec{v}(\vec{x},t)$ on a static domain $\Omega$. We do not explicitly impose boundary conditions such that OVP will yield the ones that are natural to the variational problem. For simple settings without interfacial effects (e.g., related to surface tension), there are no contributions to the free energy in the overdamped limit. We then have $\ddt{F}=0$ and the Rayleighian is given as
\begin{equation}
R = \underbrace{\frac{1}{2}\int_\Omega \underline{\tau}:\nab\vec{v}\:\diff V}_{\Phi}-\underbrace{\int_\Omega p(\vec{x},t)\nab\cdot\vec{v}\:\diff V}_{\text{incompressibility}}, \label{eq:stokes_rayleighian}
\end{equation}
where the first term is the dissipation functional corresponding to the standard expression for viscous dissipation \citep{GrootMazur1984} with the shear stress $\underline{\tau} = \eta[\nab\vec{v}+(\nab\vec{v})^\text{T}]$ and the Frobenius inner product $\underline{A}:\underline{B}=\sum_{ij} A_{ij}B_{ij}$. The second term represents the incompressibility constraint which we incorporate via the Lagrange multiplier $p(\vec{x},t)$ representing the hydrodynamic pressure. Note that due to the symmetry of $\underline{\tau}$, the dissipation potential can be re-expressed as $\Phi = \int_\Omega \frac{1}{4\eta}\underline{\tau}:\underline{\tau}\:\diff V$,~i.e., it is quadratic. Minimization of Eq.~(\ref{eq:stokes_rayleighian}) with respect to $\vec{v}$ and $p$ yields
\begin{equation}
\begin{aligned}
0 &= \nab\cdot\left(-p\underline{\mathds{1}}+\underline{\tau}\right)\hspace{0.25cm}\text{in $\Omega$},\\
0 &= \nab \cdot \vec{v} \hspace{0.25cm}\text{in $\Omega$}, \\
0 &= \left(-p\underline{\mathds{1}}+\underline{\tau}\right)\cdot \vec{n}\hspace{0.25cm}\text{on $\partial\Omega$},
\end{aligned}\label{eq:standard_stokes}
\end{equation}
where we have used partial integration in both terms of Eq.~(\ref{eq:stokes_rayleighian}). We denote the $d\times d$ unit matrix by $\underline{\mathds{1}}$ where $d$ is the number of spatial dimensions. The first two lines of Eq.~(\ref{eq:standard_stokes}) are the well-known Stokes equations for an incompressible force-free fluid. The third line imposes vanishing normal stress at the boundary and corresponds to the natural boundary condition of the variational problem.

Because the system is at mechanical (here even thermodynamic) equilibrium with $\ddt{F}=0$, it is hardly meaningful to discuss free energy dissipation. However, we remark that one may extend the Rayleighian (\ref{eq:stokes_rayleighian}) by contributions to $\ddt{F}$ and $\Phi$ to account for,~e.g., a species of suspended particles \citep{Doi2011jpcm} or surface tension effects \citep{Pesc2018pf} (note that in the present case, the fluid domain $\Omega$ is static and does not deform). Then, one finds that the system indeed relaxes to thermodynamic equilibrium with $\ddt{F}\leq 0$,~i.e, one would again obtain a gradient dynamics on the free energy $F$.

\subsubsection{Reaction-diffusion systems}\label{sec:example_chem_react}
So far, employing quadratic $\Phi$, we have shown how OVP yields gradient dynamics with linear flux-force relations,~i.e., \textit{linear} nonequilibrium thermodynamics. It is also possible to derive \textit{nonlinear} flux-force relations by employing nonquadratic $\Phi$. They appear,~e.g., in the description of chemical reactions far from thermodynamic equilibrium \citep{GrootMazur1984}. To this end, we consider a system of chemically reacting species $C_i$ with the particle number densities $c_i$. The species engage in the reversible chemical reactions
\begin{equation}
\sum_i \nu^+_{i\alpha}C_i \leftrightharpoons \sum_i \nu^-_{i\alpha}C_i, \label{eq:chem_react_balance_eq}
\end{equation}
where $\nu_{i\alpha}^+$ and $\nu_{i\alpha}^-$ are the stoichiometric coefficents on either side of reaction $\alpha$. The time evolution of the densities is given by the balance equations
\begin{equation}
\partial_t c_i = -\nab\cdot \vec{j}_i - \sum_\alpha \left(\nu^+_{i\alpha}-\nu^-_{i\alpha}\right)\omega_\alpha, \label{eq:chem_react_dcdt}
\end{equation}
where $\vec{j}_i$ is the diffusive flux of species $i$ and $\omega_\alpha$ is the flux of reaction $\alpha$. We define $\omega_\alpha>0$ when reaction $\alpha$ proceeds in the forward direction,~i.e., from left to right in Eq.~(\ref{eq:chem_react_balance_eq}). We define the dissipation potential
\begin{equation}
\begin{aligned}
\Phi =& \frac{1}{2}\int_\Omega \sum_{i,k}\vec{j}_i\cdot (Q_{ik}\vec{j}_k)\:\diff V\\
&+\frac{1}{2}\kbt \sum_\alpha\int_\Omega\left[\left(\omega_\alpha^-+\omega_\alpha\right)\ln\left(\frac{\omega_\alpha^-+\omega_\alpha}{\omega_\alpha^-}\right)\right.\\
&+\left.\left(\omega_\alpha^+-\omega_\alpha\right)\ln\left(\frac{\omega_\alpha^+-\omega_\alpha}{\omega_\alpha^+}\right)\right]\diff V,
\end{aligned} \label{eq:dissipation_potential_RD}
\end{equation}
where the first term reflects diffusive dissipation and the second term corresponds to dissipation via chemical reactions.\footnote{For chemical reactions far from equilibrium, other formulations of the dissipation potential are also possible, see Refs.~\cite{Miel2011n,MiPR2014pa, MiRP2016jnt,MPPR2017sjam}. The resulting dynamic equations are identical, but we remark that Eq.~(\ref{eq:dissipation_potential_RD}) does not correspond to the dissipation potential that \enquote{results} from a proper stochastic description of chemical reactions \cite{MiPR2014pa, MiRP2016jnt,MPPR2017sjam}. An upside of Eq.~(\ref{eq:dissipation_potential_RD}) is that it has the structure of an entropy production rate,~i.e., it clearly reflects macroscopic dissipation. In fact, it can be checked that for the resulting dynamics, one has $\ddt F = - 2\Phi$ even though Eq.~(\ref{eq:dissipation_potential_RD}) is not quadratic (more generally, 2-homogeneous) in $\omega_\alpha$, cf.~Section \ref{sec:proof}.\label{fn:reactive_phi}} The mobility matrix $\tensg{Q}=(Q_{ik})$ is symmetric and positive definite. The forward and backward fluxes $\omega_\alpha^+>0$ and $\omega_\alpha^->0$ obey the local detailed balance condition \citep{AAFE2024jcp,FaEs2025rmp}
\begin{equation}
\begin{aligned}
\kbt \ln\frac{\omega_\alpha^+}{\omega_\alpha^-} &= A^+_\alpha-A^-_\alpha, \\ 
A_\alpha^{\pm} &= \sum_i \nu^\pm_{i\alpha}\frac{\delta F}{\delta c_i},
\end{aligned}
\label{eq:local_db}
\end{equation}
where $A_\alpha^{\pm}$ are partial affinities of reaction $\alpha$. They correspond to the total chemical energies on either side of the reaction. Note that $\omega_\alpha^+,\omega_\alpha^-$ are not (yet) related to $\omega_\alpha$. We further remark that well-posedness of (\ref{eq:dissipation_potential_RD}) requires $-\omega_\alpha^-<\omega_\alpha < \omega_\alpha^+$. Employing Eq.~(\ref{eq:chem_react_dcdt}) and no-flux boundary conditions, the time derivative of the free energy is given by
\begin{equation}
\begin{aligned}
\ddt{F} =&\sum_{i}\int_\Omega \left(\nab\funcd{F}{c_i}\right)\cdot \vec{j}_{i}\:\diff V \\
&-\sum_{\alpha} \int_\Omega  \left(A^+_\alpha-A^-_\alpha\right)\omega_\alpha\:\diff V.
\end{aligned} \label{eq:Fdot_RD}
\end{equation}
Minimizing the Rayleighian $R=\ddt{F}+\Phi$ with respect to $\vec{j}_i$ and $\omega_\alpha$, we obtain for the diffusive flux the same flux-force relation as in Eq.~(\ref{eq:flux_force_n_field_gd}). For the chemical fluxes, $\delta R=0$ gives
\begin{equation}
A^+_\alpha-A^-_\alpha = \frac{1}{2}\kbt\ln\left(\frac{\omega_\alpha^+}{\omega_\alpha^-}\frac{\omega_\alpha+\omega_\alpha^-}{\omega_\alpha^+-\omega_\alpha}\right). \label{eq:minimization_react_flux}
\end{equation}
Using local detailed balance (\ref{eq:local_db}),  Eq.~(\ref{eq:minimization_react_flux}) yields
\begin{equation}
\omega_\alpha = \omega_\alpha^+-\omega_\alpha^-, \label{eq:reactive_flux_result}
\end{equation}
corresponding to the standard expression of the reactive flux \citep{AAFE2024jcp, Zwic2022cocis, VoTh2024jem}. Note that local detailed balance (\ref{eq:local_db}) is equivalent to the relation
\begin{equation}
\omega_{\alpha}^\pm = k_\alpha \exp\left({\frac{A_\alpha^\pm}{\kbt}}\right), \label{eq:local_db_reformulation}
\end{equation}
where $k_\alpha > 0$ is an arbitrary rate function,~i.e., it may depend on the concentrations $c_i$ or other fields for more complex systems, see Section \ref{sec:swimmers}. We remark that the choice of $k_\alpha$ expresses the particular kinetics of reaction $\alpha$ and does not follow from thermodynamic principles. For instance, choosing $k_\alpha=\mathrm{const.}$ for ideal mixtures, where the chemical potentials $\mu_i=\funcd{F}{c_i}= \kbt\ln c_{i}/c_{0,i}$ are purely entropic, yields standard mass-action kinetics \cite{VoTh2024jem, Zwic2022cocis}. From Eq.~(\ref{eq:local_db_reformulation}) we see that Eq.~(\ref{eq:reactive_flux_result}) actually corresponds to a nonlinear relation between the reactive flux $\omega_\alpha$ and the affinity $A_\alpha = A^+_\alpha-A^-_\alpha$,~i.e., the thermodynamic force of reaction $\alpha$.\footnote{This becomes more apparent if one chooses $k_\alpha = k_{\alpha,0}\exp(\frac{-A^+_\alpha-A^-_\alpha}{2\kbt})$ yielding $\omega_\alpha = 2k_{\alpha,0}\sinh(\frac{A_\alpha}{2\kbt})$ for the reactive flux, which is clearly a nonlinear expression in $A_\alpha$ \cite{ZwPB2025rpp, KuZw2026prr}.} In total, we then obtain the dynamic equations
\begin{equation}
\begin{aligned}
\partial_t c_i = &\nab\cdot\left[\sum_{i}\widehat{Q}_{ki}\left(\nab\funcd{F}{c_i}\right)\right]\\
&-\sum_\alpha (\nu^+_{i\alpha}-\nu^-_{i\alpha})k_\alpha\left(\exp\left[\frac{A_\alpha^+}{\kbt}\right]-\exp\left[\frac{A_\alpha^-}{\kbt}\right]\right),
\end{aligned} \label{eq:RD_general_gradient_dynamics}
\end{equation}
with $A_\alpha^+, A_\alpha^-$ given by the second line of Eq.~(\ref{eq:local_db}). One can show that Eqs.~(\ref{eq:RD_general_gradient_dynamics}) constitute a gradient dynamics with $\ddt{F}\leq 0$, where equality holds at thermodynamic equilibrium \citep{AAFE2024jcp, VoTh2024jem}. Note that a linearization of the nonconserved terms in Eqs.~(\ref{eq:RD_general_gradient_dynamics}) for $A_\alpha \ll \kbt$ yields nonconserved terms of a linear gradient dynamics as in Eqs.~(\ref{eq:general_n_field_gd}) \cite{GrootMazur1984, VoTh2024jem, Zwic2022cocis}.

In the present derivation of Eq.~(\ref{eq:RD_general_gradient_dynamics}) we have started with local detailed balance (\ref{eq:local_db}) and then derived the relation (\ref{eq:reactive_flux_result}). Had we assumed a different relation between $\omega^+_\alpha$ and $\omega^-_\alpha$, we would have obtained from OVP an expression for $\omega_\alpha$ that is distinct from Eq.~(\ref{eq:reactive_flux_result}). Conceptually, this differs somewhat from the usual approach where one assumes Eq.~(\ref{eq:reactive_flux_result}) and then imposes local detailed balance of $\omega^+_\alpha, \omega^-_\alpha$ for thermodynamic consistency \citep{APFE2021jcp,AAFE2024jcp}. 

\subsubsection{Coarse-grained Ising models}\label{sec:ising}
The example from Sec.~\ref{sec:example_chem_react} illustrates how flux-force relations with local detailed balance can be obtained from OVP. This result is not limited to reactive fluxes and similar dissipation potentials may be employed to derive analogous flux-force relations for other deterministic systems with local detailed balance,~e.g., (coarse-grained) Ising models \cite{Glaub1963jmp, Kawa1966pr,KaLS1984jsp}. As a more involved example, we consider the antiferromagnetic Ising model with nearest-neighbor correlations and single spin-flip Glauber dynamics \cite{BDTO2026arxiv}. In a coarse-grained description, the deterministic system is described by the dynamics of two respective sublattices with respective magnetizations $m_1(t)$ and $m_2(t)$, and of the nearest-neighbor correlation $q(t)$. The sublattices are introduced to capture antiferromagnetic order. The dynamic equations take the form \cite{BDTO2026arxiv}
\begin{equation}
\begin{aligned}
\ddt{m_i} &= -\sum_{\beta=0}^N \omega_{i \beta}, \\
\ddt{q} &= -\sum_{\beta=0}^N\sum_{i=1}^2(2N/\beta-1)\omega_{i \beta},
\end{aligned}\label{eq:ising_model_dynamical_eqs}
\end{equation}
where the fluxes $\omega_{i \beta}$ denote the flip rates of a spin on lattice $i=1,2$ with $\beta=0,\ldots, N$ up-spin neighbors and $N$ is the total number of nearest neighbors of each spin ($\omega_{i \beta}>0$ corresponds to an effective change from spin-up to spin-down). Note that the prefactor $2N/\beta-1$ in the second line of Eqs.~(\ref{eq:ising_model_dynamical_eqs}) corresponds to the change in $q$ for a single spin-flip with $\beta$ up-neighbors. For the time derivative of the free energy, we have
\begin{equation}
\begin{aligned}
\ddt{F} &= \frac{\partial F}{\partial q} \ddt{q}+\sum_{i=1}^2\frac{\partial F}{\partial m_i}\ddt{m_i}\\
&= -\sum_{\beta=0}^N\sum_{i=1}^2\left[\frac{\partial F}{\partial q}(2N/\beta-1)
 +\frac{\partial F}{\partial m_i}\right]\omega_{i \beta},
\end{aligned}\label{eq:Fdot_ising}
\end{equation}
where we have used Eqs.~(\ref{eq:ising_model_dynamical_eqs}) in the second line. We further define the dissipation potential
\begin{equation}
\begin{aligned}
\Phi =& \frac{1}{8}\kbt\sum_{\beta=0}^N\sum_{i=1}^2\left[(\omega_{i \beta}^-+\omega_{i \beta})\ln\left(\frac{\omega_{i \beta}^-+\omega_{i \beta}}{\omega_{i \beta}^-}\right)\right.,\\
&+\left.(\omega_{i \beta}^+-\omega_{i \beta})\ln\left(\frac{\omega_{i \beta}^+-\omega_{i \beta}}{\omega_{i \beta}^+}\right)\right],
\end{aligned}
\end{equation}
where the flip rates $\omega^+_{i \beta}, \omega^-_{i \beta}$ obey the local detailed balance condition \cite{BDTO2026arxiv}
\begin{equation}
\kbt \ln\left(\frac{\omega_{i \beta}^+}{\omega_{i \beta}^-}\right) = 4\frac{\partial F}{\partial m_i}+4(2N/\beta-1)\frac{\partial F}{\partial q}.\label{eq:local_detailed_balance_ising}
\end{equation}
Minimization of the Rayleghian $R=\ddt{F}+\Phi$ with respect to $\omega_{i \beta}$ then yields
\begin{equation}
\omega_{i \beta} = \omega_{i \beta}^+-\omega_{i \beta}^-. \label{eq:ising_model_flux_relation}
\end{equation}
Using (\ref{eq:ising_model_flux_relation}) together with local detailed balance (\ref{eq:local_detailed_balance_ising}) it can again be shown that Eqs.~(\ref{eq:ising_model_dynamical_eqs}) are a gradient dynamics on $F$ \cite{BDTO2026arxiv}. Note that the specific expressions for $\omega_{i \beta}^+, \omega_{i \beta}^-$ are commonly obtained from the coarse-graining of the corresponding master equation \cite{BDTO2026arxiv}.

\subsection{General recipe}\label{sec:general_recipe}
\begin{figure}
\centering
\includegraphics[width=\columnwidth]{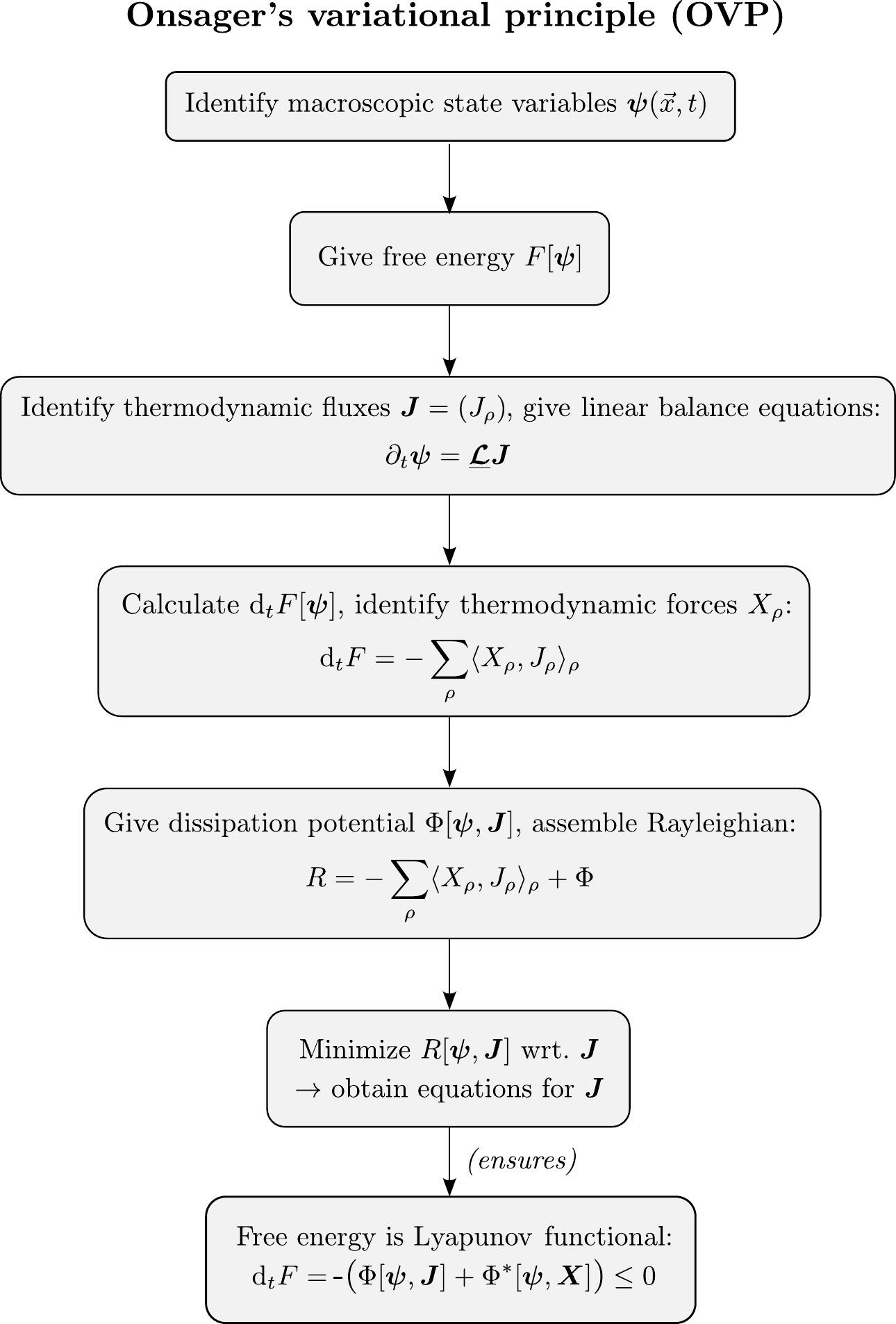}
\caption{Schematic procedure of Onsager's variational principle as outlined in Section \ref{sec:general_recipe}. If the time derivative of the free energy $F[\vecg{\psi}]$ can be cast into the bilinear form $\ddt{F} = -\sum_\rho\langle X_\rho, J_\rho \rangle_\rho$ where $X_\rho$ and $J_\rho$ are the thermodynamic forces and fluxes of the irreversible process $\rho$, and if $\Phi[\vecg{\psi},\vecg{J}]$ has the properties (i) to (iii) stated in Section \ref{sec:general_recipe}, then Onsager's variational principle ensures that the second law of thermodynamics applies with $\ddt F \leq 0$ for the resulting dynamic equations. Note that the introduction of constraints via Lagrange multipliers in $R$ must be treated separately and may introduce nonequilibrium driving, see Sections \ref{sec:broken_OVP} and \ref{sec:proof_w_constraints}.}
\label{fig:general_recipe}
\end{figure}

The examples in Section~\ref{sec:first_examples} illustrate that various gradient dynamics models can be derived from OVP, featuring linear or nonlinear flux-force relations where the linear case corresponds to quadratic dissipation potentials. Importantly, in all cases the free energy $F$ emerges as a Lyapunov functional of the obtained dynamic equations. That is, dynamic equations derived from OVP automatically account for the second law of thermodynamics and capture the relaxation to thermodynamic equilibrium. We now briefly review (a formulation of) Onsager's variational principle by first generalizing the examples from Section \ref{sec:first_examples} into a \enquote{general recipe} (this section), and by providing a proof for the dissipative character ($\ddt F\leq 0$) of the resulting dynamics (Section \ref{sec:proof}). We summarize this general recipe in Fig.~\ref{fig:general_recipe}. For related formulations of this variational approach, see Refs.~\cite{Onsa1931pr,QiWS2006jfm,Doi2011jpcm,MiPR2014pa,MiRP2016jnt, ArroyoWalaniTorresKaurin2017, WaQX2021sm,MTVA2025njp, Arch2026jcp}.

In what follows, we consider only overdamped systems,~i.e., inertia is negligible. For the case with inertia, see Refs.~\cite{GrOe1997pre,OeGr1997pre, Oettinger2005, MaOn1953pr, Arch2026jcp}. Further, we restrict ourselves to closed isothermal systems at a fixed temperature $T$, and where no external work is performed on the system. In simple settings, the latter condition is ensured by keeping the system volume fixed. However, in general, external work may also be performed in incompressible settings,~e.g., against viscous dissipation for purely shear-driven flows \cite{EcGL2007epl, LandauLifshitz1987d}. We consider generalizations to open systems that may be subject to external work and nonequilibrium driving in Sections \ref{sec:broken_OVP} to \ref{sec:chemostats_RD}, also see Ref.~\cite{WaQX2021sm} for an alternative approach. Also note that the restriction to isothermal systems is not necessary as even Onsager's original formulation is in terms of isolated, possibly nonisothermal systems \cite{Onsa1931pr}.

The starting point of OVP is the identification of the macroscopic state variables $\vecg{\psi}=(\psi_i)$, reflecting the slow coarse-grained degrees of freedom of the system. The state variables $\vecg{\psi} = \vecg{\psi}\xt$ are spatio-temporal fields and may represent,~e.g., densities, chemical concentrations, mechanical deformations or magnetizations (cf.~Section \ref{sec:first_examples}). The system is then assigned a free energy $F[\vecg{\psi}]$ which is a functional of the state variables. For other settings,~e.g., isolated or open systems, appropriate thermodynamic potentials may instead be the entropy or a grand potential. Normally, the free energy should exhibit a global minimum corresponding to thermodynamic equilibrium,~i.e., it should be bounded from below. Next, the time derivatives $\partial_t\vecg{\psi}$ of the state variables are connected to the thermodynamic fluxes $\vecg{J} = (J_\rho)$ where each flux $J_\rho$ reflects the \enquote{rate} of the irreversible process $\rho$. In general, $J_\rho$ are spatio-temporal fields and may be,~e.g., diffusive fluxes, reactive fluxes, spin-flip rates or fluid velocities. In these cases, the corresponding irreversible processes are particle diffusion, chemical reactions, spin flips and viscous flow, respectively. Importantly, the relation between $\partial_t \vecg{\psi}$ and $\vecg{J}$ should be \textit{linear},~i.e., it is of the general form 
\begin{equation}
\partial_t\vecg{\psi} = \tensg{\mathcal{L}}\vecg{J},\label{eq:general_balance_eq}
\end{equation}
where $\tensg{\mathcal{L}}(\vecg{\psi})$ is a linear operator that may depend on the state variables and acts on $\vecg{J}$. Eq.~(\ref{eq:general_balance_eq}) may be seen as a definition of the thermodynamic fluxes. Typically, such relations are continuity or balance equations, see Eqs.~(\ref{eq:continuity_simple}), (\ref{eq:n_field_balance_eq}), (\ref{eq:chem_react_dcdt}) and (\ref{eq:ising_model_dynamical_eqs}). As a special case, a thermodynamic flux may also be directly identified with the time derivative of one of the state variables, cf.~Section \ref{sec:gel}. For Stokes flows with dynamic fluid bodies, this is reflected in the direct connection between the fluid velocity and the motion of the fluid domain, see Ref.~\cite{Pesc2018pf} for a discussion. We remark that the choice of thermodynamic fluxes is not unique,~i.e., the same set of dynamic equations can be derived with different but equivalent choices for $\vecg{J}$, see Refs.~\cite{GrootMazur1984, WaQX2021sm}.

Next, one obtains the time derivative of the free energy by calculating $\ddt F[\vecg{\psi}]$. From a general chain rule (cf.~Ref.~\cite{MiPR2014pa}) that linearly connects $\ddt F[\vecg{\psi}]$ to $\partial_t\vecg{\psi}$ and by using the linear relation (\ref{eq:general_balance_eq}) between $\partial_t\vecg{\psi}$ and $\vecg{J}$ one then obtains an expression for $\ddt F$ that is itself linear in the thermodynamic fluxes,
\begin{equation}
\ddt{F} = -\sum_\rho\langle X_\rho, J_\rho \rangle_\rho,\label{eq:Fdot_bilinear}
\end{equation}
where $\vecg{X} = (X_\rho)$ are the thermodynamic forces. In general, each $X_\rho(\vecg{\psi})$ is a linear map from the space of the flux $J_\rho$ to the real numbers that may depend on the state variables. The bilinear pairing $\langle X_\rho, J_\rho \rangle_\rho$ simply denotes the action of $X_\rho$ on $J_\rho$ and yields a real number. The operator $\langle\cdot, \cdot \rangle_\rho$ is the dual pairing between the space of $J_\rho$ and the corresponding dual space of $X_\rho$, see Refs.~\citep{MiPR2014pa,MiRP2016jnt, Reng2018e} for related mathematically rigorous treatments. This rather abstract perspective on thermodynamic fluxes and forces allows for a general yet compact formulation of OVP that automatically covers more complicated settings involving,~e.g., dissipation localized at interfaces or dynamic domains. In practice the pairings $\langle X_\rho, J_\rho \rangle_\rho$ are often represented by simple sums, volume integrals or surface integrals over a product of $J_\rho$ and another spatio-temporal field, which can then be directly identified with $X_\rho$. This is the case in all previous examples, where the corresponding expressions for $\ddt{F}$ in Sec.~\ref{sec:first_examples} are Eqs.~(\ref{eq:Fdot_simple_diff}), (\ref{eq:Fdot_n_field_gd}), (\ref{eq:Fdot_RD}) and (\ref{eq:Fdot_ising}).
There, for diffusion $X_\rho$ and $J_\rho$ respectively are (identified with) the tuple of chemical potential gradients and the tuple of diffusive fluxes while for a chemical reaction, they are the chemical affinity and the reactive flux. For the spin flips in the Ising model in Sec.~\ref{sec:ising}, they are the free energy difference on the right-hand side of local detailed balance (\ref{eq:local_detailed_balance_ising}) and the corresponding net flip rates.

The dissipation potential $\Phi[\vecg{\psi}, \vecg{J}]$ is generally a functional of the state variables and of the thermodynamic fluxes. It always features three important properties, namely,
\begin{enumerate}[label=\leftromanlabel{\roman*}, 
				  leftmargin=2.5em,
				  itemsep=-1pt]
    \item it is nonnegative, $\Phi[\vecg{\psi}, \vecg{J}]\geq 0$,
    \item it vanishes at thermodynamic equilibrium, $\Phi[\vecg{\psi},0]=0$,
    \item it is convex in its second argument,~i.e., in $\vecg{J}$.
\end{enumerate}
It can be verified that (i), (ii) and (iii) hold for all examples in Section \ref{sec:first_examples}. If we assume for the moment that $\Phi$ is actually related to physical dissipation, these properties are quite intuitive and can be related to the observations that dissipation (i) should never change sign, (ii) must vanish when no irreversible processes occur and (iii) should not decrease with increasing magnitude of the thermodynamic fluxes. As shown below, see Section \ref{sec:proof}, these properties crucially ensure the correct dissipative properties of the resulting dynamics.

Next, we assemble the Rayleighian $R=\ddt F + \Phi$ as
\begin{equation}
R[\vecg{\psi}, \vecg{J}] = -\sum_\rho\langle X_\rho(\vecg{\psi}), J_\rho \rangle_\rho + \Phi[\vecg{\psi}, \vecg{J}], \label{eq:R_OVP_general}
\end{equation}
where we have used Eq.~(\ref{eq:Fdot_bilinear}). Eq.~(\ref{eq:R_OVP_general}) is then minimized with respect to the thermodynamic fluxes,~i.e., its variation with respect to $\vecg{J}=(J_\rho)$ vanishes, $\delta R = 0$. Note that because $R[\vecg{\psi}, \vecg{J}]$ is convex in $\vecg{J}$, this condition corresponds to a \textit{global} minimum. One then obtains a set of equations determining the fluxes $\vecg{J}$ in terms of the state variables $\vecg{\psi}$, which may include both bulk flux-force relations and boundary conditions. Together with Eq.~(\ref{eq:general_balance_eq}) this yields a complete description of the system. If the time derivative of the free energy can indeed be cast into the linear form (\ref{eq:Fdot_bilinear}) and if the dissipation potential has the properties (i)-(iii), it follows that $\ddt F\leq 0$ for the resulting dynamics, see Section \ref{sec:proof}.

We remark that if one imposes boundary conditions,~e.g., to eliminate or replace boundary terms that arise in (\ref{eq:Fdot_bilinear}), this may break the linear structure (\ref{eq:Fdot_bilinear}), and the inequality $\ddt F\leq 0$ may no longer hold for the resulting dynamics, reflecting the presence of external work and possibly nonequilibrium driving. Strongly related to this is the introduction of constraints (e.g., incompressiblity but also boundary conditions) via Lagrange multipliers in Eq.~(\ref{eq:R_OVP_general}) which we have not considered in this section and which may also result in nonequilibrium driving. For the usual no-flux or periodic boundary conditions and for the incompressibility constraint employed in Section \ref{sec:example_stokes}, this is not the case. However, in general, cases with Lagrange multipliers must be treated separately. This is further discussed in Sections \ref{sec:broken_OVP} and \ref{sec:proof_w_constraints} where we turn to systems with constraints that thereby may be open and driven out of equilibrium.

\subsection{Proof of the dissipation inequality}\label{sec:proof}
We now prove the dissipation inequality $\ddt F\leq 0$ for the dynamics determined from OVP as outlined in Section \ref{sec:general_recipe}. Similar arguments can be found in the context of generalized gradient flows in Refs.~\citep{MiPR2014pa,MiRP2016jnt,OePM2020jnt}, also see Appendix A in Ref.~\citep{MTVA2025njp}. To this end, we first calculate the variation of the Rayleighian (\ref{eq:R_OVP_general}) with respect to the fluxes $\vecg{J}$,
\begin{equation}
\delta R= -\sum_\rho\langle X_\rho, \delta J_\rho\rangle_\rho + \sum_\rho\langle \delta \Phi/\delta J_\rho, \delta J_\rho\rangle_\rho,\label{eq:variation_R}
\end{equation}
where the $\delta J_\rho$ are arbitrary variations of the fluxes $J_\rho$ and $\delta /\delta J_\rho$ denotes the variational (Fr\'echet) derivative with respect to $J_\rho$. In Eq.~(\ref{eq:variation_R}), we have used the identity $\delta f = \sum_\rho \langle\delta{f}/{\delta J_\rho}, \delta J_\rho\rangle_\rho$ for the variation of any functional $f[\vecg{J}]$. Like the thermodynamic forces $X_\rho$, applying $\delta /\delta J_\rho$ to a functional $f$ generally yields a linear map and $\langle\delta{f}/{\delta J_\rho}, \delta J_\rho\rangle_\rho$ simply denotes the action of this map on $\delta J_\rho$. However, often $\delta /\delta J_\rho$ can be identified with a spatio-temporal field which is then the \enquote{standard} functional derivative (cf.~Example 1 of Appendix \ref{app:constraint_examples}). With a slight abuse of notation, in this work we also denote this standard functional derivative with respect to a field $w(\vec{x},t)$ by $\delta /\delta w$ whenever such an identification is possible. 

Because $\Phi$ is convex, the Rayleighian $R$ has a global minimum determined by $\delta R=0$ and the fluxes $\vecg{J}=(J_\rho)$ must solve the minimization condition
\begin{equation}
X_\rho-\funcd{\Phi}{J_\rho}=0, \label{eq:minimum_R_condition}
\end{equation}
for all $\rho$, where we have used that the $\delta J_\rho$ are arbitrary. Note that $\delta \Phi/\delta J_\rho$ generally depends on $\vecg{J}$ and $\vecg{\psi}$.  From (\ref{eq:minimum_R_condition}), we see that the variational derivatives of the dissipation potential must be equal to the thermodynamic forces. We next define the Legendre-Fenchel transform of the dissipation potential
\begin{equation}
\Phi^*[\vecg{\psi}, \vecg{J}^*] = \sup_{\left\lbrace J_\rho\right\rbrace}\left(\sum_\rho\langle J^*_\rho,J_\rho\ \rangle_\rho-\Phi[\vecg{\psi}, \vecg{J}]\right), \label{eq:legendre_fenchel_dual}
\end{equation}
where $\vecg{J}^*=(J^*_\rho)$ is the second argument of the dual $\Phi^*$ and $\sup_{\left\lbrace J_\rho\right\rbrace}$ denotes the supremum over the set of all fluxes. In particular, this set also contains the point of thermodynamic equilibrium ($J_\rho=0$ for all $\rho$). Because at this point we have $\Phi=0$, Eq.~(\ref{eq:legendre_fenchel_dual}) implies $\Phi^*\geq 0$ with equality at $J^*_\rho=0$. To compute the supremum in Eq.~(\ref{eq:legendre_fenchel_dual}) we simply maximize the expression $\sum_\rho\langle J^*_\rho,J_\rho\ \rangle_\rho-\Phi$ with respect to $\vecg{J}$. Since $\Phi$ is convex, this expression is maximized globally if its first derivative with respect to $\vecg{J}$ vanishes, yielding the condition
\begin{equation}
J^*_\rho-\funcd{\Phi}{J_\rho}=0 \label{eq:sup_condition},
\end{equation}
for all $\rho$, where we emphasize again that $\delta \Phi/\delta J_\rho$ depends on $\vecg{J}$ and $\vecg{\psi}$. Eq.~(\ref{eq:legendre_fenchel_dual}) can now be expressed as the more familiar Legendre transform
\begin{equation}
\Phi^*[\vecg{\psi}, \vecg{J}^*] = \sum_\rho \langle J_\rho^*, J_\rho \rangle_\rho - \Phi[\vecg{\psi}, \vecg{J}]\label{eq:simple_legendre_trafo}
\end{equation}
where $\vecg{J}$ in Eq.~(\ref{eq:simple_legendre_trafo}) is subject to Eq.~(\ref{eq:sup_condition}). Importantly, for $J_\rho^* = X_\rho$ condition (\ref{eq:sup_condition}) simply becomes Eq.~(\ref{eq:minimum_R_condition}). Therefore, by evaluating Eq.~(\ref{eq:simple_legendre_trafo}) at $J_\rho^* = X_\rho$ we obtain 
\begin{equation}
\Phi^*[\vecg{\psi}, \vecg{X}] = \sum_\rho\langle X_\rho,J_\rho \rangle_\rho -\Phi[\vecg{\psi}, \vecg{J}] \label{eq:legendre_trafo_at_min_R}
\end{equation}
where $\vecg{J}$ must now solve the minimization condition (\ref{eq:minimum_R_condition}) of the Rayleighian. Thus, we have for $\delta R=0$ the inequality 
\begin{equation}
\ddt{F} = -(\Phi[\vecg{\psi}, \vecg{J}]+\Phi^*[\vecg{\psi}, \vecg{X}]) \leq 0, \label{eq:Fdot_Phi_Phistar}
\end{equation}
where the first equality follows from Eqs.~(\ref{eq:Fdot_bilinear}) and (\ref{eq:legendre_trafo_at_min_R}), and the inequality is due to $\Phi, \Phi^* \geq 0$. At thermodynamic equilibrium where $\vecg{J}=0$ and $\vecg{X}=0$, we have equality in (\ref{eq:Fdot_Phi_Phistar}).\footnote{This can be seen as follows. Generally, thermodynamic equilibrium is defined by the vanishing of all irreversible processes,~i.e., $\vecg{J}=0$. Using Eq.~(\ref{eq:minimum_R_condition}) this additionally implies $\vecg{X}=0$ since $\funcd{\Phi}{J_\rho}=0$ at $\vecg{J}=0$, which follows directly from the properties of $\Phi$ if it is also differentiable. Since $\Phi[\vecg{\psi},0]=0$, we see from Eq.~(\ref{eq:legendre_trafo_at_min_R}) that also $\Phi^*[\vecg{\psi}, 0]=0$ and Eq.~(\ref{eq:Fdot_Phi_Phistar}) becomes $\ddt{F}=0$.} We thus see that free energy dissipation is directly related to the dissipation potential $\Phi$ and its Legendre transform $\Phi^*$. In particular, for isothermal systems where no external work is performed we may identify $T\dot{\Sigma} = \Phi[\vecg{\psi}, \vecg{J}]+\Phi^*[\vecg{\psi}, \vecg{X}] \geq 0$ where $\dot{\Sigma}$ is the entropy production rate. Throughout this work, dotted quantities represent rates that are not directly determined as time derivatives. We remark that when $\Phi$ is quadratic in $\vecg{J}$ (more generally, 2-homogeneous), relation (\ref{eq:Fdot_Phi_Phistar}) simplifies to $\ddt{F} = -2\Phi[\vecg{\psi}, \vecg{J}]\leq 0$, yielding a direct connection between the dissipation potential and actual physical dissipation \cite{Onsa1931pr,DoFM2019ecocv}. Serendipitously, this relation also holds for the reaction-diffusion dissipation potential (\ref{eq:dissipation_potential_RD}) although the reactive part is not quadratic, see Footnote \ref{fn:reactive_phi}. Note that there exist other dissipation potentials commonly employed for chemical reactions that result in the same deterministic dynamic equations, and for which this is not the case, see Refs.~\cite{MiRP2016jnt,MPPR2017sjam}. Further dissipation potentials that do not share this property appear,~e.g., in the description of elastic collapse \cite{GoKa2019prsa} and of contact line hysteresis or pinning, see Section 9 of Ref.~\cite{AABB2026epje}.

In summary, by using the bilinear force-flux pair structure of $\ddt{F}$ together with the properties of $\Phi$, we have shown that Onsager's variational principle ensures that the free energy $F$ is a Lyapunov functional if it is bounded from below.

\subsection{Constrained minimization and nonequilibrium driving}\label{sec:broken_OVP}
So far, we have shown under quite general conditions that OVP yields thermodynamically consistent equations in gradient dynamics form. However, the proof presented in Section \ref{sec:proof} does not cover all of our initially considered examples. Namely, it does not systematically treat cases of \textit{constrained minimization}. We have incorporated such constraints in the minimization procedure implicitly by using boundary conditions to eliminate certain contributions to the Rayleighian, see Sections \ref{sec:simple_diffusion}, \ref{sec:example_n_field_gd} and \ref{sec:example_chem_react}, but also explicitly via Lagrange multipliers, see the derivation of the Stokes equations in Section \ref{sec:example_stokes}. While the former approach is still captured by the proof in Section \ref{sec:proof} (provided that $\ddt{F}$ and $\Phi$ have the required properties which depends on the imposed constraints), the explicit incorporation of constraints via Lagrange multipliers is not covered as this results in additional contributions to the variation of the Rayleighian. Note that some constraints such as incompressbility (see Section \ref{sec:example_stokes}) can only be reasonably incorporated via Lagrange multipliers. Because the examples considered in Section \ref{sec:first_examples} are all gradient dynamics on the corresponding free energy, we can conclude that the incorporation of constraints in OVP does not \textit{necessarily} break the emerging gradient dynamics structure. For constraints such as no-flux boundary conditions (which simply reflect that the system is closed) or incompressibility, this is physically expected. It is however not true in general,~e.g., when the constraints render the system open, as we shall see in the following example. 

To show that constraints \textit{can} introduce nonequilibrium driving, we consider the example of diffusion in Section \ref{sec:simple_diffusion} but instead of no-flux boundary conditions we impose a flux via
\begin{equation}
\vec{j}\cdot \vec{n} = \sigma(\vec{x},t) \hspace{0.25cm}\text{on $\partial\Omega$}, \label{eq:simple_open_BC}
\end{equation}
where $\vec{n}$ is the outer boundary normal and $\sigma(\vec{x},t)\neq 0$ is an externally controlled source function. That is, we now consider an open system. Instead of Eq.~(\ref{eq:Fdot_simple_diff}) for the closed system in Section \ref{sec:simple_diffusion}, we now have
\begin{equation}
\ddt{F} = \int_\Omega \left(\nab \funcd{F}{c}\right)\cdot \vec{j}\:\diff V-\int_{\partial\Omega} \funcd{F}{c}\sigma(\vec{x},t)\:\diff S.\label{eq:Fdot_simple_diff_open}
\end{equation}
We see that due to the exchange with the environment, the time derivative of the free energy no longer has the necessary bilinear force-flux pair structure since $\sigma(\vec{x},t)$ is controlled externally. Minimization of the corresponding Rayleighian with respect to $\vec{j}$ yields again the flux-force relation (\ref{eq:OVP_diffusion_flux}) as in Section \ref{sec:simple_diffusion} since the second term in Eq.~(\ref{eq:Fdot_simple_diff_open}) is independent of $\vec{j}$. Then, Eq.~(\ref{eq:Fdot_simple_diff_open}) becomes
\begin{equation}
\ddt{F}= -\int_\Omega \frac{Dc}{\kbt} \left(\nab \funcd{F}{c}\right)^2\diff V-\int_{\partial\Omega} \funcd{F}{c}\sigma(\vec{x},t)\:\diff S. \label{eq:Fdot_simple_diff_open_final}
\end{equation}
However, because $\sigma(\vec{x},t)$ is in principle arbitrary we may no longer conclude $\ddt{F}\leq 0$. Therefore, the second term in Eq.~(\ref{eq:Fdot_simple_diff_open_final}) generally represents nonequilibrium driving via open exchange of matter across the system boundaries.

Equivalently, we can incorporate the boundary condition (\ref{eq:simple_open_BC}) via a Lagrange multiplier. We then have the Rayleighian 
\begin{align}
R =& \underbrace{\int_\Omega \left(\nab \funcd{F}{c}\right)\cdot \vec{j}\:\diff V-\int_{\partial\Omega} \funcd{F}{c}\vec{n}\cdot\vec{j}\:\diff S}_{=\ddt{F}}\label{eq:simple_diff_rayleighian_nonnatural_bc_constraint} \\
&+ \underbrace{\frac{1}{2}\int_\Omega \frac{\kbt}{Dc}j^2\:\diff V}_{=\Phi}-\underbrace{\int_{\partial\Omega}\lambda(\vec{x},t)\left(\vec{j}\cdot\vec{n}-\sigma(\vec{x},t)\right)\diff S}_{\text{constraint}},\nonumber
\end{align}
where $\lambda(\vec{x},t)$ is the Lagrange multiplier associated with the boundary condition. Because we have not used any boundary conditions in the expression for $\ddt{F}$ in Eq.~(\ref{eq:simple_diff_rayleighian_nonnatural_bc_constraint}), it has again a bilinear force-flux pair structure where the diffusive thermodynamic force now has contributions on $\Omega$ \textit{and} $\partial\Omega$ that are given by $-\nab\funcd{F}{c}$ and $\funcd{F}{c}\vec{n}$, respectively. Minimization of Eq.~(\ref{eq:simple_diff_rayleighian_nonnatural_bc_constraint}) with respect to $\vec{j}$ and $\lambda$ yields
\begin{equation}
\begin{aligned}
\vec{j} &= -\frac{Dc}{\kbt}\nab\funcd{F}{c}\hspace{0.25cm}\text{in $\Omega$},\\
\lambda &= -\funcd{F}{c}\hspace{0.25cm}\text{on $\partial\Omega$}, \\
\vec{j}\cdot\vec{n} &= \sigma \hspace{0.25cm}\text{on $\partial\Omega$}.
\end{aligned}\label{eq:simple_diff_bc_as_constraints}
\end{equation}
Using Eq.~(\ref{eq:simple_diff_bc_as_constraints}) we again find relation (\ref{eq:Fdot_simple_diff_open_final}) for $\ddt{F}$. In the present case, the approach of implementing the boundary condition (\ref{eq:simple_open_BC}) may seem somewhat artificial as we have seen that an elimination of the diffusive flux $\vec{j}$ in the boundary contribution to $\ddt{F}$ leads to the same result. Often, such a direct elimination of variables via the constraint significantly simplifies the minimization procedure. However, because this is not always possible, in the following we only consider the equivalent but more systematic approach via Lagrange multipliers.

\subsection{General proof with constraints}
\label{sec:proof_w_constraints}
After having seen that constraints can indeed introduce nonequilibrium driving, we again adopt a more general perspective. Specifically, we are interested in conditions that quantify whether a constraint alters the dissipation inequality (\ref{eq:Fdot_Phi_Phistar}) and may thus drive the system out of equilibrium. To this end, we revisit our argument of Section \ref{sec:proof} for the constrained Rayleighian
\begin{equation}
R = -\sum_\rho\langle X_\rho, J_\rho\rangle_\rho +\Phi -G, \label{eq:R_OVP_general_w_constraint}
\end{equation}
where $G = \langle\lambda, g\rangle_c$ represents the contribution from the constraint with the Lagrange multiplier $\lambda(\vec{x},t)$ and the constraint $g(\vecg{\psi}, \vecg{J}, \vec{x}, t)=0$. Here, $\langle \cdot , \cdot \rangle_c$ is a nondegenerate bilinear form associated with the constraint. Typically, it will correspond to a volume or surface integral over the product of $\lambda$ and $g$. The constraint contribution $G[\vecg{\psi}, \vecg{J},\lambda]$ is a functional of the thermodynamic state variables $\vecg{\psi}$, the fluxes $\vecg{J}$ and the Lagrange multiplier $\lambda$. We again drop these dependencies where they are clear from the context. Minimization of (\ref{eq:R_OVP_general_w_constraint}) with respect to $J_\rho$ and $\lambda$ yields
\begin{equation}
\begin{aligned}
\funcd{\Phi}{J_\rho}   &= X_\rho+\funcd{G}{J_\rho}, \\
\funcd{G}{\lambda}&= 0,
\end{aligned}\label{eq:flux_force_constrained_general}
\end{equation}
for all $\rho$, where we have used that the variations of the fluxes $\delta J_\rho$ and of the Lagrange multiplier $\delta\lambda$ are arbitrary. The second line directly recovers the imposed constraint since we have $\langle \delta\lambda,g\rangle_c = \langle \delta \lambda,\funcd{G}{\lambda}\rangle_c=0$ which implies $g=\funcd{G}{\lambda}=0$ (and therefore also $G=0$). Note that compared to Eq.~(\ref{eq:minimum_R_condition}) the first line of Eq.~(\ref{eq:flux_force_constrained_general}) contains an additional contribution of the constraint. We therefore identify the effective thermodynamic forces 
\begin{equation}
X_\rho^\mathrm{eff}=X_\rho +\funcd{G}{J_\rho}, \label{eq:X_rho_eff}
\end{equation} 
which incorporate this contribution. The Legendre transform of $\Phi$ is again given by Eq.~(\ref{eq:simple_legendre_trafo}). However, we now evaluate it at the effective forces (\ref{eq:X_rho_eff}),~i.e., we set $J_\rho^* = X_\rho^\mathrm{eff}$ and obtain
\begin{equation}
\Phi^*[\vecg{\psi}, \vecg{X}^\mathrm{eff}] = \sum_\rho\langle X_\rho+\delta G/\delta J_\rho,J_\rho \rangle_\rho -\Phi[\vecg{\psi}, \vecg{J}], \label{eq:legendre_trafo_at_min_R_w_constraint}
\end{equation}
where $\vecg{X}^\mathrm{eff}=(X_\rho^\mathrm{eff})$. Further, the fluxes $\vecg{J}$ and the Lagrange mutiplier $\lambda$ must solve Eqs.~(\ref{eq:flux_force_constrained_general}). Using Eq.~(\ref{eq:legendre_trafo_at_min_R_w_constraint}), we therefore obtain at the minimum of the Rayleighian the relation
\begin{equation}
\ddt{F} = \underbrace{-(\Phi[\vecg{\psi}, \vecg{J}]+\Phi^*[\vecg{\psi}, \vecg{X}^\mathrm{eff}])}_{\leq 0} + \sum_\rho \langle \delta G/\delta J_\rho,J_\rho \rangle_\rho, \label{eq:free_energy_dissipation_w_constraint_general}
\end{equation}
where we have used Eqs.~(\ref{eq:Fdot_bilinear}) and (\ref{eq:legendre_trafo_at_min_R_w_constraint}). As in the unconstrained case, we may identify the entropy production rate $T\dot{\Sigma} = \Phi[\vecg{\psi}, \vecg{J}]+\Phi^*[\vecg{\psi}, \vecg{X}^\mathrm{eff}] \geq 0$. However, we now see that the introduction of a constraint results in an additional contribution to $\ddt{F}$ compared to the unconstrained case. For the diffusive system with open boundaries in Section \ref{sec:broken_OVP}, the final term in Eq.~(\ref{eq:free_energy_dissipation_w_constraint_general}) exactly corresponds to the second term in Eq.~(\ref{eq:Fdot_simple_diff_open_final}). This constraint contribution reflects an external work contribution associated with enforcing the constraint. It may drive the system out of equilibrium. Therefore, we cannot generally conclude from Eq.~(\ref{eq:free_energy_dissipation_w_constraint_general}) that the system is relaxational. Nevertheless, this is the case for the class of constraints that fulfill the condition 
\begin{equation}
\sum_\rho \langle \delta G/\delta J_\rho, J_\rho\rangle_\rho = 0, \label{eq:free_energy_minimization_condition}
\end{equation}
when the minimization condition (\ref{eq:flux_force_constrained_general}) holds. Eq.~(\ref{eq:free_energy_minimization_condition}) expresses that the constraint performs no work and then Eq.~(\ref{eq:free_energy_dissipation_w_constraint_general}) implies the inequality $\ddt{F}\leq 0$. In analogy to the discussion in Section \ref{sec:proof}, we then have $\ddt{F}=0$ at thermodynamic equilibrium where $\vecg{J}=0$ and $\vecg{X}^\mathrm{eff}=0$. Physically, Eq.~(\ref{eq:free_energy_minimization_condition}) reflects that the system is either closed or that it is open but does not exchange free energy with its surroundings. The latter scenario may be realized by maintaining vanishing chemical potentials of the exchanged chemical species via chemostatting (see Sections \ref{sec:chemostats_RD} and \ref{sec:chemostats_general}). 

We note that Eq.~(\ref{eq:free_energy_minimization_condition}) is not necessary to obtain a gradient dynamics on \textit{some} thermodynamic potential. For instance, the more general condition $\sum_\rho \langle \delta G/\delta J_\rho, J_\rho\rangle_\rho \leq 0$ is also sufficient for relaxational dynamics on $F$. In this case, the constraints correspond to an additional extraction of free energy from the system. Even more crucial is the observation that the free energy $F$ is not generally appropriate for the description of open systems. That is, even if one employs constraints in OVP to derive dynamic equations that are, according to (\ref{eq:free_energy_dissipation_w_constraint_general}), not a gradient dynamics on $F$ one may still find another thermodynamic potential and show via OVP that it is minimized by the dynamics. For general chemostatted open systems, this is further discussed in Section \ref{sec:chemostats_general}.

A special case of condition (\ref{eq:free_energy_minimization_condition}) are constraints that fulfill
\begin{equation}
\sum_\rho \langle \delta G/\delta J_\rho, J_\rho\rangle_\rho = f(G), \label{eq:linear_constraint}
\end{equation}
for \textit{any} $\vecg{J}=(J_\rho)$. Here, $f(G)$ is an arbitrary function with $f(0)=0$. Since at the minimum characterized by condition (\ref{eq:flux_force_constrained_general}) we have $G = 0$ by construction, the right-hand side of (\ref{eq:linear_constraint}) vanishes and we recover condition (\ref{eq:free_energy_minimization_condition}). For example, with $f(G)=kG$ where $k$ is any integer, Eq.~(\ref{eq:linear_constraint}) corresponds to constraints that are homogeneous of degree $k$ in $\vecg{J}$. It is easily verified that the no-flux boundary conditions employed in Sections \ref{sec:simple_diffusion}, \ref{sec:example_n_field_gd} and \ref{sec:example_chem_react} and the incompressibility constraint used in Section \ref{sec:example_stokes} fall into this class with $k=1$,~i.e., they are linear functions of $\vecg{J}$. By contrast, the open boundary condition (\ref{eq:simple_open_BC}) fulfills neither Eq.~(\ref{eq:linear_constraint}) nor Eq.~(\ref{eq:free_energy_minimization_condition}). Other constraints that fulfill condition (\ref{eq:linear_constraint}) are,~e.g., the usual no-penetration and no-slip boundary conditions in hydrodynamic problems \citep{OrDB1997rmp}, certain contact-line motion constraints \citep{Pesc2018pf} or orientation-rotation constraints for polymer solutions \citep{Doi2011jpcm}. We show this explicitly for some of these examples in Appendix \ref{app:constraint_examples}.

It is straightforward to generalize the present argument to arbitrarily many constraints. The final term in Eq.~(\ref{eq:free_energy_dissipation_w_constraint_general}) then becomes $\sum_k \sum_\rho\langle \delta G_k/\delta J_\rho, J_\rho\rangle_\rho$, where $G_k[\vecg{\psi}, \vecg{J},\lambda_k]$ are the constraint contributions to the Rayleighian with the Lagrange multipliers $\lambda_k$. The individual constraints may then be subject to conditions (\ref{eq:free_energy_minimization_condition}) or (\ref{eq:linear_constraint}). Importantly, the contributions $G_k[\vecg{\psi}, \vecg{J},\lambda_k]$ must however depend on at least \textit{some} of the fluxes,~i.e., it is not possible to directly incorporate constraints $g(\vecg{\psi}, \vec{x}, t)=0$ exclusively on the state variables as the minimization is only with respect to $\vecg{J}$. Possible problems can be circumvented by finding corresponding constraints on the fluxes,~i.e., one may differentiate the constraint $g(\vecg{\psi}, \vec{x}, t)=0$ with respect to time \citep{ArroyoWalaniTorresKaurin2017} and then use the balance equations for $\partial_t\psi_i$ to obtain constraints on the fluxes. For a simple example, see the discussion of Eqs.~(\ref{eq:gel_dirichlet_BC}) in Section \ref{sec:gel_general}. Alternatively, it may also be useful to directly incorporate constraints in the variation of $R$ instead of employing Lagrange multipliers,~e.g., one commonly incorporates Dirichlet boundary conditions by setting the variations of the fields to zero at the boundary, cf.~Appendix \ref{app:Rayleigian_gel}.

\subsection{Chemostats: Reaction-diffusion systems}\label{sec:chemostats_RD}
\subsubsection{General setup: Balance equations and Rayleighian}
Especially for descriptions of biological systems, nonequilibrium driving is commonly assumed to originate from \textit{chemostats},~i.e., external particle reservoirs that control the concentrations and chemical potentials of some of the chemical species \citep{APFE2021jcp,AAFE2024jcp,ReEA2025jcp,Zwic2022cocis, VoTh2024jem, VoTh2025prf, VoTh2026arxiv}. Often, this approach is justified by the assumption that some of the species are highly abundant such that their concentrations  may be treated as approximately constant. In the general case, chemostatting controls the concentrations of these external species in space and time \citep{APFE2021jcp,AAFE2024jcp}. Within OVP, chemostatting can be incorporated via constraints. To this end, following Ref.~\cite{AAFE2024jcp} we consider the general, possibly nonideal\footnote{The free energy $F[\vecg{c}]$ may include energetic interactions between the species,~i.e., the results of this section also apply to free energies of Flory-Huggins \cite{WZJL2019rpp,KiZw2021jotrsi,Zwic2022cocis}, Cahn-Hilliard \cite{ZwHJ2015pre,WZJL2019rpp} or phasefield-crystal type \cite{EKHG2002prl, MeLo2013prl}, also see Ref.~\cite{AAFE2024jcp}. Throughout this work, we mostly refer to the corresponding cases with more complicated free energy functionals simply as \enquote{reaction-diffusion dynamics} if the dynamic equations can be cast into the form (\ref{eq:RD_with_chemostats}). This also includes the classic reaction-diffusion systems treated in Refs.~\cite{Murray2003, Nicolis1999}. \label{fn:RD_remark}} reaction-diffusion dynamics of a set of chemical species which we split into the subsets $X$ of \textit{internal} species and $Y$ of \textit{external} species, where only the external species are exchanged with the chemostats. The particle number densities of the internal and external species are denoted by $c_x$ and $c_y$, respectively, where $C_x\in X$ and $C_y\in Y$ are the corresponding species. We label internal and external species by the indices $x$ and $y$, respectively. The index $i$ runs over both internal and external species. Between the species, the chemical reactions 
\begin{equation}
\sum_x \nu^+_{x\alpha}C_x+\sum_y \nu^+_{y\alpha}C_y  \leftrightharpoons \sum_x \nu^-_{x\alpha}C_x+\sum_y \nu^-_{y\alpha}C_y , \label{eq:reactions_with_chemostats}
\end{equation}
occur with the stoichiometric coefficients $\nu^+_{i\alpha},\nu^-_{i\alpha}$ of species $C_i$ in the forward ($+$) and backward ($-$) direction of reaction $\alpha$. We impose the balance equations
\begin{equation}
\begin{aligned}
\partial_t c_x &= -\nab\cdot\vec{j}_x - \sum_\alpha \left(\nu^+_{x\alpha}-\nu^-_{x\alpha}\right)\omega_\alpha, \\
\partial_t c_y &= -\nab\cdot\vec{j}_y - \sum_\alpha \left(\nu^+_{y\alpha}-\nu^-_{y\alpha}\right)\omega_\alpha+I_y,
\end{aligned} \label{eq:RD_with_chemostats}
\end{equation}
where $\vec{j}_i$ are diffusive fluxes, $\omega_\alpha$ is the reactive flux of reaction $\alpha$ and $I_y$ are the local exchange fluxes with the chemostats. We consider a simple static spatial domain $\Omega$ with no-flux boundary conditions on $\partial\Omega$. We employ again the dissipation potential $\Phi$ defined in Eqs.~(\ref{eq:dissipation_potential_RD}),~(\ref{eq:local_db}). Using Eq.~(\ref{eq:RD_with_chemostats}) and no-flux boundary conditions, the time derivative of the free energy is now given as
\begin{equation}
\begin{aligned}
\ddt{F} =&\sum_{i}\int_\Omega \left(\nab\funcd{F}{c_i}\right)\cdot \vec{j}_{i}\:\diff V \\
&-\sum_{\alpha} \int_\Omega  \left(A^+_\alpha-A^-_\alpha\right)\omega_\alpha\:\diff V \\
&+\sum_{y}\int_\Omega \funcd{F}{c_y} I_y\:\diff V 
\end{aligned}, \label{eq:Fdot_RD_chemostats}
\end{equation}
with the same definitions for $A^+_\alpha, A^-_\alpha$ as in Section \ref{sec:example_chem_react} and where the index $i$ runs over both internal and external species. The Rayleighian is
\begin{equation}
R = \ddt{F}+\Phi-\sum_y\underbrace{\int_\Omega \mu^\mathrm{c}_y(\vec{x},t)\left[I_y-I^\mathrm{c}_{y}(\vec{x},t)\right]\diff V}_{=G_y[\mu_y^\mathrm{c},I_y]}, \label{eq:Rayleighian_chemostats}
\end{equation}
where the final term $\sum_y G_y[\mu_y^\mathrm{c},I_y]$ represents the constraints on the exchange fluxes $I_y$. The imposed exchange fluxes with the chemostats are given by $I_y^\mathrm{c}(\vec{x},t)$ with the Lagrange multipliers $\mu^\mathrm{c}_y(\vec{x},t)$. Note that we do not impose no-flux boundary conditions via Lagrange multipliers as we have already used them to eliminate the boundary terms in Eq.~(\ref{eq:Fdot_RD_chemostats}). Minimization of (\ref{eq:Rayleighian_chemostats}) with respect to $\vec{j}_i, \omega_\alpha, I_y$ and $\mu_y^\mathrm{c}$ then yields the set of equations
\begin{equation}
\begin{gathered}
\vec{j}_i = -\sum_{i}\widehat{Q}_{ki}\left(\nab\funcd{F}{c_i}\right), \\
\omega_\alpha = \omega_\alpha^+-\omega_\alpha^-,\\
\funcd{F}{c_y} = \mu_y^\mathrm{c}(\vec{x},t), \\
I_y = I^\mathrm{c}_y(\vec{x},t),
\end{gathered}\label{eq:flux_force_chemostats}
\end{equation}
where $\omega^+_\alpha, \omega^-_\alpha$ obey local detailed balance (\ref{eq:local_db}). That is, the particular form of the flux-force relations for diffusion and chemical reactions remains unaltered by the chemostats, while the exchange fluxes $I_y$ and the chemical potentials $\funcd{F}{c_y}$ of the external chemical species are simply equal to $I_y^\mathrm{c}(\vec{x},t)$ and $\mu^\mathrm{c}_y(\vec{x},t)$, respectively. Because the exchange fluxes $I_y^\mathrm{c}(\vec{x},t)$ are directly added to the balance equations of the respective external species, the concentrations $c_y\xt$ of the external species can be arbitrarily controlled by the choice of $I_y^\mathrm{c}(\vec{x},t)$, also see Ref.~\cite{AvEs2022jcp}. This allows one to also control the chemical potentials $\mu^\mathrm{c}_y(\vec{x},t)$ of the external species via $I_y^\mathrm{c}(\vec{x},t)$. With (\ref{eq:flux_force_chemostats}), the final term in the time derivative of the free energy (\ref{eq:Fdot_RD_chemostats}) becomes $\sum_{y}\int_\Omega \mu_y^\mathrm{c}(\vec{x},t) I_y^c(\vec{x},t)\:\diff V$ and corresponds to the constraint contributions to $\ddt{F}$ as discussed in Section \ref{sec:proof_w_constraints}. That is, at the minimum of $R$ determined by (\ref{eq:flux_force_chemostats}), we have 
\begin{equation}
\ddt{F} = \underbrace{-(\Phi+\Phi^*)}_{\leq 0}+\sum_y \int_\Omega \underbrace{\funcd{G_y}{I_y}I_y}_{=\mu^\mathrm{c}_y I^\mathrm{c}_y}\diff V,\label{eq:Fdot_chemostat_constraint_form}
\end{equation}  
where we leave out the dependencies of $\Phi$ and $\Phi^*$ for convenience. Then, directly from Eq.~(\ref{eq:Fdot_chemostat_constraint_form}) or by using the general condition (\ref{eq:free_energy_minimization_condition}) for each $G_y$, we recognize two scenarios in which the free energy $F$ is still minimized. First, with an appropriate choice of $I_y^\mathrm{c}(\vec{x},t)$ we may chemostat in such a way that $\mu^\mathrm{c}_y(\vec{x},t)=0$. Physically, this corresponds to the case where only matter but not free energy is exchanged with the chemostats. Second, we may set $I_y(\vec{x},t)=0$ and recover a closed system. In this case, condition (\ref{eq:linear_constraint}) is also fulfilled for each $G_y$ (with $f(G)=G$). However, outside of these two scenarios, there may still exist thermodynamically meaningful Lyapunov functionals that are different from the free energy. We can understand the conditions for this as follows.

\subsubsection{Conservation laws and semi-grand free energy}
\label{sec:rd_cons_laws_F_s}
We now only consider settings where the chemostatted chemical potentials are uniform and constant ($\mu_y^\mathrm{c}=\mathrm{const.}$) to ensure that thermodynamic equilibrium can be attained in principle. In analogy to the construction of the grand potential for open systems without chemical reactions, we next would like to find possible candidates for thermodynamic potentials of the open reactive system. To this end, we first note that for the closed system ($I_y=0$), any conservation law corresponds to a conserved quantity
\begin{equation}
L[\vecg{c}] = \sum_i \ell_i N_i[c_i] = \int_\Omega \sum_i \ell_i c_i\:\diff V, \label{eq:conserved_quantity_chem_react}
\end{equation}
with $\vecg{c}=(c_i)$, the particle numbers $N_i[c_i]=\int_\Omega c_i\:\diff V$ and where the coefficients $\ell_{i}$ fulfill the requirement
\begin{equation}
\sum_i \ell_{i}(\nu^+_{i\alpha}-\nu^-_{i\alpha}) = 0 \hspace{0.25cm}\text{for all $\alpha$},\label{eq:conservation_law_requirement}
\end{equation}
that is, the vector $\vecg{\ell} = (\ell_{i})$ is a left zero-eigenvectors of the stoichiometric matrix $\tensg{\nu} = (\nu^+_{i\alpha}-\nu^-_{i\alpha})$ \citep{AAFE2024jcp}. Using Eq.~(\ref{eq:RD_with_chemostats}) with $I_y=0$, it is then easily verified that one has $\ddt{L}[\vecg{c}] = 0$ for no-flux boundary conditions. Note that knowledge of the minimum conditions (\ref{eq:flux_force_chemostats}) is not necessary for this,~i.e., the conservation laws are already known at the level of the Rayleighian before minimization. We observe that the set of conserved quantities $L[\vecg{c}]$ defined by Eqs.~(\ref{eq:conserved_quantity_chem_react}) and (\ref{eq:conservation_law_requirement}) span a finite-dimensional vector space $\mathcal{L}$, reflecting that the number of chemical species is also finite. That is, there exist in principle infinitely many conserved quantities.

We next transition to the open case ($I_y\neq 0$). Then, by allowing exchange with the chemostats some of the conservation laws are broken (at least conservation of the total mass \cite{AAFE2024jcp}). That is, there are quantities $L[\vecg{c}]\in \mathcal{L}$ with $\ddt{L}[\vecg{c}]\neq 0$ in the open setting. They are precisely those $L[\vecg{c}]$ where $\ell_y\neq 0$ for some external species index $y$ in Eq.~(\ref{eq:conserved_quantity_chem_react}). We now split $\mathcal{L}$ into a subspace of \textit{unbroken} conservation laws $\mathcal{L}_\mathrm{u}$, where any $L[\vecg{c}]\in \mathcal{L}_\mathrm{u}$ still has $\ddt{L}[\vecg{c}]=0$ for $I_y\neq 0$, and a complementary subspace of broken conservation laws $\mathcal{L}_\mathrm{b}$ with $\mathcal{L} = \mathcal{L}_\mathrm{u} \bigoplus \mathcal{L}_\mathrm{b}$,~i.e., it can be represented as the direct sum of $\mathcal{L}_\mathrm{u}$ and $\mathcal{L}_\mathrm{b}$. This splitting is always possible but the choice of $\mathcal{L}_\mathrm{b}$ is not unique. In particular, $\mathcal{L}_\mathrm{b}$ does not contain \textit{every} broken conservation law. Nevertheless, \textit{any} element $L[\vecg{c}]\in \mathcal{L}$ can be represented by a linear combination 
\begin{equation}
L[\vecg{c}] = \sum_{\kappa_\mathrm{u}} d_{\kappa_\mathrm{u}} L_{\kappa_\mathrm{u}}[\vecg{c}]+\sum_{\kappa_\mathrm{b}} d_{\kappa_\mathrm{b}} L_{\kappa_\mathrm{b}}[\vecg{c}],\label{eq:broken_cons_law_representation_RD}
\end{equation}
where the sets of quantities $L_{\kappa_\mathrm{u}}[\vecg{c}]\in \mathcal{L}_\mathrm{u}$ and $L_{\kappa_\mathrm{b}}[\vecg{c}]\in \mathcal{L}_\mathrm{b}$ are bases for $ \mathcal{L}_\mathrm{u}$ and $ \mathcal{L}_\mathrm{b}$, respectively (see the final Remark in Appendix \ref{app:reaction_network_example} for details on how to obtain such bases in general). Further, $d_{\kappa_\mathrm{u}}, d_{\kappa_\mathrm{b}}$ are constant coefficients. By definition, we have $\ddt{L}_{\kappa_\mathrm{u}}[\vecg{c}]=0$ and thus find
\begin{equation}
L[\vecg{c}] = \sum_{\kappa_\mathrm{b}} d_{\kappa_\mathrm{b}} L_{\kappa_\mathrm{b}}[\vecg{c}]+\mathrm{const.}\label{eq:broken_cons_law_const_shift}
\end{equation}
Only if we have $d_{\kappa_\mathrm{b}}\neq 0$ for some $\kappa_\mathrm{b}$ then $L[\vecg{c}]$ is a broken conservation law. We thus see that every broken conservation law can be represented as a nonzero element of $\mathcal{L}_\mathrm{b}$, up to an additive constant.
For the basis elements ${L}_{\kappa_\mathrm{b}}$
we have
\begin{equation}
\ddt{L}_{\kappa_\mathrm{b}}[\vecg{c}] = \int_\Omega \sum_y \ell_{\kappa_\mathrm{b} y}I_y \diff V,\label{eq:broken_L_time_ev}
\end{equation}
where $\ell_{\kappa_\mathrm{b} i}$ are the coefficients in Eq.~(\ref{eq:conserved_quantity_chem_react}) for the corresponding $L_{\kappa_\mathrm{b}}$. Eq.~(\ref{eq:broken_L_time_ev}) follows directly from the reaction-diffusion dynamics (\ref{eq:RD_with_chemostats}) for any broken conservation law using no-flux boundary conditions and Eqs.~(\ref{eq:conserved_quantity_chem_react}) and (\ref{eq:conservation_law_requirement}).

 For the proper thermodynamic potential in the open case, we now make the ansatz
\begin{equation}
F_\mathrm{s} = F - \sum_{\kappa_\mathrm{b}}\mu_{\kappa_\mathrm{b}}^\mathrm{ref} L_{\kappa_\mathrm{b}} = F -\int_\Omega \sum_{i, \kappa_\mathrm{b}} \mu_{\kappa_\mathrm{b}}^\mathrm{ref}\ell_{\kappa_\mathrm{b} i} c_i\:\diff V,\label{eq:Fs_definition}
\end{equation}
where we have used Eq.~(\ref{eq:conserved_quantity_chem_react}) in the second equality. The constant coefficients $\mu_{\kappa_\mathrm{b}}^\mathrm{ref}$ are the chemical potentials of the quantities $L_{\kappa_\mathrm{b}}[\vecg{c}]$ in some reference equilibrium state. The quantity $F_\mathrm{s}$ is the so-called semi-grand free energy \citep{APFE2021jcp,AAFE2024jcp,ABCD2024spln} which is constructed from the free energy by subtracting the energetic contribution $\sum_{\kappa_\mathrm{b}} \mu_{\kappa_\mathrm{b}}^\mathrm{ref} L_{\kappa_\mathrm{b}}$.\footnote{For a proof that the semi-grand free energy is still bounded from below for the case of a well-mixed reactor, see Section III F of Ref.~\cite{APFE2021jcp}.} This contribution reflects the exchange of the \textit{independent} broken conservation laws $L_{\kappa_\mathrm{b}}[\vecg{c}]$ with the chemostats. This is in analogy to the construction of the grand potential for systems without chemical reactions. We shall see the connection of $\mu_{\kappa_\mathrm{b}}^\mathrm{ref}$ to the chemical potentials $\mu_y^\mathrm{c}$ in the following. We remark that the definition (\ref{eq:Fs_definition}) amounts only to a constant shift in the variations,
\begin{equation}
\funcd{F_\mathrm{s}}{c_i} = \funcd{F}{c_i}-\sum_{\kappa_\mathrm{b}} \mu_{\kappa_\mathrm{b}}^\mathrm{ref}\ell_{\kappa_\mathrm{b} i}.\label{eq:variation_shift_Fs}
\end{equation}
We now consider the Rayleighian
\begin{equation}
\tilde{R} = \ddt{F}_\mathrm{s}+\Phi-\sum_y\underbrace{\int_\Omega (\mu^\mathrm{c}_y-\sum_{\kappa_\mathrm{b}} \mu_{\kappa_\mathrm{b}}^\mathrm{ref}\ell_{\kappa_\mathrm{b} y})\left[I_y-I^\mathrm{c}_{y}(\vec{x},t)\right]\diff V}_{=\tilde{G}_y}, \label{eq:rayleigian_Fsdot}
\end{equation}
with the constraints $\tilde{G}_y$ where we employ the Lagrange multipliers $\mu^\mathrm{c}_y-\sum_{\kappa_\mathrm{b}} \mu_{\kappa_\mathrm{b}}^\mathrm{ref}\ell_{\kappa_\mathrm{b} y}$ instead of $\mu^\mathrm{c}_y$ for consistency with (\ref{eq:variation_shift_Fs}).\footnote{One could also introduce new Lagrange multipliers $\tilde{\mu}^\mathrm{c}_y(\vec{x},t)$ which are not a priori related to $\mu^\mathrm{c}_y(\vec{x},t)$. The relation between $\tilde{\mu}^\mathrm{c}_y$ and $\mu^\mathrm{c}_y$ that we use here is then obtained from the minimization of (\ref{eq:rayleigian_Fsdot}) and by subsequent comparison with (\ref{eq:flux_force_chemostats}) since the minimization of (\ref{eq:Rayleighian_chemostats}) and (\ref{eq:rayleigian_Fsdot}) must yield the same set of dynamical equations.} The dissipation potential $\Phi$ is again given by Eqs.~(\ref{eq:dissipation_potential_RD}),~(\ref{eq:local_db})   (note that $A^\pm_\alpha$ are still defined via $F$) and the time derivative of the semi-grand free energy is
\begin{equation}
\ddt{F}_\mathrm{s} = \ddt{F}-\sum_{\kappa_\mathrm{b}} \mu_{\kappa_\mathrm{b}}^\mathrm{ref} \ddt{L}_{\kappa_\mathrm{b}}.\label{eq:Fsdot_RD_chemostats}
\end{equation}
Using Eqs.~(\ref{eq:Fdot_RD_chemostats}) and (\ref{eq:broken_L_time_ev}), Eq.~(\ref{eq:Fsdot_RD_chemostats}) becomes explicitly 
\begin{equation}
\begin{aligned}
\ddt{F}_\mathrm{s} =&\sum_{i}\int_\Omega \left(\nab\funcd{F}{c_i}\right)\cdot \vec{j}_{i}\:\diff V \\
&-\sum_{\alpha} \int_\Omega  \left(A^+_\alpha-A^-_\alpha\right)\omega_\alpha\:\diff V \\
&+\sum_{y}\int_\Omega \left(\funcd{F}{c_y}-\sum_{\kappa_\mathrm{b}}\mu_{\kappa_\mathrm{b}}^\mathrm{ref}\ell_{\kappa_\mathrm{b} y}\right)I_y\:\diff V.
\end{aligned} \label{eq:Fsdot_RD_chemostats_explicit}
\end{equation}
As before, we minimize the Rayleighian (\ref{eq:rayleigian_Fsdot}) but now with respect to $\vec{j}_i, \omega_\alpha, I_y$ and $\mu^\mathrm{c}_y-\sum_{\kappa_\mathrm{b}} \mu_{\kappa_\mathrm{b}}^\mathrm{ref}\ell_{\kappa_\mathrm{b} y}$. This yields exactly the set of equations (\ref{eq:flux_force_chemostats}) \textit{by construction},~i.e., one obtains the same set of dynamic equations that are obtained from employing OVP with the free-energy Rayleighian (\ref{eq:Rayleighian_chemostats}). However, only from the new Rayleighian (\ref{eq:rayleigian_Fsdot}) we also see that if one chemostats such that
\begin{equation}
\mu^\mathrm{c}_y = \sum_{\kappa_\mathrm{b}} \mu_{\kappa_\mathrm{b}}^\mathrm{ref}\ell_{\kappa_\mathrm{b} y}, \label{eq:Fs_gd_condition}
\end{equation} 
one has $\delta \tilde{G}_y/\delta I_y=0$ at $\delta R=0$. Then, condition (\ref{eq:free_energy_minimization_condition}) is fulfilled and the resulting dynamic equations are a gradient dynamics on $F_\mathrm{s}$. In other words, if the external chemical potentials $\mu^\mathrm{c}_y$ can be written in the form (\ref{eq:Fs_gd_condition}) with some coefficients $\mu_{\kappa_\mathrm{b}}^\mathrm{ref}$ then the system relaxes to thermodynamic equilibrium as captured by semi-grand free energy (\ref{eq:Fs_definition}) which is constructed with \textit{exactly} these values of $\mu_{\kappa_\mathrm{b}}^\mathrm{ref}$. We illustrate the application of Eq.~(\ref{eq:Fs_gd_condition}) with simple examples in Appendix \ref{app:reaction_network_example} and refer to Ref.~\citep{AAFE2024jcp} for a related in-depth discussion of the thermodynamics of nonideal reaction diffusion systems.

In this section, we have made two central observations. First, as an application of the general formulation of OVP in Section \ref{sec:proof_w_constraints}, we have seen that chemostatting can be accounted for in OVP by introducing \textit{constrained} exchange fluxes $I_y$ with the chemostats. In general, the resulting system is then subject to nonequilibrium driving reflected by the constraints and no Lyapunov functional exists. However, second, we have seen that when the chemostats fulfill condition Eq.~(\ref{eq:Fs_gd_condition}) there indeed exists a thermodynamically meaningful Lyapunov functional constructed by subtracting energetic contributions of the broken conservation laws, see Eq.~(\ref{eq:Fs_definition}). In Ref.~\citep{AAFE2024jcp} this is discussed within a more extensive thermodynamic framework formulated specifically for open reaction-diffusion systems. Here, we have instead employed a constrained OVP to obtain this result. We emphasize that the construction of the semi-grand free energy (\ref{eq:Fs_definition}) is based on purely thermodynamic reasoning. We next show that analogous Lyapunov functionals can be constructed also for other open chemostatted systems that go beyond the considered reaction-diffusion systems.
 
\section{OVP for general chemostatted open systems} \label{sec:chemostats_general}
\subsection{General setup: Structure of Rayleighian}
\label{sec:chemostats_general_R}
We now consider OVP for a general, possibly reactive, isothermal open system that is in contact with chemostats. The system is at temperature $T$. Besides chemical reactions or similar interconversion processes between species, this may comprise various physical effects and features including but not limited to: advective motion, elasticity, sharp or diffusive interfaces, phase separation, as well as surface tension effects and capillarity. We assume that chemostatting is the only source of nonequilibrium driving. Specifically, without chemostatting the system is closed and relaxational and no external work is performed such that the free energy $F$ is minimized. This excludes,~e.g., nonequilibrium driving via \textit{mechanical} work such as repeated enforced compression and expansion. As in Section \ref{sec:chemostats_RD}, we distinguish the sets of internal species $X$ and external chemical species $Y$, where only the latter are exchanged with the chemostats and with the indexing convention as before. We assume that the time derivative of the free energy splits up as 
\begin{equation}
\ddt{F} = -\sum_\rho \langle X_\rho, J_\rho \rangle_\rho + \sum_y\langle \mu_y, I_y\rangle_y. \label{eq:generic_Fdot_chemostats}
\end{equation}
Here, the index $\rho$ runs over all (irreversible) processes except the exchange with the chemostats. The first term represents the pairings between fluxes and forces discussed in Sections \ref{sec:general_recipe}. The second term represents the chemostat exchange, where $I_y$ are the exchange fluxes and $\mu_y$ are the chemical potentials of the corresponding external species. The nondegenerate bilinear forms $\langle \cdot, \cdot\rangle_y$ represent, for instance, volume or surface integrals over the product of $\mu_y$ and $I_y$. They may also be a superposition of both integral types,~e.g., when there is reactive exchange between bulk phases and an interface, see Section \ref{sec:swimmers}. The corresponding expression for the reaction-diffusion case in Section \ref{sec:chemostats_RD} is Eq.~(\ref{eq:Fdot_RD_chemostats}), where $\langle \mu_y, I_y\rangle_y$ are simply volume integrals over the product of $\funcd{F}{c_y}$ and $I_y$. The structure (\ref{eq:generic_Fdot_chemostats}) reflects that the system only exchanges free energy with the environment via the transfer of external species,~i.e., the free energy exchange rate with the environment is given by the sum of the chemostat currents $I_y$ weighted by the chemical potentials $\mu_y$. The Rayleighian is
\begin{equation}
R = \ddt{F} + \Phi - \sum_l \hat{G}_l - \sum_y G_y, \label{eq:generic_Rayleighian_chemostats}
\end{equation}
where the dissipation potential $\Phi[\vecg{\psi},\vecg{J}]$ depends on the state variables $\vecg{\psi}=(\psi_i)$ and the fluxes $\vecg{J}=(J_\rho)$. The third term represents all imposed constraints except chemostatting and, possibly, boundary conditions for the balance equations of the chemical species. The latter should reflect that the system is closed without chemostatting and we assume that these boundary conditions are incorporated in Eq.~(\ref{eq:generic_Rayleighian_chemostats}) directly,~e.g., by eliminating boundary terms in $\ddt{F}$ and $\Phi$. This allows us to meaningfully discuss the chemical conservation laws of the system already at the level of the Rayleighian before minimization. We further assume that the constraint contributions $\hat{G}_l[\vecg{\psi},\vecg{J},\lambda_l]$ with associated Lagrange multipliers $\lambda_l(\vec{x},t)$ fulfill Eq.~(\ref{eq:free_energy_minimization_condition}),~i.e., they do not directly affect dissipation of $F$. This reflects that the system can only be driven out of equilibrium by chemostatting and no other forms of external work are present. We emphasize that $\Phi[\vecg{\psi},\vecg{J}]$ and $\hat{G}_l[\vecg{\psi},\vecg{J},\lambda_l]$ do not depend on the exchange fluxes $I_y$. This reflects that the exchange of external species with the chemostats does not produce entropy,~i.e., it is reversible. The final term represents the chemostatting constraints $G_y[I_y, \mu^\mathrm{c}_y]$ which take the form
\begin{equation}
G_y[I_y, \mu^\mathrm{c}_y] = \langle \mu^\mathrm{c}_y(\vec{x},t), I_y-I_y^\mathrm{c}(\vec{x},t)\rangle_y, \label{eq:generic_chemostat_constraints}
\end{equation}
where $\mu_y^\mathrm{c}(\vec{x},t)$ are the Lagrange multipliers and $I_y^\mathrm{c}(\vec{x},t)$ are the externally imposed chemostat currents. The dynamic equations are then obtained by minimizing Eq.~(\ref{eq:generic_Rayleighian_chemostats}) with respect to all $J_\rho, I_y, \lambda_l$ and $\mu_y^\mathrm{c}$. In particular, we find 
\begin{equation}
\begin{aligned}
I_y &= I_y^\mathrm{c}(\vec{x},t),\\
\mu_y &= \mu_y^\mathrm{c}(\vec{x},t),
\end{aligned}
\end{equation}
that is, the exchange fluxes $I_y$ are simply equal to their externally imposed values $I_y^\mathrm{c}(\vec{x},t)$ and the Lagrange multipliers $\mu_y^\mathrm{c}(\vec{x},t)$ are equal to the chemical potentials $\mu_y$ of the external species.  Normally, as in Section \ref{sec:chemostats_RD}, the currents $I_y$ directly enter the balance equations of the chemical species such that imposing their values $I_y^\mathrm{c}\xt$ externally allows one to also prescribe the respective chemical concentrations. This also controls their chemical potentials $\mu_y^\mathrm{c}\xt$. Using the analogue of Eq.~(\ref{eq:free_energy_dissipation_w_constraint_general})  for multiple constraints, at the minimum of Eq.~(\ref{eq:generic_Rayleighian_chemostats}) we obtain for the time derivative of $F$ 
\begin{equation}
\ddt{F} = \underbrace{-(\Phi[\vecg{\psi}, \vecg{J}]+\Phi^*[\vecg{\psi}, \vecg{X}^\mathrm{eff}])}_{\leq 0} + \sum_y \langle \mu_y^\mathrm{c},I^\mathrm{c}_y\rangle_y, \label{eq:generic_Fdot_min_R_chemostats}
\end{equation}
where $\vecg{X}^\mathrm{eff}$ are given analogously to Eq.~(\ref{eq:X_rho_eff}) for the case of multiple constraints. Consequently, due to chemostatting, we generally cannot conclude that $\ddt{F}\leq 0$. As in Section \ref{sec:chemostats_RD}, we can construct a corresponding semi-grand free energy as the appropriate thermodynamic potential in this open setting. To this end, we first define the broken and unbroken conservation laws of the system at the level of the Rayleighian.

\subsection{Conservation laws}
\label{sec:chemostats_general_L}
In what follows, we restrict ourselves to \textit{chemical conservation laws} since the only exchange with the environment is via chemostats. For the closed system, they correspond to certain quantities $L[\vecg{\psi}]$ that are linear superpositions of the particle numbers $N_i[\vecg{\psi}]$ of the chemical species,
\begin{equation}
L[\vecg{\psi}] = \sum_i \ell_i N_i[\vecg{\psi}],\label{eq:chemical_conservation_law_general}
\end{equation}
with $\ddt{L}[\vecg{\psi}]=0$ when $I_y=0$ for all $y$. The constant coefficients $\ell_i$ are determined from the provided balance equations of the chemical species and the associated boundary conditions. The specific expressions for $N_i[\vecg{\psi}]$ depend on the system of interest but are often volume or surface integrals over chemical concentrations. As in Section \ref{sec:chemostats_RD}, the conserved quantities $L[\vecg{\psi}]$ span a finite-dimensional vector space $\mathcal{L}$. For the chemostatted system with $I_y\neq 0$ in general, some of the conservation laws $L[\vecg{\psi}]\in \mathcal{L}$ are broken with $\ddt{L}[\vecg{\psi}]\neq 0$. The splitting discussed in  \ref{sec:chemostats_RD} into the subspaces of unbroken and broken conservation laws applies with $\mathcal{L} = \mathcal{L}_\mathrm{u} \bigoplus \mathcal{L}_\mathrm{b}$, where $\mathcal{L}_\mathrm{u}$ and $\mathcal{L}_\mathrm{b}$ are defined as in Section \ref{sec:chemostats_RD}. 

We further define the number of \textit{independent} broken conservation laws as
\begin{equation}
n_\mathrm{b} = \dim \mathcal{L}_{b}.\label{eq:n_b_definition}
\end{equation}
Although $\mathcal{L}_\mathrm{b}$ does not contain every broken conservation law (see Section \ref{sec:chemostats_RD}), this definition is meaningful in the sense that we have 
\begin{equation}
n_\mathrm{u} + n_\mathrm{b} =n_\mathrm{c}, \label{eq:cons_laws_dims}
\end{equation}
where $n_\mathrm{u} = \dim \mathcal{L}_\mathrm{u}$ and $n_\mathrm{c}= \dim \mathcal{L}$ are the number of independent unbroken conservation laws in the chemostatted case and the number of independent conservation laws of the closed system, respectively. We also define $n_\mathrm{e}$ as the number of external species,~i.e., $n_\mrm{e}$ is equal to the number of elements in $Y$. We remark that we have not introduced the above quantities in Section \ref{sec:chemostats_RD} as they are not necessary to obtain Eq.~(\ref{eq:Fs_gd_condition}). However, particularly the number of independent broken conservation laws $n_\mrm{b}$ and the number of external species $n_\mrm{e}$ are crucial for an appropriate formulation of the second law of thermodynamics in the general chemostatted open case, see Sections \ref{sec:chemostats_general_muref} and \ref{sec:chemostats_general_second_law}.

Next, we make the crucial \textit{assumption} that the time derivative of any element $L[\vecg{\psi}] \in \mathcal{L}$ can be expressed as
\begin{equation}
\ddt{L}[\vecg{\psi}] = \sum_y\langle\ell_{y},I_y\rangle_y, \label{eq:generic_L_dot_chemostats}
\end{equation}
by using only the balance equations of the chemical species in the chemostatted case and the associated boundary conditions. The coefficients $\ell_y$ are the coefficients of the particle numbers $N_y[\vecg{\psi}]$ of the external species in Eq.~(\ref{eq:chemical_conservation_law_general}). The broken conservation laws are then precisely those quantities $L[\vecg{\psi}]\in \mathcal{L}$ with $\ell_y\neq 0$ for at least some external species. We highlight that the bilinear forms $\langle \cdot, \cdot\rangle_y$ in  Eq.~(\ref{eq:generic_L_dot_chemostats}) are the same as the ones appearing in Eqs.~(\ref{eq:generic_Fdot_chemostats}) and (\ref{eq:generic_chemostat_constraints}). Physically, this reflects that the \enquote{mechanisms} by which free energy $F$ and the quantities $L[\vecg{\psi}]$ are exchanged with the environment are the same,~i.e., they are exchanged only via the transfer of external species. We now choose a basis of $\mathcal{L}_\mathrm{b}$ which consists of elements $L_{\kappa_\mathrm{b}}[\vecg{\psi}]\in\mathcal{L}_\mathrm{b}$ (see the final Remark in Appendix \ref{app:reaction_network_example} for details on how to obtain such a basis in general). Note that the number of basis elements is equal to $n_\mathrm{b}$. According to Eq.~(\ref{eq:generic_L_dot_chemostats}) their time derivative is given by
\begin{equation}
\ddt{L}_{\kappa_\mathrm{b}}[\vecg{\psi}] = \sum_y\langle\ell_{\kappa_\mathrm{b} y},I_y\rangle_y, \label{eq:generic_L_kappa_b_dot_chemostats}
\end{equation}
where the matrix $\tensg{\ell}=(\ell_{\kappa_\mathrm{b} y})$ comprises the coefficients of the particle numbers $N_y[\vecg{\psi}]$ of the external species for each $L_{\kappa_\mathrm{b}}$ in Eq.~(\ref{eq:chemical_conservation_law_general}). For any $\kappa_\mathrm{b}$ we have $\ell_{\kappa_\mathrm{b} y}\neq 0$ for at least some $y$ since $L_{\kappa_\mathrm{b}}[\vecg{\psi}]$ are broken conservation laws. It can be further shown that the row vectors $\vecg{\ell}_{\kappa_\mathrm{b}}=(\ell_{\kappa_\mathrm{b} y})$ (comprising the entries of row $\kappa_\mathrm{b}$ of $\tensg{\ell}$) are linearly independent.\footnote{For the proof, consider any linear combination $L[\vecg{\psi}] = \sum_{\kappa_\mathrm{b}}d_{\kappa_\mathrm{b}} L_{\kappa_\mathrm{b}}[\vecg{\psi}]$, where $d_{\kappa_\mathrm{b}}$ are constant coefficients. Assuming that $d_{\kappa_\mathrm{b}}\neq 0$ for some $\kappa_\mathrm{b}$, we have $L[\vecg{\psi}]\neq 0$ since the quantities $L_{\kappa_\mathrm{b}}[\vecg{\psi}]$ are linearly independent basis elements. Then, $L[\vecg{\psi}]\in \mathcal{L}_\mathrm{b}$ is a broken conservation law. This directly implies $\ddt{L}[\vecg{\psi}]= \sum_y\langle\sum_{\kappa_\mathrm{b}}d_{\kappa_\mathrm{b}}\ell_{\kappa_\mathrm{b} y},I_y\rangle_y\neq 0$ in general, where we have used Eq.~(\ref{eq:generic_L_kappa_b_dot_chemostats}). It is then necessary that $\sum_{\kappa_\mathrm{b}}d_{\kappa_\mathrm{b}}\ell_{\kappa_\mathrm{b} y}\neq 0$ for some $y$. That is, the row vectors $\vecg{\ell}_{\kappa_\mathrm{b}}$ are linearly independent. For related proofs, see Section V C of Ref.~\cite{RaEs2016prx} and Section 4.6.4 of Ref.~\cite{ABCD2024spln}.} For the reaction-diffusion systems considered in Section \ref{sec:chemostats_RD}, the coefficients $\ell_{\kappa_\mathrm{b} y}$ are the external species entries of the left zero-eigenvectors of the stoichiometric matrix. However, relation (\ref{eq:generic_L_kappa_b_dot_chemostats}) is more general in the sense that $\ell_{\kappa_\mathrm{b} y}$ need not be related to genuine chemical reactions. They could also be related to other conversion processes between formally distinct species,~e.g., evaporation/condensation, adsorption/desorption or imbibition/desiccation. In such cases, we nevertheless call the system \enquote{reactive}. Further, for a nonreacting open system (i.e., without any interconversion between species) each external species corresponds to an independent broken conservation law and, for an appropriate choice of $L_{\kappa_\mathrm{b}}[\vecg{\psi}]$, the coefficient matrix $\tensg{\ell}=(\ell_{\kappa_\mathrm{b} y})$ is simply the $n_\mathrm{e}\times n_\mathrm{e}$-dimensional unit matrix.\footnote{To see this, we use that the number of external species $n_\mathrm{e}$ is always equal to or larger than the number of broken conservation laws $n_\mathrm{b}$,~i.e., we have $n_\mathrm{e}\geq n_\mathrm{b}$. This follows from the linear independence of the row vectors $\vecg{\ell}_{\kappa_\mathrm{b}}$ or, equivalently, from the fact that the coefficient matrix $\tensg{\ell}$ has rank $n_\mathrm{b}$. Since the rank must always be smaller than or equal to the number of columns (external species), one immediately has $n_\mathrm{b} \leq n_\mathrm{e}$. Also see Section V H of Ref.~\cite{PoEs2014jcp} and Section II D of Ref.~\cite{RaEs2016prx}. Further, in a closed nonreactive system species are not interconverted by definition and all particle numbers $N_i[\vecg{\psi}]$ are conserved. In the open case, chemostatting any external species $C_y \in Y$ must then break at least one independent conservation law, namely, the particle number $N_y[\vecg{\psi}]$ of that species. Therefore, we have at least as many independent broken conservation laws as external species,~i.e., we have $n_\mathrm{b} \geq n_\mathrm{e}$. In total, it follows that $n_\mathrm{b} = n_\mathrm{e}$ such that we have exactly as many external species as independent broken conservation laws. We can therefore simply choose $N_y[\vecg{\psi}]$ as basis elements of $\mathcal{L}_\mathrm{b}$. That is, we set $L_{\kappa_\mathrm{b}}[\vecg{\psi}]=\sum_{y} \delta_{\kappa_\mathrm{b} y}N_y[\vecg{\psi}]$ where $\delta_{\kappa_\mathrm{b} y}$ is the Kronecker delta. Note that this step may require rearranging the species labels. We thus have the coefficient matrix $\tensg{\ell}=(\delta_{\kappa_\mathrm{b} y})$,~i.e., it is the $n_\mathrm{e}\times n_\mathrm{e}$-dimensional unit matrix.  \label{fn:nonreacting_unity_matrix}} 

\subsection{Semi-grand free energy}
\label{sec:chemostats_general_Fs}
We are now equipped to construct an appropriate thermodynamic potential in the open chemostatted case. To ensure that thermodynamic equilibrium can be attained in principle, we assume uniform constant chemostatting,~i.e., we have $\mu^\mathrm{c}_y=\mathrm{const.}$ by an appropriate choice of $I_y^\mathrm{c}\xt$. We later comment on the more general case where $\mu^\mathrm{c}_y(\vec{x},t)$ vary in space and time. For the semi-grand free energy we make the ansatz
\begin{equation}
F_\mathrm{s} = F - \sum_{\kappa_\mathrm{b}} \mu_{\kappa_\mathrm{b}}^\mathrm{ref} L_{\kappa_\mathrm{b}}, \label{eq:generic_Fs_chemostats}
\end{equation}
where $\mu_{\kappa_\mathrm{b}}^\mathrm{ref}$ are constant reference chemical potentials. As in Section \ref{sec:chemostats_RD}, Eq.~(\ref{eq:generic_Fs_chemostats}) is analogous to the construction of a grand potential,~i.e., substracting from the free energy the energetic contributions of quantities that are exchanged with the chemostats. It generally comprises all \textit{physically reasonable} candidates for thermodynamic potentials in the open case. From Eqs.~(\ref{eq:generic_Fdot_chemostats}) and (\ref{eq:generic_L_kappa_b_dot_chemostats}), it directly follows that
\begin{equation}
\begin{aligned}
\ddt{F}_\mathrm{s} &=\ddt{F}-\sum_{\kappa_\mathrm{b}}\sum_y\langle \mu_{\kappa_\mathrm{b}}^\mathrm{ref}\ell_{\kappa_\mathrm{b} y},I_y\rangle_y,\\
&= -\sum_\rho \langle X_\rho, J_\rho \rangle_\rho + \sum_y\langle \mu_y-\sum_{\kappa_\mathrm{b}} \mu_{\kappa_\mathrm{b}}^\mathrm{ref}\ell_{\kappa_\mathrm{b} y}, I_y\rangle_y,
\end{aligned}
\label{eq:generic_Fsdot_chemostats}
\end{equation}
and we define the corresponding Rayleighian 
\begin{equation}
\tilde{R} = \ddt{F}_\mathrm{s} + \Phi- \sum_l \hat{G}_l - \sum_y \tilde{G}_y, \label{eq:generic_Rayleighian_tilde_chemostats}
\end{equation}
where $\Phi[\vecg{\psi},\vecg{J}]$ and $\hat{G}_l[\vecg{\psi},\vecg{J},\lambda_l]$ are as before. The chemostat constraints are now
\begin{equation}
\tilde{G}_y[I_y, \tilde{\mu}_y^\mathrm{c}] = \langle \tilde{\mu}^\mathrm{c}_y, I_y-I_y^\mathrm{c}(\vec{x},t)\rangle_y, \label{eq:generic_chemostat_constraints_tilde}
\end{equation}
with the new Lagrange multipliers 
\begin{equation}
\tilde{\mu}_y^\mathrm{c}=\mu^\mathrm{c}_y-\sum_{\kappa_\mathrm{b}} \mu_{\kappa_\mathrm{b}}^\mathrm{ref}\ell_{\kappa_\mathrm{b} y}.\label{eq:muc_y_tilde}
\end{equation}
As in Section \ref{sec:chemostats_RD}, Eq.~(\ref{eq:muc_y_tilde}) does not restrict the values of $\tilde{\mu}_y^\mathrm{c}$ as the constants $\mu^\mathrm{c}_y$ are arbitrary. Minimizing Eq.~(\ref{eq:generic_Rayleighian_tilde_chemostats}) with respect to all $J_\rho, I_y, \lambda_l$ and $\tilde{\mu}_y^\mathrm{c}$ yields \textit{by construction} the same set of equations as the minimization of Eq.~(\ref{eq:generic_Rayleighian_chemostats}). However, we now find
\begin{equation}
\ddt{F}_\mathrm{s} = \underbrace{-(\Phi[\vecg{\psi}, \vecg{J}]+\Phi^*[\vecg{\psi}, \vecg{X}^\mathrm{eff}])}_{\leq 0} + \dot{W}_\mathrm{nc} \label{eq:generic_Fsdot_min_R_chemostats}
\end{equation}
where we have identified the nonconservative work rate \cite{APFE2021jcp,AAFE2024jcp}
\begin{equation}
\dot{W}_\mathrm{nc} = \sum_y\langle \mu_y^\mathrm{c}-\sum_{\kappa_\mathrm{b}} \mu_{\kappa_\mathrm{b}}^\mathrm{ref}\ell_{\kappa_\mathrm{b} y}, I_y^\mathrm{c}(\vec{x},t)\rangle_y, \label{eq:generic_Wdot_nc}
\end{equation}
reflecting the external work performed by the chemostats that cannot be \enquote{transformed away} by the ansatz (\ref{eq:generic_Fs_chemostats}). Note that $\dot{W}_\mathrm{nc}$ did not appear in Section \ref{sec:chemostats_RD} because there, we refrained from explicitly writing out the analogue of Eq.~(\ref{eq:generic_Fsdot_min_R_chemostats}). We see that the semi-grand free energy (\ref{eq:generic_Fs_chemostats}) is a Lyapunov functional when $\dot{W}_\mathrm{nc}=0$. In general, this is only ensured when the condition
\begin{equation}
\mu_y^\mathrm{c}=\sum_{\kappa_\mathrm{b}} \mu_{\kappa_\mathrm{b}}^\mathrm{ref}\ell_{\kappa_\mathrm{b} y} \label{eq:generic_uni_const_chemostatting_passive_condition}
\end{equation}
holds. 

Let us recollect what we have shown so far. Going beyond the reaction-diffusion systems considered in Section \ref{sec:chemostats_RD}, we have seen under quite general assumptions, encoded in Eqs.~(\ref{eq:generic_Fdot_chemostats}),~(\ref{eq:generic_Rayleighian_chemostats}) and (\ref{eq:generic_L_dot_chemostats}), that even in the chemostatted case there exist Lyapunov functionals $F_\mathrm{s}$ which are directly derived from the free energy by subtracting energetic contributions reflecting chemostatting, see Eq.~(\ref{eq:generic_Fs_chemostats}). Such a Lyapunov functional $F_\mathrm{s}$ exists when the chemostats fulfill condition (\ref{eq:generic_uni_const_chemostatting_passive_condition}). 
This is sufficient to determine an appropriate thermodynamic potential when the system is not driven. That is, if for a given set of chemostatted chemical potentials $\mu_y^\mathrm{c}$ there exists a set of $\mu_{\kappa_\mathrm{b}}^\mathrm{ref}$ such that condition (\ref{eq:generic_uni_const_chemostatting_passive_condition}) holds, one may simply use these $\mu_{\kappa_\mathrm{b}}^\mathrm{ref}$ to construct the appropriate semi-grand free energy via (\ref{eq:generic_Fs_chemostats}) with $\ddt{F}_\mathrm{s}\leq 0$. However, we would like to also obtain a formulation of the second law of thermodynamics in the nonrelaxational case,~e.g., to quantify the strength of nonequilibrium driving. The chemostatted chemical potentials $\mu_y^\mathrm{c}$ will then generally not fulfill condition (\ref{eq:generic_uni_const_chemostatting_passive_condition}) and it is not directly apparent what the appropriate thermodynamic potential is,~i.e., how to choose the coefficients $\mu_{\kappa_\mathrm{b}}^\mathrm{ref}$ in Eq.~(\ref{eq:generic_Fs_chemostats}). In fact, even if we find $\dot{W}_\mathrm{nc}\neq 0$ for a \textit{particular} choice of $\mu^\mathrm{ref}_{\kappa_\mathrm{b}}$ it is not possible to directly conclude that the system is subject to genuine nonequilibrium driving -- we simply could have chosen the \enquote{wrong} set of reference potentials, while some other combination of $\mu^\mathrm{ref}_{\kappa_\mathrm{b}}$ exists such that Eq.~(\ref{eq:generic_uni_const_chemostatting_passive_condition}) holds. 

Therefore, we would like to obtain a criterion for the \enquote{right} choice of $\mu^\mathrm{ref}_{\kappa_\mathrm{b}}$ such that $\dot{W}_\mathrm{nc}\neq 0$ in Eqs.~(\ref{eq:generic_Fsdot_min_R_chemostats}), (\ref{eq:generic_Wdot_nc}) indeed indicates that the system is driven out of equilibrium,~i.e., it can be deemed active.

\subsection{Reference chemical potentials}
\label{sec:chemostats_general_muref}
To obtain such a criterion, let us revisit condition (\ref{eq:generic_uni_const_chemostatting_passive_condition}). Using the linear independence of the row vectors $\vecg{\ell}_{\kappa_\mathrm{b}}$ [comprising the entries of row $\kappa_\mathrm{b}$ of $\tensg{\ell}=(\ell_{\kappa_\mathrm{b} y})$] it can be shown that the number of external species $n_\mathrm{e}$ is always greater than or equal to the number of broken conservation laws $n_\mathrm{b}$. That is, we have $n_\mathrm{e}\geq n_\mathrm{b}$, for a proof see Footnote \ref{fn:nonreacting_unity_matrix}. Note that $n_\mathrm{b}$ is also equal to the number of row vectors $\vecg{\ell}_{\kappa_\mathrm{b}}$. The right-hand side of (\ref{eq:generic_uni_const_chemostatting_passive_condition}) is simply a linear combination of these row vectors with coefficients $\mu^\mathrm{ref}_{\kappa_\mathrm{b}}$. Because we have $n_\mathrm{e} \geq n_\mathrm{b}$ in general, there are not enough coefficients $\mu^\mathrm{ref}_{\kappa_\mathrm{b}}$ to represent \textit{any} set of $\mu_y^\mathrm{c}$ (otherwise, a Lyapunov functional would always exist). However, we can choose a subset $Y_\mathrm{p} \subseteq Y$ consisting of only $n_\mathrm{b}$ external species such that the reduced coefficient matrix $\tensg{\tilde{\ell}}=(\ell_{\kappa_\mathrm{b} y_\mathrm{p}})$ is square and invertible, where $y_\mathrm{p}$ labels the species in $Y_\mathrm{p}$. This is always possible and amounts to removing columns from $\tensg{\ell}$ until it is square while retaining its full rank $n_\mathrm{b}$. We remark that the choice of retained columns (species) is not unique. Physically, finding such a set $Y_\mathrm{p}$ corresponds to finding a smallest subset of external species such that the number of independent broken conservation laws remains unchanged \citep{AAFE2024jcp}. For such a subset of species, called a set of \textit{potential species} in Refs.~\citep{APFE2021jcp,AAFE2024jcp,ABCD2024spln}, any set of chemostatted chemical potentials $\mu_{y_\mathrm{p}}^\mathrm{c}$ can be represented by the linear combination
\begin{equation}
\mu_{y_\mathrm{p}}^\mathrm{c} = \sum_{\kappa_\mathrm{b}} \mu^\mathrm{ref}_{\kappa_\mathrm{b}}\ell_{\kappa_\mathrm{b} y_\mathrm{p}},\label{eq:potential_species_linear_superposition}
\end{equation}
with the coefficients
\begin{equation}
\mu^\mathrm{ref}_{\kappa_\mathrm{b}}= \sum_{y_\mathrm{p}} \mu_{y_\mathrm{p}}^\mathrm{c}\hat{\ell}_{y_\mathrm{p} \kappa_\mathrm{b}},\label{eq:mu_ref_potential_species}
\end{equation}
because $\tensg{\tilde{\ell}}$ is square and invertible. The coefficients $\hat{\ell}_{y_\mathrm{p} \kappa_\mathrm{b}}$ are the entries of the inverse of $\tensg{\tilde{\ell}}$. We thus see that the subset of chemical potentials $\mu_{y_\mathrm{p}}^\mathrm{c}$ already fully determines the coefficients $\mu^\mathrm{ref}_{\kappa_\mathrm{b}}$ in Eq.~(\ref{eq:generic_uni_const_chemostatting_passive_condition}). That is, Eq.~(\ref{eq:mu_ref_potential_species}) is a \textit{necessary condition} for Eq.~(\ref{eq:generic_uni_const_chemostatting_passive_condition}). Whether Eq.~(\ref{eq:generic_uni_const_chemostatting_passive_condition}) is then indeed fulfilled for all $\mu_y^\mathrm{c}$ depends on the chemical potentials $\mu_{y_\mathrm{f}}^\mathrm{c}$ of the remaining chemostatted species $C_{y_\mathrm{f}}\in Y_\mathrm{f}$, labeled by $y_\mathrm{f}$. The corresponding set $Y_\mathrm{f} = Y\backslash Y_\mathrm{p}$ is called the set of \textit{force species} in Refs.~\citep{APFE2021jcp,AAFE2024jcp,ABCD2024spln}. 

\subsection{Second law of thermodynamics for chemostatted open systems}
\label{sec:chemostats_general_second_law}
We now have everything in place to formulate an appropriate second law of thermodynamics to quantify genuine nonequilibrium driving. We first assume uniform constant chemostatting and generalize our statements afterwards. As discussed in Refs.~\cite{APFE2021jcp} and \cite{AAFE2024jcp} for the reaction and reaction-diffusion cases, respectively, to obtain an appropriate semi-grand free energy when presented with a set of chemostatted chemical potentials $\mu_y^\mathrm{c}$, we identify a subset of potential species $Y_\mathrm{p}$ with chemical potentials $\mu^\mathrm{c}_{y_\mathrm{p}}$ and choose the reference potentials as in Eq.~(\ref{eq:mu_ref_potential_species}). We illustrate this procedure for some simple reaction networks in Appendix \ref{app:reaction_network_example}, also see the examples given in Refs.~\cite{APFE2021jcp, AAFE2024jcp}. The semi-grand free energy is then
\begin{equation}
F_\mathrm{s} = F - \sum_{\kappa_\mathrm{b}} \mu_{\kappa_\mathrm{b}}^\mathrm{ref} L_{\kappa_\mathrm{b}} \label{eq:generic_Fs_w_y_p},
\end{equation}
with $\mu_{\kappa_\mathrm{b}}^\mathrm{ref}$ given by Eq.~(\ref{eq:mu_ref_potential_species}). From Eq.~(\ref{eq:generic_Fsdot_min_R_chemostats}) we have
\begin{equation}
-T\dot{\Sigma}=\ddt{F}_\mathrm{s}-\dot{W}_\mathrm{nc} \leq 0 \label{eq:second_law_uni_const_chemostatting}
\end{equation}
where we have identified the entropy production rate $\dot{\Sigma} = \frac{1}{T}(\Phi[\vecg{\psi}, \vecg{J}]+\Phi^*[\vecg{\psi}, \vecg{X}^\mathrm{eff}])$ (see Sections \ref{sec:proof}, \ref{sec:proof_w_constraints}) and $\dot{W}_\mathrm{nc}$ is given by Eq.~(\ref{eq:generic_Wdot_nc}). For $\dot{W}_\mathrm{nc}=0$ the semi-grand free energy $F_\mathrm{s}$ is a Lyapunov functional and the system is relaxational. We emphasize that \textit{if} for a given set of $\mu_y^\mathrm{c}$ we have $\dot{W}_\mathrm{nc}=0$ in Eq.~(\ref{eq:second_law_uni_const_chemostatting}) exists, then the corresponding reference potentials $\mu_{\kappa_\mathrm{b}}^\mathrm{ref}$ in (\ref{eq:generic_Fs_w_y_p}) \textit{must} be given by Eq.~(\ref{eq:mu_ref_potential_species}). This is a direct consequence of the linear algebra discussed in the context of Eqs.~(\ref{eq:potential_species_linear_superposition}) and (\ref{eq:mu_ref_potential_species}). In other words, if $\dot{W}_\mathrm{nc}\neq 0$ in Eq.~(\ref{eq:second_law_uni_const_chemostatting}) with $\mu_{\kappa_\mathrm{b}}^\mathrm{ref}$ given by Eq.~(\ref{eq:mu_ref_potential_species}) it is certain that no other combination of $\mu_{\kappa_\mathrm{b}}^\mathrm{ref}$ exists where $\dot{W}_\mathrm{nc}=0$. Taken together, Eqs.~(\ref{eq:generic_Wdot_nc}), (\ref{eq:mu_ref_potential_species}), (\ref{eq:generic_Fs_w_y_p}) and (\ref{eq:second_law_uni_const_chemostatting}) therefore genuinely quantify nonequilibrium driving and are indeed an appropriate formulation of the second law of thermodynamics in the open case. We further note that Eq.~(\ref{eq:generic_Wdot_nc}) now simplifies to 
\begin{equation}
\dot{W}_\mathrm{nc} = \sum_{y_\mathrm{f}}\langle \mu_{y_\mathrm{f}}^\mathrm{c}-\sum_{\kappa_\mathrm{b}}\mu_{\kappa_\mathrm{b}}^\mathrm{ref}\ell_{\kappa_\mathrm{b} y_\mathrm{f}}, I_{y_\mathrm{f}}^\mathrm{c}(\vec{x},t)\rangle_{y_\mathrm{f}},
\label{eq:generic_Wdot_nc_uni_const_2}
\end{equation}
where we have used that $\mu_{y_\mathrm{p}}^\mathrm{c}-\sum_{\kappa_\mathrm{b}}\mu_{\kappa_\mathrm{b}}^\mathrm{ref}\ell_{\kappa_\mathrm{b} y_\mathrm{p}}=0$ holds for the potential species by construction, see Eq.~(\ref{eq:potential_species_linear_superposition}). For uniform constant chemostatting, nonequilibrium driving thus only arises from the force species $Y_\mrm{f}$. Physically, if we have $\dot{W}_\mrm{nc}\neq 0$ in Eq.~(\ref{eq:generic_Wdot_nc_uni_const_2}), the chemical potentials of the force species do not match the values they would assume at thermodynamic equilibrium if the force species were not chemostatted \cite{APFE2021jcp, AAFE2024jcp}. That is, $\dot{W}_\mrm{nc}\neq 0$ reflects that the chemostats impose chemical potential values that are \textit{mutually incompatible} at thermodynamic equilibrium. For uniform constant chemostatting, only then the open system is driven out of thermodynamic equilibrium.

As announced, we now turn to the more general setting where $\mu_y^\mathrm{c}(\vec{x},t)$ may be spatio-temporally modulated. Naturally, this includes uniform constant chemostatting as a special case. The appropriate semi-grand free energy is still given by Eq.~(\ref{eq:generic_Fs_w_y_p}) but the reference potentials $\mu_{\kappa_\mathrm{b}}^\mathrm{ref}(t)$ become time-dependent (cf.~Ref.~\cite{AAFE2024jcp}),
\begin{equation}
\mu_{\kappa_\mathrm{b}}^\mathrm{ref}(t)=\sum_{y_\mathrm{p}} \mu_{y_\mathrm{p}}^\mathrm{c}(\vec{x}_{y_\mathrm{p}, 0}, t)\hat{\ell}_{y_\mathrm{p} \kappa_\mathrm{b}},\label{eq:mu_ref_general}
\end{equation}
where $\vec{x}_{y_\mathrm{p}, 0}$ is an arbitrary but fixed point in space where the chemical potential $\mu_{y_\mathrm{p}}^\mathrm{c}(\vec{x},t)$ is defined (e.g., for surfactants confined to an interface, $\vec{x}_{y_\mathrm{p}, 0}$ may only be a point on that interface). Note that the reference potentials \textit{must} be spatially uniform. This is necessary since $\mu_{\kappa_\mathrm{b}}^\mathrm{ref}(t)$ encode the instantaneous equilibrium conditions of the system, see Eqs.~(\ref{eq:w_nc_w_driv_general}), and it follows from basic thermodynamic considerations that all chemical potentials must be uniform at equilibrium \citep{Callen1988}. We further justify Eq.~(\ref{eq:mu_ref_general}) below. Instead of Eq.~(\ref{eq:second_law_uni_const_chemostatting}), we now have for the second law of thermodynamics
\begin{equation}
-T\dot{\Sigma} = \ddt{F}_\mathrm{s}-\dot{W}_\mathrm{nc} -\dot{W}_\mathrm{driv}\leq 0, \label{eq:second_law_general_chemostatting}
\end{equation}
with $\dot{\Sigma}$ as in Eq.~(\ref{eq:second_law_uni_const_chemostatting}) and where the nonconservative and driving work rates read
\begin{equation}
\begin{aligned}
\dot{W}_\mathrm{nc} &= \sum_y\langle \mu_y^\mathrm{c}(\vec{x},t)-\sum_{\kappa_\mathrm{b}}\mu_{\kappa_\mathrm{b}}^\mathrm{ref}(t)\ell_{\kappa_\mathrm{b} y}, I_y^\mathrm{c}(\vec{x},t)\rangle_y,\\
\dot{W}_\mathrm{driv} &= -\sum_{\kappa_\mathrm{b}} \ddt{\mu}_{\kappa_\mathrm{b}}^\mathrm{ref} L_{\kappa_\mathrm{b}}.
\end{aligned}\label{eq:w_nc_w_driv_general}
\end{equation}
Eqs.~(\ref{eq:second_law_general_chemostatting}) and (\ref{eq:w_nc_w_driv_general}) are obtained via OVP analogously to the case of uniform constant chemostatting by using time-dependent reference potentials $\mu_{\kappa_\mathrm{b}}^\mathrm{ref}(t)$ in Eq.~(\ref{eq:generic_Fs_chemostats}) which are set to the values in Eq.~(\ref{eq:mu_ref_general}) \textit{after} minimization. We see that for general chemostatting, there are now two distinct contributions from nonequilibrium driving in Eq.~(\ref{eq:second_law_general_chemostatting}). The additional driving work rate $\dot{W}_\mathrm{driv}$ reflects driving via temporally modulated chemostatting. Physically, such driving may continuously shift the conditions for thermodynamic equilibrium in time, thereby preventing relaxation. We further see that the nonconservative work rate $\dot{W}_\mathrm{nc}$ may now be nonzero due to spatial variations of $\mu^\mathrm{c}_y(\vec{x},t)$ since the difference $\mu_y^\mathrm{c}(\vec{x},t)-\sum_{\kappa_\mathrm{b}}\mu_{\kappa_\mathrm{b}}^\mathrm{ref}(t)\ell_{\kappa_\mathrm{b} y}$ is with respect to the \textit{spatially uniform} reference potentials $\mu_{\kappa_\mathrm{b}}^\mathrm{ref}(t)$. This corresponds to nonequilibrium driving via spatial gradients of the chemostatted chemical potentials $\mu_y^\mathrm{c}(\vec{x},t)$. Note that when $\mu_y^\mathrm{c}(\vec{x},t)$ are nonuniform the simplification (\ref{eq:generic_Wdot_nc_uni_const_2}) no longer applies,~i.e., nonequilibrium driving may arise from spatial gradients of both force \textit{and} potential species. Lastly, the expression for $\dot{W}_\mathrm{nc}$ in Eq.~(\ref{eq:w_nc_w_driv_general}) also clarifies why the reference potentials in Eq.~(\ref{eq:mu_ref_general}) are given with respect to an \textit{arbitrary} fixed spatial point $\vec{x}_{y_\mathrm{p}, 0}$. Since in Eq.~(\ref{eq:w_nc_w_driv_general}) we generally have $\dot{W}_\mathrm{nc}=0$ only if the $\mu_y^\mathrm{c}(\vec{x},t)$ are spatially uniform, we can be certain that if we have $\dot{W}_\mathrm{nc}=0$ for a particular choice of $\vec{x}_{y_\mathrm{p}, 0}$ this is also true for any other choice because the reference potentials (\ref{eq:mu_ref_general}) are then independent of $\vec{x}_{y_\mathrm{p}, 0}$. Equivalently, if there exists a choice of $\vec{x}_{y_\mathrm{p}, 0}$ such that $\dot{W}_\mathrm{nc}\neq 0$ in Eq.~(\ref{eq:w_nc_w_driv_general}) then this is the case for any choice.

Before proceeding with applications, we summarize the physical and mathematical nature of the results of this section. Ultimately, we have derived formulations for the second law of thermodynamics for general chemostatted open systems that are only driven by chemostats,~i.e., any type of nonchemical work is excluded as nonequilibrium driving. These formulations are analogous to the ones provided in Refs.~\citep{APFE2021jcp,AAFE2024jcp,ABCD2024spln}, but here their scope is significantly more general and goes far beyond the reaction-diffusion case. This generalization is facilitated by employing OVP, allowing us to consistently identify the entropy production rate $\dot{\Sigma}=\frac{1}{T}(\Phi[\vecg{\psi}, \vecg{J}]+\Phi^*[\vecg{\psi}, \vecg{X}^\mathrm{eff}])\geq 0$ in general settings. We further emphasize that while for reaction-diffusion dynamics the relations (\ref{eq:generic_Fdot_chemostats}) and (\ref{eq:generic_L_dot_chemostats}) follow directly from the structure of the dynamic equations, in the general formulation they are instead promoted to central (physically plausible) assumptions that must be verified in each case. These results are of physical nature but they also comprise statements about the existence of Lyapunov functionals in certain cases of chemostatting. Specifically, when Eqs.~(\ref{eq:generic_Fdot_chemostats}), (\ref{eq:generic_Rayleighian_chemostats}) and (\ref{eq:generic_L_dot_chemostats}) are fulfilled, then relations (\ref{eq:second_law_general_chemostatting}) and (\ref{eq:w_nc_w_driv_general}) are valid and for $\dot{W}_\mathrm{nc}=\dot{W}_\mathrm{driv}=0$ the semi-grand free energy $F_\mathrm{s}$ given by Eqs.~(\ref{eq:generic_Fs_w_y_p}), (\ref{eq:mu_ref_general}) is a Lyapunov functional to the dynamics determined from the \textit{original} OVP employing the free energy $F$.\footnote{Here we assume that $F_\mathrm{s}$ is bounded from below. For sufficient properties of $F$ to ensure this in a well-mixed reactor, see Ref.~\cite{APFE2021jcp}.} This is in essence a mathematical result. Nevertheless, we have used a combination of mathematical arguments \textit{and} physical intuition to show that these statements are indeed formulations of the second law of thermodynamics. This is done in the identification of the entropy production rate $\dot{\Sigma}$ as well as the work rates $\dot{W}_\mrm{nc}, \dot{W}_\mrm{driv}$ and, further, we have argued that the ansatz (\ref{eq:generic_Fs_chemostats}) for $F_\mathrm{s}$ is generic in a physical sense,~i.e., it captures all physically reasonable candidates for thermodynamic potentials in the open setting. From this, however, we cannot exclude that there exist other Lyapunov functionals in the open setting that are not thermodynamic potentials, see the \enquote{kinetic} nonequilibrium potentials in Ref.~\citep{AAFE2024jcp}. Finally, we note that the present formulation of the second law does not require local detailed balance explicitly since the actual dissipative processes are unspecified. However, when one considers chemical reactions far from thermodynamic equilibrium as discussed in Section \ref{sec:example_chem_react}, local detailed balance is necessary to obtain the usual expressions for the reactive fluxes (\ref{eq:reactive_flux_result}) from OVP.

\section{Applications}\label{sec:applications}

In Sections \ref{sec:OVP} we have shown how thermodynamically consistent dynamic equations can be obtained from OVP where nonequilibrium driving is incorporated via constraints. Using this insight, in Section \ref{sec:chemostats_general} we have then arrived at a general formulation of the second law of thermodynamics for chemostatted open systems. Next, we apply these results to more complex chemostatted open systems involving chemical reactions and mechanical aspects,~e.g., surface tension or elasticity. For each example, we show how to derive the governing equations and apply the results from Section \ref{sec:chemostats_general}. We also provide numerical simulations to illustrate the relaxational and driven dynamics. Numerical simulations are performed using the finite-element python library \textit{pyoomph} \cite{DiRo2024jocp} based on \textit{oomph-lib} \cite{HeHa2006} and \textit{GiNaC} \cite{BaFK2002josc}. In all cases, we briefly discuss relations to existing models in the literature.

In Section \ref{sec:stokes_reactive_surfs}, we consider (thick) liquid films covered by insoluble reactive surfactants. We show how to obtain an appropriate Stokes description including a thermodynamically consistent expression for the surface tension and the free surface boundary conditions. For chemostatted surfactants, we also show that the results from Section \ref{sec:chemostats_general} apply. When the system is driven out of equilibrium by chemostatting it is rendered active and,~e.g., chemo-hydrodynamic waves may propagate along the film.

In Section \ref{sec:swimmers}, drawing on our previous results, we derive a thermodynamically consistent model for Marangoni-driven microswimmers \cite{MKHB2016arcmp, Mich2023arfm} including a description of the dynamic liquid-liquid interface, the chemostatted surfactant dynamics in the bulk liquids and the surfactant dynamics on the interface. We show that drop self-propulsion emerges when the system is driven out of equilibrium by chemostatting as characterized in Section \ref{sec:chemostats_general}.

In Section \ref{sec:gel}, we consider a chemomechanical gel   consisting of a mixture of an elastic polymer network and a viscous liquid in which several reactive chemostatted species are dissolved. We use a small-deformation description of the elastic component and introduce a chemomechanical coupling in the corresponding elastic contribution to the free energy. We then show that our results from Section \ref{sec:chemostats_general} apply and how contractile chemomechanical Turing patterns and extensile chemomechanical waves can emerge due to nonequilibrium driving.

\subsection{Stokes description of liquid films covered by insoluble reactive surfactants}\label{sec:stokes_reactive_surfs}
\subsubsection{Liquid films covered by a single species of surfactant}\label{sec:stokes_surf}
\begin{figure}
\centering
\includegraphics[width=\columnwidth]{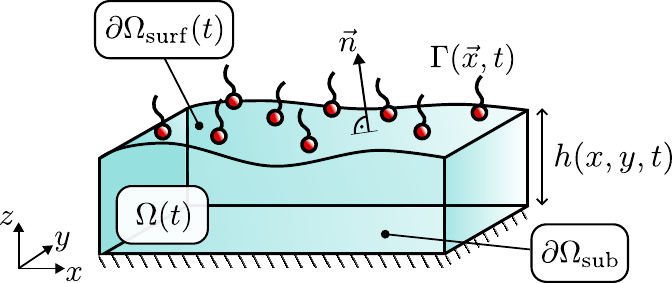}
\caption{Sketch of a liquid film covered by a single species of insoluble surfactant considered in Section \ref{sec:stokes_surf}. The substrate coordinates correspond to the $xy$-plane. The film height profile is given by $h(x,y,t)$ and the surfactant density (red particles) on the free surface is $\Gamma\xt$ (particles per unit interface area). The bulk fluid, the dynamic free surface and the static substrate are denoted by $\Omega(t), \partial\Omega_\mathrm{surf}(t)$ and $\partial\Omega_\mathrm{sub}$, respectively. The outer surface normal at the free surface is $\vec{n}$.}
\label{fig:TF_surf_sketch}
\end{figure}

As the first example, we consider a (thick) liquid film described by the height profile $h(x,y, t)$ where $\vec{x}=(x,y,z)^\mathrm{T}$ are three-dimensional spatial coordinates  and the $xy$-plane corresponds to an underlying two-dimensional flat uniform substrate (Fig.~\ref{fig:TF_surf_sketch}). The bulk of the liquid film corresponds to the dynamic domain $\Omega(t)$ and we denote its free surface by $\partial\Omega_\text{surf}(t)$. It is determined by $z=h(x,y,t)$. Further, the free surface of the film is covered by a single species of insoluble surfactant with the surface concentration $\Gamma(\vec{x},t)$ (particles per unit interface area) where $\vec{x}\in \partial\Omega_\text{surf}(t)$.\footnote{We implicitly assume here that $\Gamma\xt$ is extended off the free surface in a small neighborhood. This allows one to meaningfully compute its surface gradient $\nab_\mrm{s}\Gamma$ via Eq.~(\ref{eq:nab_s_nab_relation}) which employs the three-dimensional gradient $\nab$. We further assume that this extension satisfies $\vec{n}\cdot\nab_\mrm{s}\Gamma=0$ everywhere on the free surface,~i.e., the concentration profile $\Gamma\xt$ changes only along the free surface and not normal to it. Only then do the second line of Eq.~(\ref{eq:hdot_gammadot}) and Eq.~(\ref{eq:surf_Fdot}) correctly reflect transport on the dynamic free surface. For a discussion, see Ref.~\cite{CEFG2005jfm}.\label{fn:Gamma_extension_remark}} We denote the static substrate at $z=0$ by $\partial\Omega_\text{sub}$. We assume that the liquid and its free surface are infinitely extended in the $xy$-plane. The liquid velocity is given by $\vec{v}=(\vec{v}_{||}, v_z)^T$ where $\vec{v}_{||}$ denotes the component parallel to the substrate.

The free energy of the system comprises only interfacial contributions and is given by
\begin{equation}
F = \int_{\partial\Omega_\text{surf}} f(\Gamma)\:\diff S, \label{eq:F_surfs}
\end{equation}
where the integral is performed over the free surface and $f(\Gamma)$ is a surface free energy density. We assume that the liquid is incompressible,
\begin{equation}
\nab\cdot \vec{v} = 0, \label{eq:incompressbility_surfs}
\end{equation}
with the three-dimensional spatial gradient operator $\nab=(\nab_{||}, \partial_z)^T$ and $\nab_{||} = (\partial_x, \partial_y)^\mathrm{T}$. Further, we employ the time evolution equations
\begin{equation}
\begin{aligned}
\partial_t h + \vec{v}_{||}\eval_{z=h}\cdot \nab_{||} h &= v_z\eval_{z=h},\\
\partial_t\Gamma +\nab_\mathrm{s}\cdot(\Gamma\vec{v})&= -\nab_\mathrm{s}\cdot\vec{j} \hspace{0.25cm}\text{at $z=h$},
\end{aligned} \label{eq:hdot_gammadot}
\end{equation}
where $\nab_\mathrm{s}$ is the surface gradient operator given by
\begin{equation}
\nab_\mathrm{s}=(\underline{\mathds{1}}-\vec{n}\vec{n})\cdot\nab\label{eq:nab_s_nab_relation}
\end{equation}
with the three-dimensional unity matrix $\underline{\mathds{1}}$ and the outer surface normal $\vec{n}$. Here, $\vec{n}\vec{n}$ is the dyadic product of the surface normal with itself. The quantity $\vec{j}$ is the surface diffusive flux of surfactant. We assume that $\vec{j}$ is tangential to the surface at all times. The first line of Eq.~(\ref{eq:hdot_gammadot}) is the standard kinematic boundary condition for free-surface films \citep{OrDB1997rmp} and the second line reflects surfactant transport on the free surface \citep{Ston1990pfa}. Eqs.~(\ref{eq:hdot_gammadot}) are balance equations for the film height $h$ and the surfactant concentrations $\Gamma$ analogously to Eqs.~(\ref{eq:continuity_simple}), (\ref{eq:n_field_balance_eq}), (\ref{eq:chem_react_dcdt}) and (\ref{eq:ising_model_dynamical_eqs}). The fluxes $\vec{v}$ and $\vec{j}$ must be determined by OVP.

We now compute the time-derivative of the free energy employing the Reynolds transport theorem on curved surfaces \citep{Ston1990pfa},
\begin{equation}
\begin{aligned}
\ddt{F} &= \int_{\partial\Omega_\text{surf}} f'(\Gamma)\partial_t\Gamma\:\diff S+ \int_{\partial\Omega_\text{surf}} \nab_\mathrm{s}\cdot[f(\Gamma)\vec{v}]\:\diff S,
\end{aligned}\label{eq:surf_Fdot}
\end{equation}
where the second term stems from the motion of the surface and we have further used that the kinematic boundary condition in Eqs.~(\ref{eq:hdot_gammadot}) implies that the free surface is advected with $\vec{v}$.\footnote{This can be seen by following a material point $\vec{X}(t)=(\vec{x}_{||}(t),h(\vec{x}_{||}(t),t))^\mathrm{T}$ on the free surface where $\vec{x}_{||}(t)=(x(t), y(t))^\mrm{T}$ are its coordinates in the substrate plane with $\ddt{\vec{x}_{||}} = \vec{v}_{||}$. Using the kinematic boundary condition in Eq.~(\ref{eq:hdot_gammadot}), one then has $\ddt{\vec{X}}(t)=(\vec{v}_{||}, v_z)^\mathrm{T}$,~i.e., material points on the free surface are indeed advected with $\vec{v}$.} With the second line of Eq.~(\ref{eq:hdot_gammadot}), we obtain from Eq.~(\ref{eq:surf_Fdot}) 
\begin{equation}
\begin{aligned}
\ddt{F} =& \int_{\partial\Omega_\text{surf}} [f(\Gamma)-\Gamma f'(\Gamma)]\nab_\mathrm{s}\cdot \vec{v}\:\diff S \\
&-\int_{\partial\Omega_\text{surf}} f'(\Gamma)\nab_\mrm{s}\cdot \vec{j}\:\diff S \\
=& \int_{\partial\Omega_\text{surf}}\sigma(\Gamma) \nab_\mathrm{s}\cdot \vec{v}\:\diff S -\int_{\partial\Omega_\text{surf}} \mu(\Gamma)\nab_\mrm{s}\cdot \vec{j}\:\diff S,
\end{aligned}\label{eq:surf_Fdot_2}
\end{equation}
where we have identified the surface tension
\begin{equation}
\sigma(\Gamma) = f(\Gamma)-\Gamma \mu(\Gamma),\label{eq:surface_tension_single_surfactant}
\end{equation}
and the surfactant chemical potential
\begin{equation}
\mu(\Gamma) = f'(\Gamma). \label{eq:mu_single_surfactant}
\end{equation}
Using the product rule, we can re-express Eq.~(\ref{eq:surf_Fdot_2}) as
\begin{equation}
\begin{aligned}
\ddt{F} =& \int_{\partial\Omega_\text{surf}}\left[\nab_\mathrm{s}\cdot (\sigma \vec{v})-\vec{v}\cdot \nab_\mathrm{s}\sigma\right]\:\diff S \\
&-\int_{\partial\Omega_\text{surf}} \left[\nab\cdot (\mu\vec{j})- \vec{j}\cdot\nab_\mrm{s}\mu\right]\:\diff S,
\end{aligned}\label{eq:surf_Fdot_3}
\end{equation}
and make use of the surface divergence theorem \cite{SlatterySagisOh2007}
\begin{equation}
\begin{aligned}
\int_S \nab_\mathrm{s}\cdot\vec{w}\:\diff S =& \int_{\partial S} \vec{w}\cdot \vec{m}\:\diff\ell \\
&- (d-1)\int_S \kappa \vec{w}\cdot \vec{n}\:\diff S,
\end{aligned}\label{eq:surface_divergence_theorem}
\end{equation}
where $S$ is a general surface with the boundary (or contour) $\partial S$, $\vec{w}$ is a vector field defined on $S$, $\vec{m}$ is the outer co-normal vector of the surface (i.e., it points tangentially outward from $S$ at $\partial S$) and $\vec{n}$ is the standard outer surface normal. Further, $d$ is the dimension of physical space and 
\begin{equation}
\kappa = -\frac{1}{d-1}\nab_\mathrm{s}\cdot \vec{n}
\end{equation}
is the signed mean curvature. In the following, we use $d=3$ with $\kappa = -\frac 1 2 \nab_\mrm{s}\cdot\vec{n}$. With relation (\ref{eq:surface_divergence_theorem}), Eq.~(\ref{eq:surf_Fdot_3}) becomes
\begin{equation}
\begin{aligned}
\ddt{F} =& \int_{\partial\Omega_\text{surf}}\left[-\vec{v}\cdot(2\sigma\kappa\vec{n}+\nab_\mathrm{s}\sigma)+\vec{j}\cdot\nab_\mrm{s}\mu\right]\diff S,
\end{aligned}\label{eq:surf_Fdot_4}
\end{equation}
where we have used that the film surface is infinitely extended in the $xy$-plane (i.e., it has no boundary/contour) and the fact that $\vec{j}$ is tangential to the film surface (i.e., it is orthogonal to $\vec{n}$). Note that Eq.~(\ref{eq:surf_Fdot_4}) has the bilinear flux-force pair structure discussed in Section \ref{sec:general_recipe}. The first term corresponds to the pairing between the velocity $\vec{v}$ and the associated thermodynamic force $2\sigma\kappa\vec{n}+\nab_\mathrm{s}\sigma$ representing the mechanical force on the free surface due to surface tension effects. The second term reflects the pairing between the diffusive flux $\vec{j}$ and the thermodynamic force $-\nab_\mathrm{s}f'$ corresponding to the (negative) surface chemical potential gradient.

For the dissipation potential, we employ
\begin{equation}
\Phi  = \Phi_\text{vis}+ \Phi_\text{diff},\label{eq:phi_surfs}
\end{equation}
with the viscous dissipation (cf.~Section \ref{sec:example_stokes})
\begin{equation}
\Phi_\text{vis}=\frac{1}{4\eta}\int_{\Omega} \underline{\tau}:\underline{\tau}\:\diff V,\label{eq:phi_vis_surfs}
\end{equation}
and the diffusive dissipation (cf.~Section \ref{sec:simple_diffusion})
\begin{equation}
\Phi_\text{diff}=\frac{1}{2}\int_{\partial\Omega_\text{surf}} D^{-1} \lvert \vec{j}\rvert^{2}\:\diff S. \label{eq:phi_diff_surfs}
\end{equation}
In Eq.~(\ref{eq:phi_vis_surfs}) we use the deviatoric stress $\underline{\tau} = \eta [\nab\vec{v}+(\nab\vec{v})^\mathrm{T}]$. The constant dynamic viscosity is denoted by $\eta>0$ and $D(\Gamma)>0$ is a diffusive mobility that may depend on the surfactant concentration.

We assume the following constraints. First, the incompressibility condition (\ref{eq:incompressbility_surfs}) translates to the constraint contribution
\begin{equation}
\hat{G}_1 = \int_\Omega p\nab\cdot \vec{v}\:\diff V, \label{eq:constraint_incompressbility_surfs}
\end{equation}
with the pressure $p$ as Lagrange multiplier. We further assume no-slip and no-penetration boundary conditions at the substrate,
\begin{equation}
\hat{G}_2 = \int_{\partial\Omega_\text{sub}}\vec{\lambda}\cdot \vec{v}\:\diff S,\label{eq:no_slip_no_pen_surfs}
\end{equation}
where $\vec{\lambda}$ is the corresponding Lagrange multiplier. Note that the constraints (\ref{eq:constraint_incompressbility_surfs}) and (\ref{eq:no_slip_no_pen_surfs}) both fulfill Eq.~(\ref{eq:linear_constraint}) (cf.~Appendix \ref{app:constraint_examples}) and thus perform no work. We remark that the inclusion of slip at the substrate is also possible by an additional contribution to the dissipation potential as discussed in Refs.~\citep{QiWS2006jfm, Pesc2018pf}.

Next, using Eqs.~(\ref{eq:surf_Fdot_4})-(\ref{eq:no_slip_no_pen_surfs}) we assemble the Rayleighian 
\begin{equation}
R = \ddt{F} + \Phi - \sum_{l=1}^2 \hat{G}_l, \label{eq:rayleighian_surfs}
\end{equation}
and minimize (\ref{eq:rayleighian_surfs}) with respect to $\vec{v}, \vec{j}, p$ and $\vec{\lambda}$. This yields
\begin{equation}
\begin{aligned}
\nab\cdot (-p\underline{\mathds{1}}+\underline{\tau}) &= 0\hspace{0.25cm}\text{in $\Omega(t)$}, \\
\nab\cdot \vec{v} &= 0\hspace{0.25cm}\text{in $\Omega(t)$},\\
(-p\underline{{\mathds{1}}}+\underline{\tau})\cdot \vec{n} &= 2\sigma\kappa\vec{n}+\nab_\mathrm{s}\sigma\hspace{0.25cm}\text{on $\partial\Omega_\text{surf}(t)$}, \\
\vec{j} &=  -D\nab_\mathrm{s}\mu\hspace{0.25cm}\text{on $\partial\Omega_\text{surf}(t)$}, \\
\vec{v} &= 0 \hspace{0.25cm}\text{on $\partial\Omega_\text{sub}$}.
\end{aligned}\label{eq:stokes_surfs}
\end{equation}
Note that we have left out the equation determining $\vec{\lambda}$ as it decouples from the remaining equations. Together with the time evolution equations (\ref{eq:hdot_gammadot}), Eqs.~(\ref{eq:stokes_surfs}) correspond to the standard Stokes description of liquid films covered by insoluble surfactant \citep{JeGr1992jfm,OrDB1997rmp,WaCM2004jfm, CrMa2009rmp,PTTK2007pf}. We highlight that the standard hydrodynamic force balance at the free surface [third line of Eqs.~(\ref{eq:stokes_surfs})] is obtained as a natural boundary condition.

Since $\ddt{F}, \Phi$ and the employed constraints [Eqs.~(\ref{eq:surf_Fdot_4})-(\ref{eq:no_slip_no_pen_surfs})] fulfill the requirements discussed in Sections \ref{sec:general_recipe} and \ref{sec:proof_w_constraints}, it follows that $\ddt{F}\leq 0$,~i.e., the Stokes description is a gradient dynamics on the free energy (\ref{eq:F_surfs}). We emphasize that this is not directly apparent from the rather complicated final model equations, although a proof without invoking OVP is possible \citep{ZhXR2014pf}. Note that Eqs.~(\ref{eq:surf_Fdot_4})-(\ref{eq:no_slip_no_pen_surfs}) are commonly simplified by employing a long-wave expansion \citep{Genn1985rmp, OrDB1997rmp} which yields again thermodynamically consistent equations \citep{ThAP2012pf} where the long-wave free energy functional is an approximation of Eq.~(\ref{eq:F_surfs}) (see Supplemental Material of Ref.~\cite{VoTh2026arxiv}). 
\subsubsection{Generalization to multiple reactive surfactant species}\label{sec:stokes_N_react_surfs}
We now turn to cases where $N$ species of insoluble surfactant are present on the film surface. We denote the concentrations of species $i$ by $\Gamma_i(\vec{x},t)$. Furthermore, we allow for chemical reactions between the individual species,
\begin{equation}
\sum_i \nu^+_{i\alpha}\Gamma_{i} \leftrightharpoons \sum_i \nu^-_{i\alpha}\Gamma_i,
\end{equation}
where $\nu^+_{\i\alpha},\nu^-_{\i\alpha}$ are the stoichiometric coefficients of species $i$ in the forward and backward direction of reaction $\alpha$, respectively. The free energy is given by
\begin{equation}
F = \int_{\partial\Omega_\text{surf}} f(\Gamma_1,\ldots, \Gamma_N)\:\diff S, \label{eq:F_N_surfs}
\end{equation}
where the free energy density $g$ now depends on all densities. Instead of the second line of Eq.~(\ref{eq:hdot_gammadot}), we now have for each species the balance equation
\begin{equation}
\partial_t \Gamma_i + \nab_\mathrm{s}\cdot(\Gamma_i \vec{v}) = -\nab_\mrm{s}\cdot \vec{j}_i-\sum_\alpha (\nu^+_{i\alpha}-\nu^-_{i\alpha})\omega_\alpha,\label{eq:gammadot_N_surfs}
\end{equation}
at $z=h(x,y,t)$ and where $\vec{j}_i$ is the surface diffusive flux of species $i$ and $\omega_\alpha$ is the reactive flux of reaction $\alpha$. With a calculation analogous to Eqs.~(\ref{eq:surf_Fdot})-(\ref{eq:surf_Fdot_4}), we obtain for the time derivative of the free energy,
\begin{equation}
\begin{aligned}
\ddt{F} =& \int_{\partial\Omega_\text{surf}}\left[-\vec{v}\cdot(2\sigma\kappa\vec{n}+\nab_\mathrm{s}\sigma)+\sum_i\vec{j}_i\cdot\nab_\mrm{s} \mu_i\right. \\
&\left. -\sum_\alpha (A^+_\alpha- A^-_\alpha)\omega_\alpha\right]\diff S,
\end{aligned}\label{eq:Fdot_N_surfs}
\end{equation}
where we have identified the surface tension
\begin{equation}
\sigma = f-\sum_i\Gamma_i\mu_i, \label{eq:sigma_many_surfs}
\end{equation}
the surfactant chemical potentials
\begin{equation}
\mu_i = \frac{\partial f}{\partial \Gamma_i}, \label{eq:mu_i_surfs}
\end{equation}
and the partial affinities 
\begin{equation}
A^\pm_\alpha = \sum_i \nu^\pm_{i\alpha}\mu_i. \label{eq:partial_A_N_surfs}
\end{equation}
The dissipation potential is now
\begin{equation}
\Phi = \Phi_\text{vis}+\Phi_\text{diff}+\Phi_\text{react},\label{eq:phi_N_surfs}
\end{equation}
where $\Phi_\text{vis}$ is given by Eq.~(\ref{eq:phi_vis_surfs}). The diffusive dissipation is
\begin{equation}
\Phi_\text{diff}=\frac{1}{2}\int_{\partial\Omega_\text{surf}}\sum_{i,k}\vec{j}_i\cdot(\widehat{D}_{ik}\vec{j}_k)\:\diff S, \label{eq:phi_diff_surfs}
\end{equation}
where $\tensg{D} = (D_{ik})$ is a symmetric and positive-definite mobility matrix and $\widehat{D}_{ik}$ are the entries of its inverse. Analogously to Section \ref{sec:example_chem_react}, for the reactive contribution we use 
\begin{equation}
\begin{aligned}
\Phi_\text{react} =&\frac{1}{2}\kbt \sum_\alpha\int_{\partial\Omega_\text{surf}}\left[\left(\omega_\alpha^-+\omega_\alpha\right)\ln\left(\frac{\omega_\alpha^-+\omega_\alpha}{\omega_\alpha^-}\right)\right.\\
&+\left.\left(\omega_\alpha^+-\omega_\alpha\right)\ln\left(\frac{\omega_\alpha^+-\omega_\alpha}{\omega_\alpha^+}\right)\right]\diff S,
\end{aligned}
\end{equation}
where $\omega_\alpha^+, \omega_\alpha^- >0$ obey local detailed balance,
\begin{equation}
\begin{aligned}
\kbt \ln\frac{\omega_\alpha^+}{\omega_\alpha^-} &= A^+_\alpha-A^-_\alpha,
\end{aligned}
\label{eq:local_db_N_surfs}
\end{equation}
with $A^\pm_\alpha$ given in Eq.~(\ref{eq:partial_A_N_surfs}). The usual minimization of the Rayleighian
\begin{equation}
R = \ddt{F} + \Phi - \sum_{l=1}^2 \hat{G}_l, \label{eq:rayleighian_N_surfs}
\end{equation}
where $\hat{G}_1, \hat{G}_2$ are given by Eqs.~(\ref{eq:constraint_incompressbility_surfs}) and (\ref{eq:no_slip_no_pen_surfs}), yields 
\begin{equation}
\begin{aligned}
\nab\cdot (-p\underline{\mathds{1}}+\underline{\tau}) &= 0\hspace{0.25cm}\text{in $\Omega(t)$}, \\
\nab\cdot \vec{v} &= 0\hspace{0.25cm}\text{in $\Omega(t)$},\\
(-p\underline{\mathds{1}}+\underline{\tau})\cdot \vec{n} &= 2\sigma\kappa\vec{n}+\nab_\mathrm{s}\sigma\hspace{0.25cm}\text{on $\partial\Omega_\text{surf}(t)$}, \\
\vec{j}_i &=  -\sum_{k}D_{ik}\nab_\mathrm{s}\mu_k\hspace{0.25cm}\text{on $\partial\Omega_\text{surf}(t)$}, \\
\omega_\alpha &= \omega_\alpha^+-\omega_\alpha^-\hspace{0.25cm}\text{on $\partial\Omega_\text{sub}$},\\
\vec{v} &= 0 \hspace{0.25cm}\text{on $\partial\Omega_\text{sub}$}.
\end{aligned}\label{eq:stokes_N_surfs}
\end{equation}
which is a thermodynamically consistent generalization of the single-surfactant case Eqs.~(\ref{eq:stokes_surfs}) to the case of $N$ reactive surfactants. The resulting dynamic equations are again a gradient dynamics on $F$.

\subsubsection{Chemostats}\label{sec:chemostats_surfs}
We extend the $N$-surfactant case by allowing for the exchange of some of the surfactant species with chemostats. As in Section \ref{sec:chemostats_general}, we split the surfactant species into sets of internal species $X$ and external species $Y$ with the corresponding densities $\Gamma_x\in X$ and $\Gamma_y\in Y$ and now consider the surfactant balance equations
\begin{equation}
\begin{aligned}
\partial_t\Gamma_x\!+\!\nab_\mathrm{s}\!\cdot(\Gamma_x\vec{v})
&=\!-\nab_\mathrm{s}\!\cdot\vec{j}_x
\!-\!\sum_\alpha(\nu^+_{x\alpha}\!-\!\nu^-_{x\alpha})\omega_\alpha,\\
\partial_t\Gamma_y\!+\!\nab_\mathrm{s}\!\cdot(\Gamma_y\vec{v})
&=\!-\nab _s\!\cdot\vec{j}_y
\!-\!\sum_\alpha(\nu^+_{y\alpha}\!-\!\nu^-_{y\alpha})\omega_\alpha\!+\!I_y,
\end{aligned}\label{eq:surfactants_balance_chemostats}
\end{equation}
where $I_y$ represent the exchange fluxes with the chemostats. It is easily verified that the time derivative of the free energy is now
\begin{equation}
\begin{aligned}
\ddt{F} =& \int_{\partial\Omega_\text{surf}}\left[-\vec{v}\cdot(2\sigma\kappa\vec{n}+\nab_\mathrm{s}\sigma)+\sum_i\vec{j}_i\cdot\nab_\mrm{s} \mu_i\right. \\
&\left. -\sum_\alpha (A^+_\alpha- A^-_\alpha)\omega_\alpha\right]\diff S + \underbrace{\sum_y\int_{\partial\Omega_\text{surf}} \mu_yI_y\diff S}_{=\sum_y \langle \mu_y, I_y\rangle_y},
\end{aligned}\label{eq:Fdot_N_surfs_chemostats}
\end{equation}
where the index $i$ runs over both internal and external species. That is, it differs from the closed setting by the final term reflecting the surfactant exchange with the chemostats. Notice that Eq.~(\ref{eq:Fdot_N_surfs_chemostats}) has the form (\ref{eq:generic_Fdot_chemostats}) where each bilinear form $\langle \cdot, \cdot\rangle_y$ is the free surface integral over the product of its arguments. For the closed system ($I_y=0$), we identify the chemical conservation laws of the systems as
\begin{equation}
L[\Gamma_1, \ldots, \Gamma_N] = \sum_i \ell_i N_i[\Gamma_i]=\sum_i\int_{\partial\Omega_\text{surf}} \ell_i\Gamma_i \diff S,\label{eq:conserved_quantities_surfs}
\end{equation}
where the index $i$ runs over all species. The coefficients $\ell_{i}$ fulfill Eq.~(\ref{eq:conservation_law_requirement}) and $N_i[\Gamma_i] = \int_{\partial\Omega_\text{surf}}\Gamma_i \diff S$ are the surfactant particle numbers. For $I_y=0$, it can be directly verified that $\ddt{L}[\Gamma_1, \ldots, \Gamma_N]=0$ by calculating the time derivative of Eq.~(\ref{eq:conserved_quantities_surfs}) employing the Reynolds transport theorem on curved surfaces, the surface divergence theorem (\ref{eq:surface_divergence_theorem}) with the fact that $\partial\Omega_\text{surf}$ has no boundary and that the $\vec{j}_i$ are tangential to the surface, and finally Eq.~(\ref{eq:conservation_law_requirement}). When the system is open, any conservation law $L[\Gamma_1, \ldots, \Gamma_N]$ with $\ell_y\neq 0$ for some external species index $y$ is broken with
\begin{equation}
\ddt{L}[\Gamma_1, \ldots, \Gamma_N] = \sum_y\int_{\partial\Omega_\text{surf}} \ell_{y}I_y \diff S. \label{eq:surfactant_Ldot_broken_cons}
\end{equation}
Therefore, Eq.~(\ref{eq:generic_L_dot_chemostats}) is fulfilled. We employ the Rayleighian
\begin{equation}
R = \ddt{F}+\Phi -\sum_{l=1}^2 \hat{G}_l - \sum_y G_y,\label{eq:rayleighian_F_surfs}
\end{equation}
where $\hat{G}_1, \hat{G}_2$ are given by Eqs.~(\ref{eq:constraint_incompressbility_surfs}) and (\ref{eq:no_slip_no_pen_surfs}). The chemostat constraints are
\begin{equation}
G_y = \int_{\partial\Omega_\text{surf}} \mu^\mathrm{c}_y(\vec{x},t)\left[I_y-I^\mathrm{c}_{y}(\vec{x},t)\right]\diff S, \label{eq:chemostat_constraints_surfs}
\end{equation}
where $\mu^\mathrm{c}_y(\vec{x},t)$ are Lagrange multipliers and $I^\mathrm{c}_{y}(\vec{x},t)$ are the imposed values of the exchange fluxes with the chemostats. Eqs.~(\ref{eq:rayleighian_F_surfs}) and (\ref{eq:chemostat_constraints_surfs}) are of the form (\ref{eq:generic_Fdot_chemostats}) and (\ref{eq:generic_chemostat_constraints}). Minimizing (\ref{eq:rayleighian_F_surfs}) with respect to all fluxes and Lagrange multipliers then yields again Eqs.~(\ref{eq:stokes_N_surfs}) and also
\begin{equation}
\begin{aligned}
\mu_y &= \mu^\mathrm{c}_y \xt, \\
I_y &= I_y\xt.
\end{aligned}
\end{equation}
Together with the balance equations (\ref{eq:surfactants_balance_chemostats}), we therefore obtain a description of the chemostatted system. Further, the results from Section \ref{sec:chemostats_general} apply and for a given reaction network and set of chemostatted species we may study,~e.g., the strength of nonequilibrium driving as quantified by Eqs.~(\ref{eq:generic_Fs_w_y_p})-(\ref{eq:w_nc_w_driv_general}), possibly resulting in sustained nonequilibrium dynamics such as wave propagation along the film. 
\subsubsection{Example: Liquid film covered by autocatalytic surfactants with linear solutal Marangoni effect}
\label{sec:film_w_autocat_surfs}
\begin{figure}
\includegraphics[width=\columnwidth]{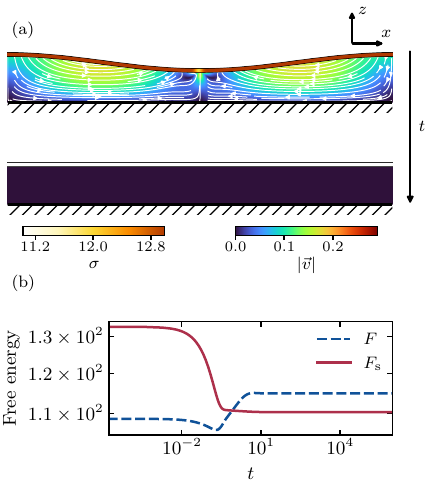}
\caption{Relaxation to thermodynamic equilibrium of a two-dimensional liquid film covered by autocatalytic surfactants in the open passive case $\mu_3^\mathrm{c} = \mu_4^\mathrm{c}$ on a one-dimensional substrate (represented by the hatching). (a) Liquid film slightly after initialization (top panel) and at thermodynamic equilibrium (bottom panel). Streamlines represent the liquid velocity $\vec{v}$ in the laboratory frame with magnitude $\vert\vec{v}\vert$ indicated by color. The colored thick line at the top of the film shows the free surface profile with color indicating the value of the local surface tension $\sigma = \sigma_0 - \kbt\left[\Gamma_1+\Gamma_2+\Gamma_3+\Gamma_4\right]$. Initially, the liquid is at rest and the free surface is slightly concave with a small accumulation of surfactant at the center. At thermodynamic equilibrium, the liquid is at rest and the surface tension and all surfactant concentrations are uniform. The film is periodic in the $x$-direction (along the substrate). The length of the substrate is $L_{\Omega_\text{sub}}=10$ in arbitrary units. The numerical parameters are in arbitrary units $\eta=1, \sigma_0 = 20, \kbt = 1, D_1=0.004, D_2=0.15, \Gamma_{1,0} = \Gamma_{2,0} = 1, \Gamma_{3,0} = \Gamma_{4,0} = 0.001, \mu_3^\mathrm{c} = \mu_4^\mathrm{c} = 1.5, k_1 = 0.3, k_2 = 2, k_3 = 0.01$. (b) Corresponding time evolution in log-log scale of the free energy $F$ given by Eqs.~(\ref{eq:F_N_surfs}), (\ref{eq:autocat_ideal_surfs_f}) and the semi-grand free energy $F_\mathrm{s}$ given by Eqs.~(\ref{eq:F_s_autocat_surfs}) and (\ref{eq:L_autocat_surfs}). As the liquid film relaxes to thermodynamic equilibrium, the semi-grand free energy decreases monotonically. Note that we have shifted $F$ by a constant for visual comparison with $F_s$ in (b).}
\label{fig:film_passive}
\end{figure}

\begin{figure}
\includegraphics[width=\columnwidth]{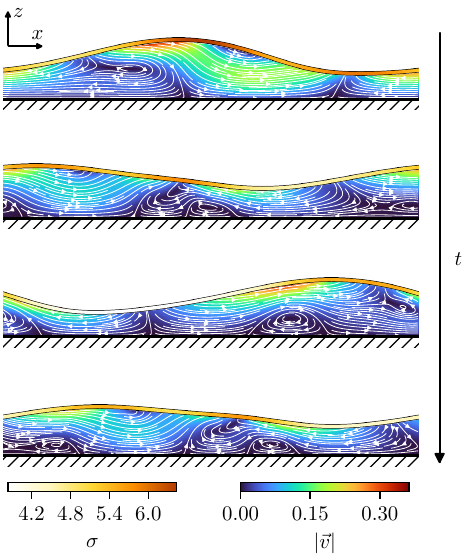}
\caption{Sustained wave dynamics of a two-dimensional liquid film on a one-dimensional substrate covered by autocatalytic surfactants for the open driven case $\mu_3^\mathrm{c}\neq \mu_4^\mathrm{c}$. The style is as in Fig.~\subref{fig:film_passive}{(a)}. Shown are four snapshots of the film at different times (time increases from top to bottom). As time progresses, waves propagates along the film from left to right. The system is periodic in the $x$-direction (along the substrate). The numerical parameters are as in Fig.~\ref{fig:film_passive} except $\sigma_0 = 13, \mu_3^\mathrm{c} = -1.4$ and $\mu_4^\mathrm{c} = 5.0$.}
\label{fig:film_active}
\end{figure}
As an example, we consider a liquid film covered by four species of insoluble surfactant with the autocatalytic reaction network
\begin{equation}
\begin{aligned}
2\Gamma_1+\Gamma_2 &\stackrel{\alpha=1}{\leftrightharpoons} 3\Gamma_1, \\
\Gamma_1 &\stackrel{\alpha=2}{\leftrightharpoons} \Gamma_3, \\
\Gamma_2 &\stackrel{\alpha=3}{\leftrightharpoons} \Gamma_4,
\end{aligned}\label{eq:reactions_autocat_surfs}
\end{equation}
where $\Gamma_3, \Gamma_4$ are chemostatted species with uniform constant chemical potentials $\mu_3^\mathrm{c}$ and $\mu_4^\mathrm{c}$, respectively. We assume that the film surface is only sparsely covered by surfactant such that the surface free energy density is purely entropic,
\begin{equation}
f(\Gamma_1,\ldots, \Gamma_4) = \sigma_0 + \sum_{i=1}^4\kbt\Gamma_i\left[\ln\left(\frac{\Gamma_i}{\Gamma_{i,0}}\right)-1\right],\label{eq:autocat_ideal_surfs_f}
\end{equation}
where $\sigma_0$ is the surface tension of the bare surface in absence of surfactant and $\Gamma_{i,0}$ are reference densities. The surfactant chemical potentials are therefore simply
\begin{equation}
\mu_i = \frac{\partial f}{\partial \Gamma_i} = \kbt\ln\left(\frac{\Gamma_i}{\Gamma_{i,0}}\right).
\end{equation}
This implies that the surfactant concentrations $\Gamma_3$ and $\Gamma_4$ of the chemostatted species are also uniform and constant. They are determined as
\begin{equation}
\Gamma_y = e^{\frac{\mu_y^\mathrm{c}}{\kbt}}\Gamma_{y,0},
\end{equation}
where $y=3,4$. Further, with Eq.~(\ref{eq:sigma_many_surfs}) we obtain the linear surface tension equation of state
\begin{equation}
\sigma(\Gamma_1,\ldots, \Gamma_4) = \sigma_0 - \sum_{i=1}^4\kbt\Gamma_i,
\end{equation}
corresponding to a linear solutal Marangoni effect. Since the concentrations and chemical potentials of the external species are uniform and constant, we only need to specify the $2\times 2$ upper-left block of the diffusive mobility matrix,
\begin{equation}
\tensg{D} = \left(\begin{array}{cc@{\hspace{0.6cm}}c@{\hspace{.9cm}}c}
\frac{D_1}{\kbt}\Gamma_1 & 0 & \cdot & \cdot \\ 
0 & \frac{D_2}{\kbt}\Gamma_2 & \cdot & \cdot \\ 
\cdot  & \cdot  & \cdot  & \cdot  \\ 
\cdot  & \cdot  & \cdot  & \cdot 
\end{array} \right).
\end{equation}
We employ constant rates $k_\alpha$ ($\alpha=1,2,3$) for the reactive currents, cf.~Section \ref{sec:example_chem_react}, which are therefore given by
\begin{equation}
\begin{aligned}
\omega_1 &= k_1\left(e^{\frac{2\mu_1+\mu_2}{\kbt}}-e^{\frac{3\mu_1}{\kbt}}\right), \\
\omega_2 &= k_2\left(e^{\frac{\mu_1}{\kbt}}-e^{\frac{\mu^\mathrm{c}_3}{\kbt}}\right), \\
\omega_3 &= k_3\left(e^{\frac{\mu_2}{\kbt}}-e^{\frac{\mu^\mathrm{c}_4}{\kbt}}\right).
\end{aligned}
\end{equation}
Taken together, this results in the reduced model equations
\begin{align}
\nab\cdot (-p\underline{\mathds{1}}+\underline{\tau}) &= 0\hspace{0.25cm}\text{in $\Omega(t)$}, \nonumber\\
\nab\cdot \vec{v} &= 0\hspace{0.25cm}\text{in $\Omega(t)$},\nonumber\\
(-p\underline{\mathds{1}}+\underline{\tau})\cdot \vec{n} &= 2\sigma\kappa\vec{n}+\nab_\mathrm{s}\sigma\hspace{0.25cm}\text{on $\partial\Omega_\text{surf}(t)$}, \label{eq:autocat_surfs_reduced_model}\\
\partial_t\Gamma_1 +\nab_\mathrm{s}\cdot(\Gamma_1\vec{v}) &= D_1\nab_\mathrm{s}^2\Gamma_1 + \omega_1-\omega_2\hspace{0.25cm}\text{on $\partial\Omega_\text{surf}(t)$},\nonumber\\
\partial_t\Gamma_2 +\nab_\mathrm{s}\cdot(\Gamma_2\vec{v}) &= D_2\nab_\mathrm{s}^{2}\Gamma_1 - \omega_1-\omega_3\hspace{0.25cm}\text{on $\partial\Omega_\text{surf}(t)$},\nonumber\\
\vec{v} &= 0 \hspace{0.25cm}\text{on $\partial\Omega_\text{sub}$},\nonumber
\end{align}
where the kinematic boundary condition
\begin{equation}
\partial_t h + \vec{v}_{||}\eval_{z=h}\cdot \nab_{||} h = v_z\eval_{z=h}
\end{equation}
governs the motion of the free surface. We leave out the dynamic equations of $\Gamma_3$ and $\Gamma_4$ as their concentrations are uniform and constant.

For the reaction network (\ref{eq:reactions_autocat_surfs}) the system relaxes to thermodynamic equilibrium precisely when $\mu_3^\mathrm{c} = \mu_4^\mathrm{c}$, as captured by the monotonic decrease of the semi-grand free energy
\begin{equation}
F_\mathrm{s} = F - \mu_3^\mathrm{c} L_1[\Gamma_1, \ldots, \Gamma_4], \label{eq:F_s_autocat_surfs}
\end{equation}
where $F$ is given by Eq.~(\ref{eq:F_N_surfs}), see Example 1 in Appendix \ref{app:reaction_network_example}. Further, the broken conservation law $L_1[\Gamma_1, \ldots,\Gamma_4]$ corresponds to the total mass of surfactant with
\begin{equation}
L_1[\Gamma_1, \ldots, \Gamma_4] = \sum_{i=1}^4\int_{\partial\Omega_\text{surf}} \Gamma_i \diff S.\label{eq:L_autocat_surfs}
\end{equation}
In the passive case $\mu_3^\mathrm{c} = \mu_4^\mathrm{c}$, irrespective of its initial state the system montonically relaxes to thermodynamic equilibrium as shown in Fig.~\ref{fig:film_passive} for a two-dimensional liquid film (i.e., a one-dimensional substrate). In the driven active case $\mu_3^\mathrm{c} \neq \mu_4^\mathrm{c}$, it is in sustained nonequilibrium leading to,~e.g., the propagation of chemo-hydrodynamic waves along the film, see Fig.~\ref{fig:film_active}. Note that in this case, the underlying surfactant reaction-diffusion system already forms spatio-temporal patterns when decoupled from the hydrodynamics and is in proximity of a Hopf-Turing codimension-two point \cite{MDBS1997pre,JBBE2001pre,DLDB1996pre}. These waves reflect an intricate interplay between the reaction-advection-diffusion dynamics on the free surface and the dynamics of the bulk liquid. It is mediated by the stress balance at the free surface which induces a chemomechanical coupling via a concentration-dependent surface tension,~i.e., via capillarity and the solutal Marangoni effect.

\subsubsection{Discussion and relation to existing models}\label{sec:film_discussion}
We have derived a thermodynamically consistent description of liquid films covered by chemostatted insoluble surfactants that may undergo chemical reactions. The hydrodynamic part of the governing equations in Sections \ref{sec:stokes_N_react_surfs} to \ref{sec:film_w_autocat_surfs} corresponds to the standard hydrodynamic description of thick liquid films covered by several species of insoluble surfactant, cf.~Supplemental Material of Ref.~\cite{VoTh2026arxiv}. In particular, we have shown how thermodynamically consistent expressions for the free surface stress balance, the surface tension and the reactive fluxes on the interface result automatically from OVP. For an analogous expression of the surface tension in the long-wave setting (small interface slopes $\vert\nab_{||} h\vert$), see Refs.~\cite{ThAP2012pf, ThAP2016prf}. We have seen that chemical reactions between the surfactants can then be accounted for without much additional effort by specifying the corresponding dissipation potential as a surface integral over the free surface. Specifically for the open autocatalytic reaction network in Section \ref{sec:film_w_autocat_surfs}, we also refer to Refs.~\cite{VoTh2025prf, VoTh2026arxiv} for a study of the corresponding long-wave model. Therein, also a mesoscopic disjoining pressure is included in the model, resulting in the rich self-propelled dynamics of motile liquid drops on solid substrates. Such a disjoining pressure may be accounted for in the present approach by an additional energetic contribution to the free energy Eq.~(\ref{eq:F_N_surfs}). We remark that various models in the literature combine surfactant chemical kinetics with a surface tension equation of state in such a way that there exists no underlying free energy functional. See,~e.g., the reviews \cite{CrMa2009rmp, DeW2020arfm} and references therein. Also see Ref.~\cite{VoTh2024jem} for a related discussion. This includes cases where the surface tension equation of state is nonlinear but the surfactant chemical kinetics is of standard mass-action type, or where the surface tension equation of state is linear with surfactant chemical kinetics that deviate from standard mass-action kinetics and also do not obey local detailed balance (\ref{eq:local_db_N_surfs}). These models should be reconsidered using the present framework to ensure that no spurious instabilities and spatio-temporal pattern formation occurs.

\subsection{Marangoni-driven microswimmers}\label{sec:swimmers}
\subsubsection{Closed system}
\begin{figure}
\includegraphics[width=\columnwidth]{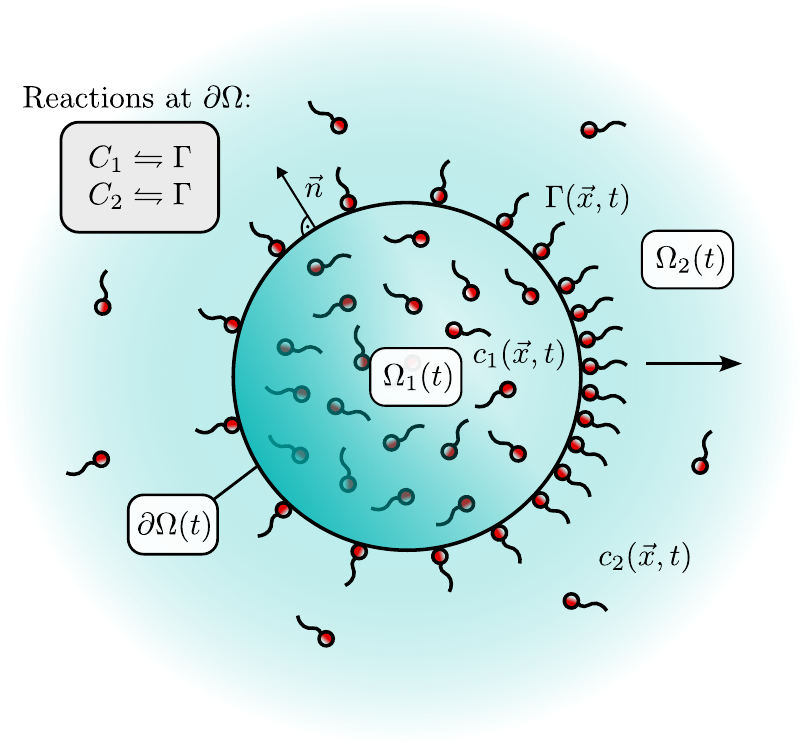}
\caption{Sketch of a self-propelled Marangoni-driven microswimmer. A surfactant-laden liquid drop is immersed in a bulk liquid. The drop bulk $\Omega_1(t)$ is rich in surfactant (red particles) with concentration $c_1(\vec{x},t)$ (particles per unit volume) and acts as a source reservoir that feeds the drop surface $\partial\Omega(t)$ with surfactant. The drop surface has the outer surface normal $\vec{n}$. The outer liquid $\Omega_2(t)$ is low in surfactant with concentration $c_2(\vec{x},t)$ (particles per unit volume) and acts as a sink reservoir. The surfactant concentration on the interface is given by $\Gamma(\vec{x},t)$. We denote the surfactants dissolved in the drop and the outer liquid as species $C_1$ and $C_2$, respectively. Surfactants can transfer between the bulk phases and the interface, which is modeled via monomolecular chemical reactions. Due to a gradient in surfactant concentration $\Gamma$ at the interface, the drop self-propels via Marangoni stresses. The direction of motion is indicated by the black arrow.}
\label{fig:microswimmer_sketch}
\end{figure}

In Section \ref{sec:stokes_reactive_surfs} we have seen that Stokes descriptions involving interfaces covered by chemostatted reactive surfactants can be treated thermodynamically consistently using OVP. As a related example, we now derive a thermodynamically consistent model for Marangoni-driven microswimmers,~i.e., surfactant-laden liquid drops immersed in a bulk liquid that self-propel due to sustained surface tension gradients (Fig.~\ref{fig:microswimmer_sketch}). We start with a description of the closed system and introduce chemostats afterwards. 

The system comprises two liquid domains,~i.e., the drop $\Omega_1(t)$ and the surrounding liquid $\Omega_2(t)$ with the liquid velocity fields $\vec{v}_1(\vec{x},t)$ and $\vec{v}_2(\vec{x},t)$, respectively. The drop surface $\partial\Omega(t)$ represents the liquid-liquid interface. Here, $\vec{x}$ are three-dimensional coordinates in the laboratory frame. The drop and the outer liquid both carry dissolved surfactant molecules with concentrations $c_1(\vec{x},t)$ and $c_2(\vec{x},t)$ (particles per unit volume), respectively. Further, the surfactant concentration on the interface is denoted by $\Gamma(\vec{x},t)$ (particles per unit interface area) where $\vec{x}\in\partial\Omega(t)$.\footnote{As in Section \ref{sec:stokes_reactive_surfs}, we assume a normally constant extension of $\Gamma\xt$ off the surface in a small neighborhood, see Footnote \ref{fn:Gamma_extension_remark}.} Surfactant transfer between the interface and the bulk phases is modeled by monomolecular chemical reactions at the interface,
\begin{equation}
\begin{aligned}
C_1 \stackrel{\alpha=1}{\leftrightharpoons} \Gamma \hspace{0.25cm}\\
C_2 \stackrel{\alpha=2}{\leftrightharpoons} \Gamma \hspace{0.25cm}
\end{aligned}\text{on $\partial\Omega(t)$,}\label{eq:swimmer_transfer_reactions}
\end{equation}
where $C_1$ and $C_2$ denote the species dissolved in the drop and the outer liquid, respectively, and $\alpha$ labels the chemical reactions. Note that the reactions (\ref{eq:swimmer_transfer_reactions}) amount to simple chemi(de)sorption. The free energy of the system is given by
\begin{equation}
F = \int_{\Omega_1} f_1(c_1)\:\diff V+\int_{\Omega_2} f_2\:(c_2)\diff V+\int_{\partial\Omega} f_\Gamma(\Gamma)\:\diff S,\label{eq:F_swimmer}
\end{equation}
where $f_1, f_2$ and $f_\Gamma$ are free energy densities. Both liquids are incompressible,
\begin{equation}
\begin{aligned}
\div \vec{v}_i&=0 \hspace{0.25cm}\text{in $\Omega_i(t)$,}\hspace{0.25cm}i=1,2,
\end{aligned}\label{eq:swimmer_incompressibility}
\end{equation}
and we have for the surfactant balance equations
\begin{equation}
\begin{aligned}
\partial_t c_i +\div(c_i\vec{v}_i) &= -\div \vec{j}_i\hspace{0.25cm}\text{in $\Omega_i(t)$,}\hspace{0.25cm}i=1,2, \\
\partial_t\Gamma +\nab_\mathrm{s}\cdot(\Gamma\vec{v}_1) &= -\nab_\mathrm{s}\cdot\vec{j}_\Gamma+\omega_1+\omega_2\hspace{0.25cm}\text{on $\partial\Omega(t)$,}
\end{aligned}\label{eq:swimmer_balance_eqs}
\end{equation}
with the diffusive fluxes $\vec{j}_1, \vec{j}_2$ and $\vec{j}_\Gamma$. As in Section \ref{sec:stokes_reactive_surfs} $\vec{j}_\Gamma$ is tangential to the interface. The quantities $\omega_1$ and $\omega_2$ are the reactive fluxes of the first and second line of Eqs.~(\ref{eq:swimmer_transfer_reactions}). At the interface, we impose the boundary conditions
\begin{equation}
\begin{aligned}
\vec{v}_1&=\vec{v}_2, \\
\vec{j}_1 \cdot \vec{n} &= \omega_1, \\
\vec{j}_2 \cdot \vec{n} &= -\omega_2,
\end{aligned}\hspace{0.25cm}\text{on $\partial\Omega(t)$,}\label{eq:swimmer_imposed_BCs}
\end{equation}
where the first line corresponds to continuity of the liquid velocities across the interface and the second and third lines represent diffusion-reaction mass balance of the bulk surfactants. Here, $\vec{n}$ is the outer surface normal of $\Omega_1$ (Fig.~\ref{fig:microswimmer_sketch}). The opposite signs on the right-hand sides of the second and third lines stem from the anti-parallel outer surface normals of $\Omega_1$ and $\Omega_2$. We assume that the interface $\partial\Omega$ moves with the liquid velocity $\vec{v}_1=\vec{v}_2$, which is reasonable if no liquid is transferred between the drop and the outer liquid. Therefore, at $\partial\Omega$ the bulk species $C_1, C_2$ are advected exactly with the velocity of the interface,~i.e., they cannot accumulate at the interface due to advection. For this reason, Eqs.~(\ref{eq:swimmer_imposed_BCs}) only include the diffusive fluxes $\vec{j}_1, \vec{j}_2$ and no advective contributions in the surfactant mass transfer \citep{SlatterySagisOh2007}. 

Using the balance equations (\ref{eq:swimmer_balance_eqs}) and the associated boundary conditions [the second and third lines of Eqs.~(\ref{eq:swimmer_imposed_BCs}], we obtain for the time derivative of Eq.~(\ref{eq:F_swimmer}) (see Appendix \ref{app:swimmers_calculations})
\begin{align}
\ddt{F} =& \sum_{i=1}^2\int_{\Omega_i}\nab\mu_i\cdot\vec{j}_i\:\diff V \nonumber\\
&+\int_{\Omega_1} \nab p_\mathrm{osm,1}\cdot\vec{v}_1\:\diff V+\int_{\Omega_2}\nab p_\mathrm{osm,2}\cdot\vec{v}_2\:\diff V\nonumber\\
&-\int_{\partial\Omega}\left[p_\mathrm{osm,1}\vec{v}_1-p_\mathrm{osm,2}\vec{v}_2\right]\cdot\vec{n}\:\diff S\label{eq:swimmer_Fdot}\\
&+\int_{\partial\Omega}\left[-(2\sigma\kappa\vec{n}+\nab_\mathrm{s}\sigma)\cdot\vec{v}_1+\nab_\mathrm{s}\mu_\Gamma\cdot\vec{j}_\Gamma\right]\diff S\nonumber\\
&-\int_{\partial\Omega}\left[\sum_{\alpha=1}^2(A_\alpha^+-A_\alpha^-)\omega_\alpha\right]\diff S,\nonumber
\end{align}
where we have identified the chemical potentials $\mu_i=f_i'$  ($i=1,2,\Gamma$), the osmotic pressures $p_\mathrm{osm,i}=c_if'_i-f_i$ ($i=1,2$), the surface tension $\sigma = f_\Gamma-\Gamma f_\Gamma'$, and the partial affinities
\begin{equation}
\begin{gathered}
A_1^+ = \mu_1, \hspace{0.25cm} A_1^- = \mu_\Gamma, \\
A_2^+ = \mu_2, \hspace{0.25cm} A_2^- = \mu_\Gamma.
\end{gathered}\label{eq:swimmer_partial_A}
\end{equation}
For the dissipation potential, we employ
\begin{equation}
\Phi = \Phi_\mathrm{vis}+\Phi_\mathrm{diff}+\Phi_\mathrm{react},\label{eq:swimmer_phi_sum}
\end{equation}
where viscous, diffusive and reactive contributions are given by
\begin{equation}
\begin{aligned}
\Phi_\mathrm{vis} =& \sum_{i=1}^2\frac{1}{4\eta_i}\int_{\Omega_i} \underline{\tau}_i:\underline{\tau}_i\diff V,\\
\Phi_\mathrm{diff} =& \frac{1}{2}\left[\sum_{i=1}^2\int_{\Omega_i} \frac{\kbt}{D_ic_i} j_i^2\:\diff V+\int_{\partial\Omega} \frac{\kbt}{D_\Gamma\Gamma} j_\Gamma^2\:\diff S\right], \\
\Phi_\mathrm{react} =&\frac{1}{2}\kbt \sum_{\alpha=1}^2\int_{\partial\Omega}\left[\left(\omega_\alpha^-+\omega_\alpha\right)\ln\left(\frac{\omega_\alpha^-+\omega_\alpha}{\omega_\alpha^-}\right)\right.\\
&+\left.\left(\omega_\alpha^+-\omega_\alpha\right)\ln\left(\frac{\omega_\alpha^+-\omega_\alpha}{\omega_\alpha^+}\right)\right]\diff S,
\end{aligned}\label{eq:swimmer_phis}
\end{equation}
with the deviatoric liquid stresses
\begin{equation}
\underline{\tau}_i = \eta_i\left[\nab\vec{v}_i+(\nab\vec{v}_i)^\mathrm{T}\right], \hspace{0.25cm}i=1,2,
\end{equation}
where $\eta_1,\eta_2>0$ are the dynamic viscosities of the two liquids. Further, $D_1, D_2, D_\Gamma>0$ are diffusion constants and the forward and backward fluxes obey local detailed balance (\ref{eq:local_db_N_surfs}) with the affinities (\ref{eq:swimmer_partial_A}). Because we have already used the second and third lines of Eqs.~(\ref{eq:swimmer_imposed_BCs}) to eliminiate diffusive boundary fluxes in Eq.~(\ref{eq:swimmer_Fdot}), we only impose incompressibility (\ref{eq:swimmer_incompressibility}) and the first line of Eqs.~(\ref{eq:swimmer_imposed_BCs}) via Lagrange multipliers,
\begin{equation}
\begin{aligned}
\hat{G}_1 &= \int_{\Omega_1}\tilde{p}_1\div\vec{v}_1\diff V, \\
\hat{G}_2 &= \int_{\Omega_2}\tilde{p}_2\div\vec{v}_2\diff V, \\
\hat{G}_3 &= \int_{\partial\Omega} \vec{\lambda}\cdot(\vec{v}_1-\vec{v}_2)\diff S, 
\end{aligned}\label{eq:swimmer_constraints}
\end{equation}
with the Lagrange multipliers $\tilde{p}_1, \tilde{p}_2,\vec{\lambda}$. Minimization of the Rayleighian
\begin{equation}
R = \ddt{F}+\Phi-\sum_{l=1}^3 \hat{G}_l\label{eq:swimmer_rayleighian}
\end{equation}
with respect to the liquid velocities, diffusive and reactive fluxes and the Lagrange multipliers then yields 
\begin{gather}
\div(-p_i\underline{\mathds{1}}+\underline{\tau}_i) = 0\hspace{0.25cm}\text{in $\Omega_i(t)$},\hspace{0.25cm} i=1,2, \nonumber\\
\vec{j}_i = -\frac{D_ic_i}{\kbt}\nab\mu_i\hspace{0.25cm}\text{in $\Omega_i(t)$},\hspace{0.25cm} i=1,2, \nonumber\\
\vec{j}_\Gamma = -\frac{D_\Gamma\Gamma}{\kbt}\nab\mu_\Gamma\hspace{0.25cm}\text{on $\partial\Omega(t)$},\label{eq:swimmer_minimum_R}\\
\left[-(p_1-p_2)\underline{\mathds{1}}+\underline{\tau}_1-\underline{\tau}_2\right]\cdot\vec{n}=2\sigma\kappa\vec{n}+\nab_\mathrm{s}\sigma\hspace{0.25cm}\text{on $\partial\Omega(t)$},\nonumber\\
\omega_\alpha = \omega_\alpha^+-\omega_\alpha^-\hspace{0.25cm}\text{on $\partial\Omega(t)$},\hspace{0.25cm} \alpha=1,2,\nonumber
\end{gather}
and further recovers Eqs.~(\ref{eq:swimmer_incompressibility}) and the first line of Eqs.~(\ref{eq:swimmer_imposed_BCs}). In Eqs.~(\ref{eq:swimmer_minimum_R}) we have introduced the total liquid pressures $p_i = \tilde{p}_i+p_\mathrm{osm,i}$ ($i=1,2$). We leave out the equation determining $\vec{\lambda}$ as it decouples from the remaining ones. The first line of Eqs.~(\ref{eq:swimmer_minimum_R}) corresponds to the Stokes equations for both liquids. The second, third and fifth lines give the flux-force relations for the diffusive and reactive fluxes. The fourth line is the standard hydrodynamic normal stress discontinuity at liquid-liquid interfaces \citep{SlatterySagisOh2007}, which is recovered here as a natural boundary condition. The description of the closed system comprises Eqs.~(\ref{eq:swimmer_incompressibility})-(\ref{eq:swimmer_imposed_BCs}) and Eqs.~(\ref{eq:swimmer_minimum_R}). Since the requirements discussed in Sections \ref{sec:general_recipe} and \ref{sec:proof_w_constraints} are fulfilled, it is a gradient dynamics on $F$.

\subsubsection{Chemostats and model specifications}
\label{eq:chemostats_swimmers}
For sustained self-propulsion, the system must be driven out of equilibrium, which we account for via chemostatting. To this end, we assume that the liquids $\Omega_1$ and $\Omega_2$ constitute large reservoirs for the bulk species $C_1$ and $C_2$, respectively, which therefore become external species. The corresponding bulk chemostat fluxes $I_1^\mathrm{bulk}, I_2^\mathrm{bulk}$ enter the balance equations for both species,
\begin{equation}
\begin{aligned}
\partial_t c_1 +\div(c_1\vec{v}_1) &= -\div \vec{j}_1+I_1^\mathrm{bulk}\hspace{0.25cm}\text{in $\Omega_1(t)$,}\\
\partial_t c_2 +\div(c_2\vec{v}_2) &= -\div \vec{j}_2+I_2^\mathrm{bulk}\hspace{0.25cm}\text{in $\Omega_2(t)$,}
\end{aligned}\label{eq:swimmer_chemostatting_bulk}
\end{equation}
and also additional fluxes $I_1^\mathrm{surf},I_2^\mathrm{surf}$ appear in the boundary mass balances,
\begin{equation}
\begin{aligned}
\vec{j}_1 \cdot \vec{n} +I_1^\mathrm{surf} &= \omega_1 \\
\vec{j}_2 \cdot \vec{n} -I_2^\mathrm{surf}&= -\omega_2
\end{aligned}\hspace{0.25cm}\text{on $\partial\Omega(t)$.} \label{eq:swimmer_chemostatting_interface}
\end{equation}
Note that the signs of $I_1^\mathrm{surf},I_2^\mathrm{surf}$ are again opposite due to the anti-parallel outer surface normals of $\Omega_1$ and $\Omega_2$. The chemostat exchange is therefore represented by a bulk contribution $I_y^\mathrm{bulk}$ and an interface contribution $I_y^\mathrm{surf}$. The introduction of additional chemostat fluxes at the interface is necessary,~e.g., if one wants to chemostat such that $\mu_1,\mu_2$ are spatially uniform since this implies vanishing diffusive fluxes $\vec{j}_1, \vec{j}_2$ in the final dynamic equations. If one kept the boundary mass balances as in Eqs.~(\ref{eq:swimmer_imposed_BCs}), no exchange between the interface and the bulk liquids would  be possible for uniform chemostatting. The currents $I_y^\mathrm{surf}$ are thus needed to sustain the reactive fluxes $\omega_1, \omega_2$ across the boundary for given chemostatted values of $\mu_1, \mu_2$.

\begin{figure}
\centering
\includegraphics[width=\columnwidth]{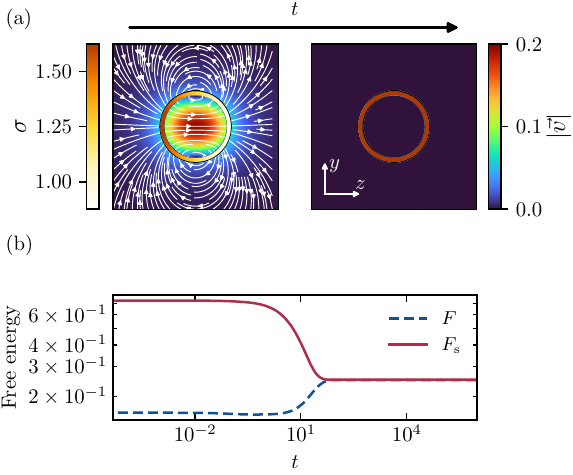}
\caption{Swimmer relaxation to thermodynamic equilibrium for the passive case $\mu_1^\mathrm{c} = \mu_2^\mathrm{c}$ of the model (\ref{eq:swimmer_f_gamma_entropic})-(\ref{eq:swimmer_k2}). (a) Cross-section of a three-dimensional swimmer in the $yz$-plane at $x=0$ slightly after initialization of the numerical simulation (left) and later at thermodynamic equilibrium (right). The system is axisymmetric with respect to the $z$-axis. Initially, both liquids are at rest and there is more surfactant on the right hemisphere of the liquid-liquid interface. The drop is initially spherical and only weakly deforms at later times. At thermodynamic equilibrium, both liquids are at rest and the surfactant concentration on the interface is uniform. Streamlines visualize the liquid velocities in the laboratory frame in- and outside the swimmer with magnitude $\vert\vec{v}\vert$ indicated by color. The colored ring visualizes the position of the liquid-liquid interface where the color indicates the local surface tension $\sigma = \sigma_0 -\kbt\Gamma$. The panels in (a) only show a small section of the full domain centered about the swimmer position in each panel. The full domain is cylindrical with an $yz$-cross section $[-1,1]\times[-1,1]$ in arbitrary units. The initial drop radius is $R=0.1$. In addition to Eqs.~(\ref{eq:swimmer_f_gamma_entropic})-(\ref{eq:swimmer_k2}) we impose vanishing liquid velocity $\vec{v}_2$ of the outer liquid at the cylinder walls. This does not affect dissipation (cf.~Example 2 of Appendix \ref{app:constraint_examples}). The remaining parameters are in arbitrary units $\eta_1 = 1.5, \eta_2=0.05, \sigma_0 = 2, \kbt =0.75, D_\Gamma=1\times 10^{-3},\Gamma_0 = 1, \mu_1^\mathrm{c}=\mu_2^\mathrm{c}=-4.5, \delta=1\times 10^{-2}, k_1 =1\times 10^{-3}, k_{2,0} =0.1$ and $k_{2,1}=0.08$. (b) Corresponding time evolution in log-log scaling of the free energy $F$ given in Eq.~(\ref{eq:F_swimmer}) [dropping the first two terms as they are constants] and the semi-grand free energy $F_\mathrm{s}$ given in Eq.~(\ref{eq:F_s_swimmer_simple}). As the system relaxes to thermodynamic equilibrium, the semi-grand free $F_\mathrm{s}$ energy decreases monotonically.}
\label{fig:swimmer_passive}
\end{figure}

\begin{figure}
\centering
\includegraphics[width=\columnwidth]{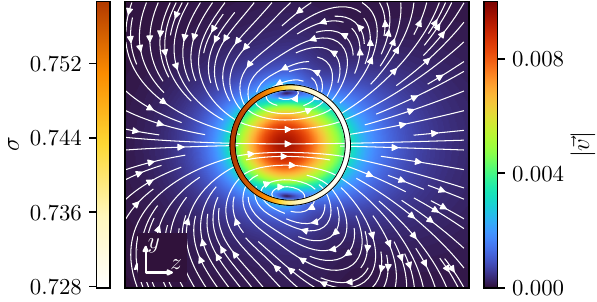}
\caption{Snapshot of steady self-propulsion of a swimmer in the case $\mu_1^\mathrm{c}>\mu_2^\mathrm{c}$ for the model (\ref{eq:swimmer_f_gamma_entropic})-(\ref{eq:swimmer_k2}). The style is as in Fig.~\subref{fig:swimmer_passive}{(a)}. The system is axisymmetric along the $z$-axis and the swimmer steadily propels to the right with the center-of-mass velocity $v_\mrm{com} \approx 0.004$. Liquid velocity streamlines are shown in the laboratory frame. The model parameters, numerical domain and initial conditions are as in Fig.~\ref{fig:swimmer_passive} except for $\mu_1^\mathrm{c}=3.75$ and $\mu_2^\mathrm{c}=-7.5$.}
\label{fig:swimmer_active}
\end{figure}

Employing constraints for the chemostat fluxes in OVP allows one to control the chemical potentials of the external species. We now only consider the case of uniform constant chemostatting with $\mu_1=\mu^\mathrm{c}_1, \mu_2=\mu^\mathrm{c}_2$ everywhere and where $\mu^\mathrm{c}_1,\mu^\mathrm{c}_2$ are the chemostatted values. The fields $c_1, c_2$ are then also uniform and constant since the chemical potentials $\mu_1=f_1'(c_1), \mu_2=f_2'(c_2)$ only depend on the respective concentrations and assuming that $f_1'$ and $f_2'$ are invertible (i.e., there is no bulk phase separation). We further assume that the interface is only sparsely covered by surfactant such that the surfactant free energy at the interface is purely entropic,
\begin{equation}
f_\Gamma(\Gamma)= \sigma_0 +\kbt\Gamma\left(\ln\frac{\Gamma}{\Gamma_0}-1\right),\label{eq:swimmer_f_gamma_entropic}
\end{equation}
where $\Gamma_0$ is a reference concentration and $\sigma_0$ is the surface tension of the bare interface. This yields the chemical potential
\begin{equation}
\mu_\Gamma = f_\Gamma' = \kbt\ln\frac{\Gamma}{\Gamma_0},
\end{equation} 
and the linear surface tension equation of state 
\begin{equation}
\sigma = f_\Gamma-\Gamma f_\Gamma'=\sigma_0-\kbt\Gamma.
\end{equation}
In total, we then obtain the reduced model equations
\begin{gather}
\div(-p_i\underline{\mathds{1}}+\underline{\tau}_i) = 0\hspace{0.25cm}\text{in $\Omega_i(t)$},\hspace{0.25cm} i=1,2,\nonumber\\
\nab \cdot \vec{v}_i =0\hspace{0.25cm}\text{in $\Omega_i(t)$},\hspace{0.25cm} i=1,2,\nonumber\\
\vec{v}_1=\vec{v}_2\hspace{0.25cm}\text{on $\partial\Omega(t)$},\label{eq:swimmer_reduced_model}\\
\left[-(p_1-p_2)\underline{\mathds{1}}+\underline{\tau}_1-\underline{\tau}_2\right]\cdot\vec{n}=2\sigma\kappa\vec{n}+\nab_\mathrm{s}\sigma\hspace{0.25cm}\text{on $\partial\Omega(t)$},\nonumber\\
\partial_t\Gamma + \nab_\mathrm{s}\cdot(\Gamma\vec{v}_1) = D_\Gamma\nab_\mathrm{s}^2\Gamma + \omega_1 + \omega_2\hspace{0.25cm}\text{on $\partial\Omega(t)$}, \nonumber
\end{gather}
with the reactive fluxes given by 
\begin{equation}
\begin{aligned}
\omega_1 &= k_1\left(e^{\frac{\mu_1^\mathrm{c}}{\kbt}}-e^{\frac{\mu_\Gamma}{\kbt}}\right),\\
\omega_1 &= k_2(\nab_\mathrm{s}\cdot \vec{v}_2)\left(e^{\frac{\mu_2^\mathrm{c}}{\kbt}}-e^{\frac{\mu_\Gamma}{\kbt}}\right),
\end{aligned}
\end{equation}
where the rate function $k_1$ is chosen as constant and $k_2$ depends on the outer liquid flow as 
\begin{equation}
k_2(\nab_\mathrm{s}\cdot \vec{v}_2) = k_\mathrm{2,0}-k_\mathrm{2,1}\tanh \left(\frac{\nab_\mathrm{s}\cdot \vec{v}_2}{\delta}\right), \label{eq:swimmer_k2}
\end{equation}
where $k_{2,0},k_{2,1},\delta>0$ are constants with $k_{2,0}>k_{2,1}$. Eq.~(\ref{eq:swimmer_k2}) smoothly interpolates between the minimum and maximum transfer rates $k_{2,0}-k_{2,1}$ and $k_{2,0}+k_{2,1}$. It expresses that surfactant transfer between the interface and the outer liquid is enhanced in interfacial regions where the tangential liquid flow is converging ($\nab_\mathrm{s}\cdot \vec{v}_2<0$). For example, this could be due to dissolution of the drop into surrounding surfactant micelles (e.g., for oil drops in a surrounding aqueous phase) which also transfers surfactants from the interface into the outer liquid \citep{MKHB2016arcmp,Mich2023arfm}. Since dissolution occurs mainly in the wake of the moving drop where $\nab_\mathrm{s}\cdot \vec{v}_2<0$, this is captured by Eq.~(\ref{eq:swimmer_k2}) if $\mu^\mathrm{c}_2<\mu_\Gamma$ such that transfer from the interface to the surrounding bulk is promoted. The assumption that the interface $\partial\Omega$ moves with the liquid velocity $\vec{v}_1=\vec{v}_2$ is then only valid if the change in drop volume is negligible on the considered time scales. Therefore, Eq.~(\ref{eq:swimmer_k2}) should be seen as an effective simplified description that captures the essential part of the complex mass transfer physics occuring in experiments. A similar dependence of surfactant mass transfer on the outer liquid flow is employed for stochastic micelle adsorption in Ref.~\citep{ScSt2016pf}. Note that if one chooses $k_2=\mathrm{const.}$ instead, no sustained self-propulsion occurs since this coupling between the surfactant transfer at the interface and the liquid velocity is a crucial part of the self-propulsion mechanism \cite{MKHB2016arcmp}.

The model (\ref{eq:swimmer_f_gamma_entropic})-(\ref{eq:swimmer_k2}) captures an open system in contact with two reservoirs corresponding to the drop and outer liquid bulks. We show in Appendix \ref{app:swimmers_calculations} that the general results from Section \ref{sec:chemostats_general} apply. In particular, for $\mu_1^\mathrm{c}=\mu_2^\mathrm{c}$ the swimmer is passive and relaxes to thermodynamic equilibrium (Fig.~\ref{fig:swimmer_passive}) and for $\mu_1^\mathrm{c}>\mu_2^\mathrm{c}$ sustained self-propulsion is possible (Fig.~\ref{fig:swimmer_active}).

\subsubsection{Discussion and relation to existing models}\label{sec:swimmer_discussion}
In this section, we have derived a thermodynamically consistent  description of a particular kind of Marangoni-driven microswimmer,~i.e., self-propelled surfactant-laden liquid drops immersed in a bulk liquid. Similarly to the case of the surfactant-covered liquid film considered in Section \ref{sec:stokes_reactive_surfs}, we have seen how the well-known hydrodynamic stress balance at liquid-liquid interfaces and the expression for the surface tension arise from a thermodynamically consistent description via OVP. We have further seen that the general thermodynamic results from Section \ref{sec:chemostats_general} also apply when chemical reactions appear as mass transfer processes at dynamic boundaries, here mediating the surfactant transfer between the respective bulk phases and the liquid-liquid interface. From this it becomes directly apparent that even in settings that go far beyond open chemical reaction networks in well-mixed reactors, the central physical concepts are still applicable as formulated in Section \ref{sec:chemostats_general}. Here, an important consequence is that for uniform constant chemostatting, generally at least two external species are necessary to drive the system out of equilibrium.\footnote{This can be seen be noting that when only one external species is present, it is always a potential species since the total mass of chemical species is always a broken conservation law in the open setting. The coefficient matrix discussed in $\tensg{\ell}$ in Sections \ref{sec:chemostats_general_L} to \ref{sec:chemostats_general_muref} is then simply a $1\times 1$-matrix that is trivially square and invertible. Consequently, there are no force species and Eq.~(\ref{eq:generic_Wdot_nc_uni_const_2}) is identically zero,~i.e., there is no nonequilbrium driving.} This implies on purely thermodynamic grounds that theoretical descriptions of Marangoni swimmers that only consider a single surfactant reservoir cannot capture sustained self-propulsion if formulated thermodynamically consistently. See Ref.~\cite{ScSt2016pf} for an example with stochastic reservoir exchange. Commonly, this is resolved by introducing a fixed surfactant concentration in the far-field which acts as another chemostat in addition to the drop bulk \cite{ReRV1994pf,HMKT2014sm, Mich2023arfm,EnKi2021epje}. For a related discussion for self-propelled drops on solid substrates, see Ref.~\cite{NiVT2026epjst}. Additionally, we remark that the here-assumed dependence of the rate $k_2(\nab_\mathrm{s}\cdot \vec{v}_2)$ on the fluid flow is not necessary for sustained self-propulsion if one also allows for spatial gradients in the bulk surfactant concentrations \cite{Mich2023arfm}. In the present case, this is excluded since we have assumed uniform constant chemostatting of the bulk phases for simplicity. For the description of the chemostatted system, one would then need to keep track of the concentration fields in the ambient liquid and on the interface, and introduce corresponding chemostat currents only in the drop bulk and at some boundary of the outer liquid.

\subsection{Poroelastic two-phase model for a chemically fueled gel}\label{sec:gel}
\subsubsection{General model equations}\label{sec:gel_general}
\begin{figure}
\centering
\includegraphics[width=\columnwidth]{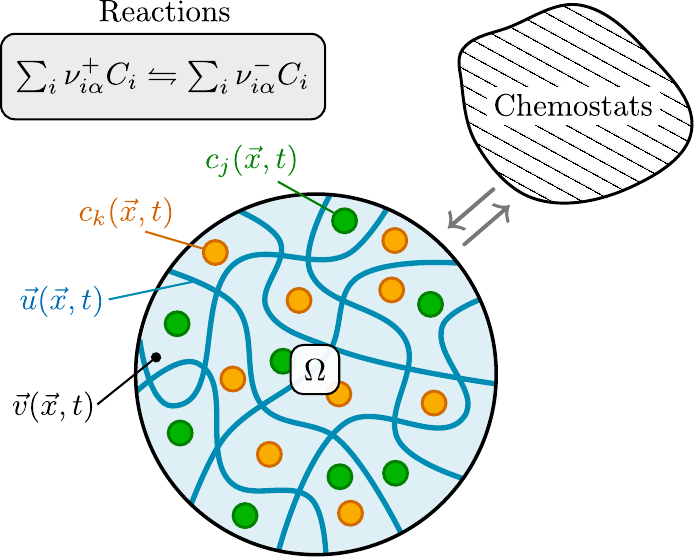}
\caption{Sketch of a (two-dimensional) chemically fueled gel with dissolved reacting species. The polymer network (dark blue lines) is interpentrated by a viscous liquid (light blue). Several chemical species $C_i$ are dissolved in the gel and can undergo chemical reactions with stoichiometric coefficients $\nu_{i\alpha}^+$ and $\nu_{i\alpha}^+$. We show two of such species (green and orange particles). The gel is in contact with chemostats exchanging some of the dissolved species. The static domain is denoted by $\Omega$. The elastic displacement is given by $\vec{u}\xt$, the liquid velocity by $\vec{v}\xt$ and the chemical concentrations of the dissolved species are $c_i\xt$.}
\label{fig:gel_sketch}
\end{figure}
As the final example, we consider a polymeric gel corresponding to a homogeneous mixture of an elastic cross-linked polymer network and a viscous liquid (Fig.~\ref{fig:gel_sketch}). The mixture can be seen as a poroelastic material where the liquid interpenetrates the polymer network. A total of $N$ chemical species $C_i$ are dissolved in the gel and can alter the elastic properties of the polymer network. Some of the species are in exchange with chemostatted reservoirs, rendering the system open. We again denote internal species by $C_x$ and the external chemostatted ones by $C_y$. For the description of the elastic component, we follow Refs.~\citep{Doi2011jpcm, Doi2009jpsj} and restrict ourselves to small deformations $\vec{u}(\vec{x}, t)$ of the polymer network from some reference configuration with vanishing elastic stress (in the absence of chemical species). Specifically, we assume that the deformation gradients $\nab \vec{u}\xt$ are small.  Here, $\vec{x}$ are Eulerian (laboratory frame) coordinates and $\nab$ is the corresponding spatial gradient operator. The liquid velocity is denoted by $\vec{v}(\vec{x},t)$ and the concentrations of the chemical species are $c_i\xt$ (particles per unit volume). The index $i$ runs over both internal and external species. The gel velocity $\vec{w}\xt$ is given by the average
\begin{equation}
\vec{w} = \phi\partial_t\vec{u}+(1-\phi)\vec{v},\label{eq:v_g}
\end{equation}
where $\phi=\mathrm{const.}$ is the uniform constant volume fraction of the polymer network. The volume fractions of the chemical species are assumed negligible. We impose incompressibility of the gel,
\begin{equation}
\nab \cdot \vec{w}=0. \label{eq:gel_incompressible}
\end{equation}
Note that both Eqs.~(\ref{eq:v_g}) and (\ref{eq:gel_incompressible}) already make use of the smallness of $\nab \vec{u}$ to identify the polymer network velocity with the Eulerian time derivative $\partial_t \vec{u}\xt$, and in the assumption of a uniform constant $\phi$ despite allowing for polymer network expansion and compression \citep{Doi2009jpsj}. The chemical species obey the balance equations
\begin{equation}
\begin{aligned}
\partial_t c_x +\div(\vec{w}c_x) &= -\div\vec{j}_x-\sum_\alpha (\nu^+_{x\alpha}-\nu^-_{x\alpha})\omega_\alpha, \\
\partial_t c_y+\div(\vec{w}c_y) &= -\div\vec{j}_y-\sum_\alpha (\nu^+_{y\alpha}-\nu^-_{y\alpha})\omega_\alpha+I_y,
\end{aligned}\label{eq:balance_eqs_c_gel}
\end{equation}
where $c_x, c_y$ are the densities of the internal and external species, respectively, $\vec{j}_x, \vec{j}_y$ are corresponding diffusive fluxes and $I_y$ are the exchange fluxes with the chemostats. As before $\nu^+_{i\alpha},\nu^-_{i\alpha}$ are the stoichiometric coefficients of species $i$ in reaction $\alpha$ and $\omega_\alpha$ are the reactive fluxes. The chemical species are advected with the gel velocity $\vec{w}$. This is appropriate,~e.g., if they are dissolved in the liquid and also bind to the polymer network. 

We consider a static domain $\Omega$ with no-flux boundary conditions for the diffusive fluxes,
\begin{equation}
\vec{n}\cdot\vec{j}_i = 0 \text{\hspace{0.25cm} on $\partial\Omega$},\label{eq:gel_neumann_BC}
\end{equation}
where $\vec{n}$ is the outer boundary normal. We further impose vanishing displacement and liquid velocity at the boundary,
\begin{equation}
\begin{aligned}
\vec{u} &= 0 \text{\hspace{0.25cm} on $\partial\Omega$},\\
\vec{v} &= 0 \text{\hspace{0.25cm} on $\partial\Omega$}.
\end{aligned}\label{eq:gel_dirichlet_BC}
\end{equation}
We remark that the first line of Eqs.~(\ref{eq:gel_dirichlet_BC}) implies that $\partial_t \vec{u}$ also vanishes on $\partial\Omega$. These formulations are even equivalent if one initially has $\vec{u}(\vec{x},t=0)=0$ at the boundary, which we shall always assume. In total, from Eqs.~(\ref{eq:gel_dirichlet_BC}) it follows that the gel velocity $\vec{w}$ also vanishes on the boundary.

The free energy of the system comprises elastic and chemical contributions,
\begin{equation}
F= F_\mathrm{el}+F_\mathrm{chem},\label{eq:F_gel}
\end{equation}
which are given by 
\begin{equation}
\begin{aligned}
F_\mathrm{el} &= \int_\Omega \left[\frac{1}{2}K(\nab\cdot\vec{u}+g_\mathrm{cm})^2+\frac{1}{4G}\underline{S}:\underline{S}\right]\diff V, \\
F_\mathrm{chem} &= \int_\Omega f_\mathrm{chem}\:\diff V,
\end{aligned}\label{eq:F_el_chem}
\end{equation}
where $K$ and $G$ are the osmotic bulk modulus and the elastic shear modulus of the polymer network. The elastic shear stress is given by 
\begin{equation}
\underline{S} = G\left[(\nab\vec{u})+(\nab\vec{u})^\mrm{T}-\frac{2}{d}(\nab\cdot\vec{u})\underline{\mathds{1}}\right]\label{eq:S_tens},
\end{equation}
where $d$ is the number of spatial dimensions. This ensures that $\tr \underline{S} = \sum_{n=1}^d S_{nn}=0$. The functions $g_\mathrm{cm}(c_1,\ldots, c_N)$ and $f_\mathrm{chem}(c_1,\ldots, c_N)$ depend on the densities of the chemical species. In particular, $g_\mathrm{cm}$ represents an isotropic chemomechanical stress that promotes local expansion ($g_\mathrm{cm}<0$) or compression ($g_\mathrm{cm}>0$) of the polymer network. The chemical free energy density $f_\mathrm{chem}$ corresponds to the free energy of the chemical species in absence of the elastic network.

The dissipation potential is given by
\begin{equation}
\Phi = \Phi_\mathrm{vis} + \Phi_\mathrm{fric}+\Phi_\mathrm{diff}+ \Phi_\mathrm{react},\label{eq:Phi_gel}
\end{equation}
where 
\begin{align}
\Phi_\mathrm{vis} &=\frac{1}{4\eta}\int_\Omega \underline{\tau}:\underline{\tau}\:\diff V, \nonumber\\
\Phi_\mathrm{fric}&=\frac{1}{2}\zeta\int_\Omega (\partial_t\vec{u}-\vec{v})^2\:\diff V,\nonumber\\
\Phi_\mathrm{diff}&=\frac{1}{2}\int_{´\Omega}\sum_{i,k}\vec{j}_i\cdot(\widehat{D}_{ik}\vec{j}_k)\:\diff V,\\
\Phi_\mathrm{react}&=\frac{1}{2}\kbt \sum_\alpha\int_\Omega\left[\left(\omega_\alpha^-+\omega_\alpha\right)\ln\left(\frac{\omega_\alpha^-+\omega_\alpha}{\omega_\alpha^-}\right)\right.\nonumber\\
&+\left.\left(\omega_\alpha^+-\omega_\alpha\right)\ln\left(\frac{\omega_\alpha^+-\omega_\alpha}{\omega_\alpha^+}\right)\right]\diff V\nonumber
\end{align}
respectively correspond to viscous dissipation, friction between the polymer network and the liquid, dissipation by diffusion and dissipation by chemical reactions. Here, $\zeta>0$ is a friction constant. Further, $\tensg{D}=(D_{ik})$ is an $N\times N$ symmetric positive-definite diffusion matrix and $\widehat{D}_{ik}$ are the entries of its inverse. The deviatoric liquid stress is given by
\begin{equation}
\underline{\tau} = \eta\left[\nab\vec{v}+(\nab\vec{v})^\mrm{T}\right], \label{eq:tau_gel}
\end{equation}
with the constant dynamic viscosity $\eta>0$ of the liquid. We neglect contributions from liquid compression and expansion in Eq.~(\ref{eq:tau_gel}) which could be added in principle. If the polymer network is viscoelastic instead of purely elastic, an analogous additional viscous dissipation for $\partial_t \vec{u}$ could be added to Eq.~(\ref{eq:Phi_gel}) to obtain a Kelvin-Voigt description of viscoelasticity for the polymer network. As usual, the reactive forward and backward fluxes are related by local detailed balance,
\begin{equation}
\begin{aligned}
\kbt \ln\frac{\omega_\alpha^+}{\omega_\alpha^-} &= A^+_\alpha-A^-_\alpha, \\ 
A_\alpha^{\pm} &= \sum_i \nu^\pm_{i\alpha}\mu_i,
\end{aligned}
\end{equation}
with the chemical potentials
\begin{equation}
\mu_i = \funcd{F}{c_i}=K(\nab\cdot\vec{u}+g_\mathrm{cm})\frac{\partial g_\mathrm{cm}}{\partial c_i} + \frac{\partial f_\mathrm{chem}}{\partial c_i}.\label{eq:chem_pot_gel_general}
\end{equation}

The Rayleighian is given by
\begin{equation}
R = \ddt{F}+\Phi - \hat{G} - \sum_y \tilde{G}_y.\label{eq:Rayleighian_gel}
\end{equation}
We give the calculation of $\ddt{F}$ in Appendix \ref{app:Rayleigian_gel}. There, we already use the boundary conditions (\ref{eq:gel_neumann_BC}), (\ref{eq:gel_dirichlet_BC}) to eliminate boundary contributions. We also do this for the other boundary terms that appear when minimizing (\ref{eq:Rayleighian_gel}). Hence, we only impose the incompressibility condition (\ref{eq:gel_incompressible}) and chemostatting via Langrange multipliers,
\begin{equation}
\begin{aligned}
\hat{G} &= \int_\Omega p\xt\nab\cdot [\phi\partial_t\vec{u}+(1-\phi)\vec{v}]\:\diff V,\\
\tilde{G}_y &= \int_\Omega \mu^\mathrm{c}_y\xt[I_y - I_y^\mathrm{c}\xt]\:\diff V,
\end{aligned}\label{eq:gel_constraints}
\end{equation}
where $p\xt$ and $\mu_y^\mathrm{c}\xt$ are Lagrange multipliers. Minimization of (\ref{eq:Rayleighian_gel}) with respect to $\vec{v},\partial_t \vec{u}, \vec{j}_i, \omega_\alpha$ and all Lagrange multipliers yields the following equations in the bulk $\Omega$,
\begin{gather}
0=\div[-\phi p \underline{\mathds{1}}+\underline{\sigma}] -\zeta(\partial_t\vec{u}-\vec{v})-\phi\sum_i c_i\nab \mu_i, \nonumber\\
0=\div[-(1-\phi) p \underline{\mathds{1}}+\underline{\tau}] +\zeta(\partial_t\vec{u}-\vec{v})-(1-\phi)\sum_i c_i\nab \mu_i, \nonumber\\
0 = \div[\phi\partial_t \vec{u} +(1-\phi)\vec{v}],\nonumber \\
\vec{j}_i = -\sum_k D_{ik}\nab\mu_k,\label{eq:gel_equations}\\
\omega_\alpha = \omega_\alpha^+-\omega_\alpha^-, \nonumber\\
I_y = I_y^\mathrm{c}\xt,\nonumber\\
\mu_y = \mu_y^\mathrm{c}\xt,\nonumber
\end{gather}
where we have introduced the elastic stress
\begin{equation}
\underline{\sigma} = K(\nab\cdot\vec{u}+g_\mathrm{cm})\underline{\mathds{1}}+\underline{S}.
\end{equation}
The first two lines of Eqs.~(\ref{eq:gel_equations}) reflect the force balances of the elastic solid and the viscous liquid, respectively. They each incorporate the divergence of an effective elastic or viscous stress, polymer-liquid friction and forces stemming from the presence of the dissolved chemicals. Note that without chemomechanical coupling ($g_\mathrm{cm}=0$), the latter are related to the osmotic pressure gradient via
\begin{equation}
\sum_i c_i\nab \mu_i  = \nab p_\mathrm{osm},
\end{equation} 
with  the osmotic pressure $p_\mathrm{osm}=\sum_ic_i\frac{\partial f_\mathrm{chem}}{\partial c_i}-f_\mathrm{chem}$. When the free energy includes chemomechanical coupling or also depends on,~e.g., the gradients $\nab c_i$ this is not the case and the term $\sum_i c_i\nab \mu_i$ should rather be seen as the (negative) divergence of a stress \citep{AnMW1998arfm}.

The gel dynamics is fully described by the balance equations (\ref{eq:balance_eqs_c_gel}), the boundary conditions (\ref{eq:gel_neumann_BC}), (\ref{eq:gel_dirichlet_BC}) and Eqs.~(\ref{eq:gel_equations}). To model particular systems, one must further specify the diffusive mobilities $D_{ik}$, the chemomechanical coupling $g_\mathrm{cm}$, the chemical free energies $f_\mathrm{chem}$, the stoichoimetric coefficients $\nu^\pm_{i\alpha}$, the forward and backward fluxes $\omega^\pm_\alpha$ (corresponding to a choice of $k_\alpha$, see Section \ref{sec:example_chem_react}) and the chemostat fluxes $I^\mathrm{c}_y\xt$. We show in Appendix \ref{app:Rayleigian_gel} that the general results from Section \ref{sec:chemostats_general} apply. For certain cases of chemostatting the open system therefore still relaxes to thermodynamic equilibrium where the semi-grand free energy is a Lyapunov functional.

\subsubsection{Example: Autocatalytic reaction network with linear chemomechanical coupling}\label{sec:gel_example}
\begin{figure}
\centering
\includegraphics[width=\columnwidth]{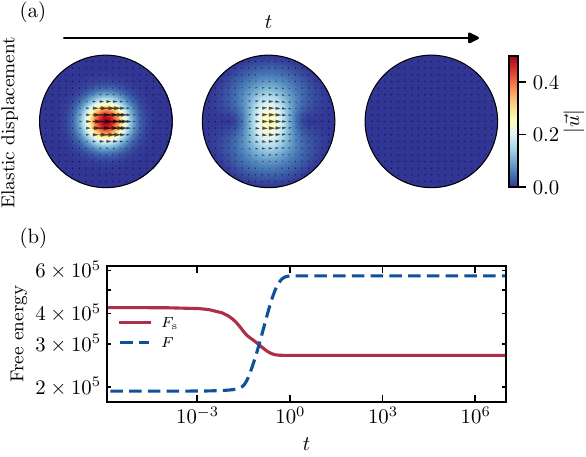}
\caption{(a) Gel dynamics in the open relaxational case $\mu^\mathrm{c}_3=\mu^\mathrm{c}_4$ on a circular domain for the model considered in Section \ref{sec:gel_example}. From left to right, the panels show the displacement in the initial state, an intermediate state and at thermodynamic equilibrium (vanishing displacement). The initial state corresponds to Gaussian perturbations in $u_x$ and $c_1, c_2$. Colors indicate the displacement magnitude $\vert \vec{u}\vert$, arrows visualize $\vec{u}$. (b) Corresponding time evolution in log-log scaling of the free energy $F$ and the semi-grand free energy given by Eq.~(\ref{eq:Fs_gel_simple}). In contrast to the free energy $F$, the semi-grand free energy $F_\mathrm{s}$ decreases monotonically until equilibrium is attained. The parameters are $\phi=0.3, \zeta=0.1. \eta=5, G=1, K=1, \chi=-0.3, k_1=0.3, k_2 = 2, k_3=0.01, \kbt=1, c_{1,0}=1,c_{2,0}=1, \mu_3^\mathrm{c}=3, \mu_4^\mathrm{c}=3, D_1=0.25, D_2=1.4$ in arbitrary units. The domain radius is $R_\Omega=100$.}
\label{fig:gel_passive}
\end{figure}

\begin{figure}
\centering
\includegraphics[width=\columnwidth]{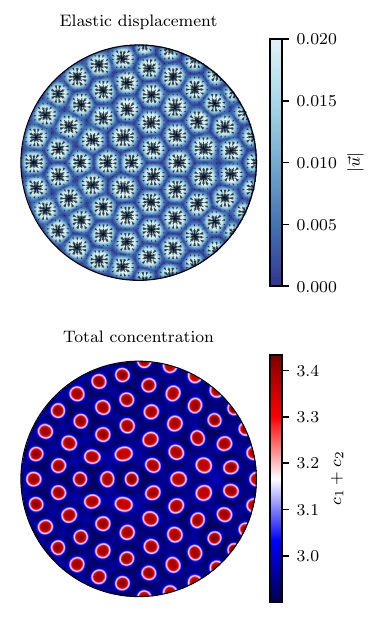}
\caption{Stationary pattern of the gel in the driven case $\mu^\mathrm{c}_3\neq\mu^\mathrm{c}_4$ and for chemically promoted contraction ($\chi >0$) on a circular domain for the model considered in Section \ref{sec:gel_example}. The top panel shows the displacement $\vec{u}$ [same style as in Fig.~\subref{fig:gel_passive}{(a)}]. In the bottom panel, colors show the total chemical concentration profile $c_1+c_2$. The gel forms an approximately hexagonal cell structure where in each cell the polymer network contracts inwards due to the increased local concentration. The parameters are as in Fig.~\ref{fig:gel_passive} except for $\zeta=1,\eta=1,\chi=0.5, \mu_3^\mathrm{c}=-1.4,\mu_4^\mathrm{c}=5, D_1=0.04$ in arbitrary units. The domain radius is $R_\Omega=10$.}
\label{fig:gel_turing}
\end{figure}
\begin{figure*}
\centering
\includegraphics[width=\textwidth]{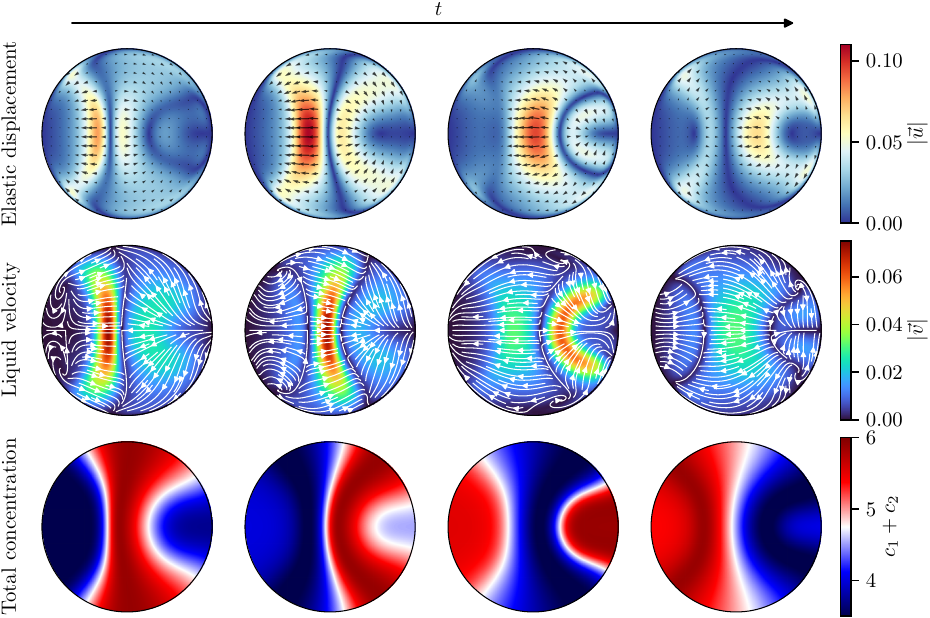}
\caption{Sustained chemomechanical wave propagation through the gel in the driven case $\mu^\mathrm{c}_3\neq\mu^\mathrm{c}_4$ with chemically promoted expansion ($\chi<0$) on a circular domain for the model considered in Section \ref{sec:gel_example}. The rows show (top to bottom) snapshots of the elastic displacement $\vec{u}$, the liquid velocity $\vec{v}$ and the total concentration $c_1+c_2$ as a wave propagates through the gel from left to right. In the top and bottom rows, the styles are as in Figs.~\ref{fig:gel_passive} and \ref{fig:gel_turing}. For the middle row, colors indicate the magnitude $\vert \vec{v}\vert$ of the liquid velocity and streamlines visualize $\vec{v}$. Time $t$ increases from left to right. The parameters are as in Fig.~\ref{fig:gel_passive} except for $\mu_3^\mathrm{c}=-1.4,\mu_4^\mathrm{c}=5$ in arbitrary units. The domain radius is $R_\Omega=100$.}
\label{fig:gel_wave}
\end{figure*}
We now specifically consider a gel with four chemical species and an autocatalytic reaction network (cf.~Section \ref{sec:film_w_autocat_surfs} and Example 1 in Appendix \ref{app:reaction_network_example})
\begin{equation}
\begin{aligned}
2C_1+C_2 &\stackrel{\alpha=1}{\leftrightharpoons} 3C_1, \\
C_1 &\stackrel{\alpha=2}{\leftrightharpoons} C_3, \\
C_2 &\stackrel{\alpha=3}{\leftrightharpoons} C_4,
\end{aligned}\label{eq:reaction_network_gel}
\end{equation}
where $C_3, C_4$ are external chemostatted species. The chemostat fluxes $I^\mathrm{c}_3\xt, I^\mathrm{c}_4\xt$ are chosen such that both the chemical potentials $\mu^\mathrm{c}_3, \mu^\mathrm{c}_4$ and concentrations $c_3, c_4$ are uniform and constant (this is possible simultaneously,~e.g., if $C_3, C_4$ are ideal noninteracting species). The dynamics of the chemical species then reduces only to $C_1, C_2$. We assume a linear chemomechanical coupling
\begin{equation}
g_\mathrm{cm} = \chi(c_1+c_2),\label{eq:f_cm_example}
\end{equation}
where $\chi$ is a constant. Expansion or compression of the polymer network is promoted for $\chi<0$ and $\chi>0$, respectively. The chemical free energy contribution is purely entropic. We neglect contributions from the external species since $c_3, c_4$ are uniform and constant and the domain $\Omega$ is static, 
\begin{equation}
f_\mathrm{chem} = \sum_{x=1}^2\kbt c_x\left(\ln \frac{c_x}{c_{x,0}}-1\right),\label{eq:f_chem_example}
\end{equation}
where $c_{1,0}, c_{2,0}>0$ are reference densities. For the reactive fluxes, we assume constant rates $k_\alpha$ ($\alpha=1,2,3$) yielding
\begin{equation}
\begin{aligned}
\omega_1 &= k_1\left(e^{\frac{2\mu_1+\mu_2}{\kbt}}-e^{\frac{3\mu_1}{\kbt}}\right), \\
\omega_2 &= k_2\left(e^{\frac{\mu_1}{\kbt}}-e^{\frac{\mu^\mathrm{c}_3}{\kbt}}\right), \\
\omega_3 &= k_3\left(e^{\frac{\mu_2}{\kbt}}-e^{\frac{\mu^\mathrm{c}_4}{\kbt}}\right).
\end{aligned}\label{eq:gel_example_reactive_fluxes}
\end{equation}
The diffusive mobility matrix is
\begin{equation}
\tensg{D} = \left(\begin{array}{cc@{\hspace{0.6cm}}c@{\hspace{.9cm}}c}
\frac{D_1}{\kbt}c_1 & 0 & \cdot & \cdot \\ 
0 & \frac{D_2}{\kbt}c_2 & \cdot & \cdot \\ 
\cdot  & \cdot  & \cdot  & \cdot  \\ 
\cdot  & \cdot  & \cdot  & \cdot 
\end{array} \right),
\end{equation}
where we only specify the upper-left $2\times2$ block since the concentrations and chemical potentials of $C_3, C_4$ are uniform and constant. Here, $D_1, D_2>0$ are diffusion constants. In total, the general model from Section \ref{sec:gel_general} in the bulk $\Omega$ then becomes
\begin{gather}
0=\div[-\phi p \underline{\mathds{1}}+\underline{\sigma}] -\zeta(\partial_t\vec{u}-\vec{v})-\phi\sum_{x=1}^2 c_x\nab \mu_x, \nonumber\\
0=\div[-(1-\phi) p \underline{\mathds{1}}+\underline{\tau}] +\zeta(\partial_t\vec{u}-\vec{v})-(1-\phi)\sum_{x=1}^2 c_x\nab \mu_x,\nonumber \\
0 = \div[\phi\partial_t \vec{u} +(1-\phi)\vec{v}],\label{eq:gel_reduced_model} \\
\partial_t c_1  =-\div(\vec{w}c_1)+ \div\left(\frac{D_1}{\kbt}c_1\nab\mu_1\right)+\omega_1-\omega_2, \nonumber\\
\partial_t c_2  = -\div(\vec{w}c_2)+\div\left(\frac{D_2}{\kbt}c_2\nab\mu_2\right)-\omega_1-\omega_3,\nonumber´
\end{gather}
with the boundary conditions on $\partial\Omega$
\begin{equation}
\begin{aligned}
\vec{u} &= 0, \\
\vec{v} &= 0, \\
\vec{j}_x\cdot\vec{n} &= 0, \hspace{0.25cm} x=1,2.
\end{aligned}\label{eq:gel_reduced_model_BCs}
\end{equation}
Note that the chemical potentials appearing in Eqs.~(\ref{eq:gel_example_reactive_fluxes}) and (\ref{eq:gel_reduced_model}) depend on the mechanical state of the gel, see Eq.~(\ref{eq:chem_pot_gel_general}). For the reaction network (\ref{eq:reaction_network_gel}), the system relaxes to thermodynamic equilibrium if  $\mu^\mathrm{c}_3=\mu^\mathrm{c}_4$, see Appendix \ref{app:Rayleigian_gel} and Example 1 of Appendix \ref{app:reaction_network_example}. Otherwise, it is driven by chemostatting and the gel can,~e.g., form cell-like spatial patterns in the contracile case $\chi >0$ (Fig.~\ref{fig:gel_turing}) or act as a medium for chemomechanical waves in the extensile case $\chi <0$ (Fig.~\ref{fig:gel_wave}). Note that in both active cases, the underlying reaction-diffusion system is in proximity of a Hopf-Turing codimension-two point \cite{MDBS1997pre,JBBE2001pre,DLDB1996pre} and already forms spatio-temporal patterns when decoupled from the poroelastic material.

\subsubsection{Discussion and relation to existing models}\label{sec:gel_discussion}
In this section, we have derived a thermodynamically consistent description of reactive chemically fueled (i.e., open) gels. As in Sections \ref{sec:stokes_reactive_surfs} and \ref{sec:swimmers}, we have shown that the general results from Section \ref{sec:chemostats_general} apply such that the entropy production rate as well as the chemical work rates associated with chemostatting can be identified. This allows one,~e.g., to determine whether the system is indeed active purely from the values of the chemostatted chemical potentials and the reaction network topology (encoding the broken and unbroken chemical conservation laws). When the gel is driven away from thermodynamic equilibrium by the chemostats it may,~e.g., exhibit contractile spatial patterns or extensile chemomechanical waves.

For the elastic component, in the present description we have restricted ourselves to small deformation gradients,~i.e., to linear elasticity. For a finite-strain description of poroelastic materials, see Ref.~\cite{ZaPe2026arxiv}. The type of gels we have considered here are locally isotropic,~i.e., there is no local polar or nematic order. Further, the elastic component of the gel (i.e., the polymer network) corresponds to an elastic solid rather than a viscoelastic liquid \cite{SPHE2020prsa}. In these two aspects, the here-considered gels differ from the common polar or nematic active gels treated as viscoelastic liquids, see Refs.~\cite{JKPJ2007pr,MJRL2013rmp,PrJJ2015np,JuGS2018rpp}. Instead, the present model is more closely related to active poroelastic models as described in Refs.~\cite{RAEB2013prl,RaEB2014po,YKDB2012rpp}. Note that Ref.~\cite{YKDB2012rpp} considers finite deformations, going beyond linear elasticity. In contrast to existing active gel models that employ phenomenological active stresses or reaction kinetics, in the present framework nonequilibrium driving arises from the open exchange with chemostats that is incorporated explicitly. Due to the chemical contribution to the elastic free energy, the chemical potentials of the reacting species generally depend on the mechanical state of the polymer network. Therefore, both diffusion and chemical reactions are strongly coupled to elastic effects directly, which is not the case in Refs.~\cite{RAEB2013prl,RaEB2014po,YKDB2012rpp}. We note that in the present case the chemomechanical contribution to the elastic stress is isotropic and, for the example considered in Section \ref{sec:gel_example}, linear in the chemical concentrations. Related isotropic couplings of an (active) elastic stress to chemical concentrations are considered,~e.g., for active solids or active poroelastic materials in Refs.~\cite{RAEB2013prl,RaEB2014po,YKDB2012rpp,YiMa2023prl,BaUM2015prl}.

\section{Conclusion}\label{sec:conclusion}
We have presented a nonequilibrium thermodynamics  framework for general open chemomechanical systems based on Onsager's variational principle (OVP). The considered systems are overdamped (i.e., inertia is negligible) and typically isothermal. For such systems, we have shown in Section \ref{sec:OVP} how OVP facilitates a deterministic thermodynamically consistent continuum modeling approach based on a free energy, a dissipation functional, and constraints that may encode nonequilibrium driving. Then, in Section \ref{sec:chemostats_general} we have shown that also in the chemostatted open setting the identification of the entropy production rate, of the chemostat work rates and of an appropriate thermodynamic potential is possible. Importantly, while on a technical level the present approach is considerably more general than existing thermodynamic frameworks for \enquote{less complicated} reactive systems, the central underlying physical principles are the same as for  open chemical reaction networks in well-mixed reactors or open (nonideal) reaction-diffusion systems as discussed in Refs.~\cite{RaEs2016prx, APFE2021jcp, AAFE2024jcp}. That is, the nonequilibrium driving due to chemostatting is directly linked to the topology of the chemical reaction network, specifically to its broken and unbroken chemical conservation laws,~e.g., allowing one to quantify the strength of nonequilibrium driving and identify thermodynamically meaningful Lyapunov functionals based purely on the particular chemostats and the structure of the reaction network. 

The framework presented here captures broad classes of (typically chemomechanical) systems and is limited mainly by the scope of OVP as outlined in Section \ref{sec:general_recipe}. In particular, for any system of interest one must be able to provide a free energy in terms of the macroscopic state variables (e.g., chemical concentrations, mechanical deformations, \ldots) and a dissipation potential as a functional of the thermodynamic fluxes. Nonequilibrium driving is then introduced via constraints on the thermodynamic fluxes. In this way, one may incorporate,~e.g., chemostatting or open boundary exchange. We remark that this manner of accounting for external work and nonequilibrium driving should be seen as an alternative to the direct incorporation of corresponding terms into the Rayleighian as discussed in Ref.~\cite{WaQX2021sm}. For chemostatting in particular, both approaches may be employed and yield identical results. The advantage of employing constraints as done here is that it automatically yields the \enquote{correct} work rate associated with enforcing the constraint. For the purpose of theoretical modeling, externally imposing rates or fluxes may be seen as more natural in many cases (e.g., imposing the angular liquid velocities at the cylinder walls in a Taylor-Couette flow or the velocity of a particle dragged through an external potential) while in other settings directly imposing an external work rate or nonequilibrium driving can be advantageous, cf.~Ref.~\cite{WaQX2021sm}. However, if one already imposes constraints in OVP that do not physically represent nonequilibrium driving (e.g., incompressibility) and is further interested in the dissipative properties of the resulting dynamics, then one must necessarily discuss the work rates associated with these constraints. It is then a natural step to also incorporate genuine nonequilibrium driving as additional constraints as we do here.

The present approach applies, for example, to chemostatted open systems featuring chemical reactions (or other interconversion processes) with local detailed balance and various mechanical effects like hydrodynamic advection, surface tension and capillarity, as well as mechanical deformation and elasticity. Further, chemical reactions need not occur only in bulk phases but may also proceed between several species adsorbed at free surfaces, or reflect the reactive mass transfer between fluid bulks and interfaces. Our approach may also apply to systems that are normally not classified as \enquote{chemomechanical},~e.g., the Ising models discussed in Section \ref{sec:ising}. In Section \ref{sec:applications}, we have illustrated our framework with various more involved examples, including liquid films covered by chemostatted reactive insoluble surfactants, Marangoni-driven microswimmers and chemically fueled poroelastic gels. Based on our framework, for each example we have provided a derivation of the dynamic equations, shown how the general thermodynamic results apply, and provided select numerical simulations illustrating the dynamics in thermodynamically distinct settings (passive and active). For individual discussions of the models and their relation to existing models in the literature, we refer to Sections \ref{sec:film_discussion}, \ref{sec:swimmer_discussion} and \ref{sec:gel_discussion}. Because in this work, we are mainly concerned with formulating the general approach and showing its scope, for these examples we have refrained from making full use of the thermodynamic results from Section \ref{sec:chemostats_general}. For instance, also in the active cases one may compute the time derivative of the semi-grand free energy $\ddt F_\mrm s$ as well as the entropy production rate $\dot \Sigma$ as discussed in Section \ref{sec:chemostats_general}. The expression $\ddt F + T\dot \Sigma$ is then equal to the total chemostat work rate [cf.~Eq.~(\ref{eq:second_law_general_chemostatting})] which can therefore be determined even without detailed knowledge of the chemostat currents. Vice versa, from the work rates and $\ddt F_s$ one may infer the entropy production rate instead. This may shed further light on the energetics of the various rich nonequilibrium dynamics and spatiotemporal patterns discussed in Section \ref{sec:applications} (e.g, chemo-hydrodynamic waves, swimmer self-propulsion, contractile Turing patterns and extensile wave dynamics). We point out that full knowledge of all occurring dissipative processes and the external (chemostatted) species is normally required to apply the present approach. Without such knowledge,~e.g., the chemostat work rates and the entropy production rate cannot be correctly identified. For example, by comparing the reduced effective models for the chemostatted liquid films in Section \ref{sec:stokes_reactive_surfs} and the Marangoni swimmers in Section \ref{sec:swimmers}, we see that in both cases the effects of chemostatting in the final governing equations are essentially identical although in the former case the external (chemostatted) species are only present on the free surface while in the latter they are dissolved in the bulk liquids. More generally, the same effective model may be derived from full descriptions of distinct chemostatted systems, corresponding to different expressions for the physically correct semi-grand free energy, the entropy production rate and the chemostat work rates. 

Going beyond the examples presented in this work, the same approach could be applied to derive thermodynamically consistent descriptions for various chemomechanical active systems that are driven by an underlying chemostatted chemical reaction network,~e.g., polar or nematic gels \cite{MJRL2013rmp,JuGS2018rpp} and liquid crystals \cite{KhAl2015pre, KhAl2017njp,LiQi2025pf}, dynamic lipid membranes \cite{JoBa2005pb,JoBa2005prl,SaSM2017pre,ToMA2019jfm}, liquid-liquid phase separation in elastic networks \cite{SSFI2018prx,YQZN2026jpcb,PaQZ2026sm}, and macroscopic (sharp interface) descriptions of chemically fueled wetting \cite{Thie2026epje, VoTh2025prf, VoTh2026arxiv, Pesc2018pf}. We expect that in many such cases, also novel cross-couplings may follow from a chemomechanical coupling at the free energy level (e.g., reactive fluxes may directly depend on local polar or nematic order). For such chemomechanical systems, in analogy to results obtained for open chemical reaction networks without explicit mechanical effects \cite{Hill1989,HoJa1972arma,Feinberg2019,WaRE2022jcp,BiEs2025nc},  it will also be interesting to see if and how further insight with respect to energetic efficiency and constraints on the possible dynamics can be obtained.

\section*{Acknowledgments}
We thank Kristian Blom, Dirk Peschka and Jacco Snoeijer for insightful and stimulating discussions. UT thanks the Kavli Institute
for Theoretical Physics (KITP), Santa Barbara (Grant No.~NSF PHY-2309135) for support and
hospitality during the program \enquote{Active Solids} where stimulating discussions on subjects related to this work took place.

\section*{Author Contributions}
Conceptualization: FV, UT; methodology: FV, UT; formal analysis: FV; software:
FV; investigation: FV; visualization: FV; interpretation: FV, UT; writing—original draft: FV; writing—review and editing: FV, UT; supervision: UT; funding acquisition: UT; project administration:
UT.

\section*{Declaration on Use of Generative AI}
We acknowledge the use of generative AI (OpenAI GPT-6 Luna/Astra, Anthropic Claude Sonnet/Opus 5.5) for general literature research, programming aid for the python codes used to visualize numerical data, and verification of select calculations and theoretical reasoning. We have verified all code produced by AI. All theoretical reasoning and calculations in this work were carried out and independently verified by the authors. We have written all text and take full responsibility for the scientific contents of this work as well as the accurate citation of related existing work by others. 

\section*{Data Availability}
The data and Python codes associated with this study will be made openly available at \cite{VoTh2026OVPzn}.

\appendix
\section{Applications of constraint condition~(\ref{eq:linear_constraint})}\label{app:constraint_examples}
In the main text, we have derived the condition [Eq.~(\ref{eq:linear_constraint}) in the main text]
\begin{equation}
\sum_\rho \langle \delta G/\delta J_\rho, J_\rho\rangle_\rho = f(G), \label{eq:app:linear_constraint}
\end{equation}
under which constraints that are imposed in OVP perform no work,~i.e., they do not directly affect free energy dissipation. Here, $f$ is an arbitrary function with $f(0)=0$. Various commonly employed constraints fall into this class, as we show in the following. 

Before we go through the examples, we note that Eq.~(\ref{eq:app:linear_constraint}) requires the calculation of the variational (Fréchet) derivatives $\funcd{G}{J_\rho}$ of $G$ with respect to the fluxes $J_\rho$ and then the subsequent evaluation of the  pairings $\langle \funcd{G}{J_\rho},J_\rho\rangle_\rho$. The quantities $\funcd{G}{J_\rho}$ are generally linear maps and $\langle \funcd{G}{J_\rho},J_\rho\rangle_\rho$ simply denotes the action of the map $\funcd{G}{J_\rho}$ on $J_\rho$, cf.~Section \ref{sec:general_recipe}. In practice, it is useful to first compute the  variation $\delta G$ with respect to the fluxes $\delta J_\rho$. The variation fulfills the general relation $\delta G = \sum_\rho\langle \funcd{G}{J_\rho}, \delta J_\rho \rangle_\rho$. From this, one obtains by replacing $\delta J_\rho \rightarrow  J_\rho$ the appropriate contributions to Eq.~(\ref{eq:app:linear_constraint}). We do this explicitly in the first example and skip these steps in the remaining ones.

\textit{Example 1: Incompressibility.} For standard incompressible liquid flows, one assumes a divergence-free velocity $\vec{v}\xt$,
\begin{equation}
\nab \cdot \vec{v}=0,
\end{equation}
corresponding to the constraint
\begin{equation}
G = \int_\Omega p \nab \cdot \vec{v}\:\diff V, \label{eq:incompressibility_constraint}
\end{equation}
where the Lagrange multiplier $p$ is the liquid pressure. From Eq.~(\ref{eq:incompressibility_constraint}), we find
\begin{equation}
\delta G = \langle \funcd{G}{\vec{v}}, \delta \vec{v}\rangle = \int_\Omega p \nab \cdot \delta\vec{v}\:\diff V.\label{eq:variation_G_incompressiblity}
\end{equation}
Eq.~(\ref{eq:variation_G_incompressiblity}) corresponds to the evaluation of the linear operator $\funcd{G}{\vec{v}}$ at $\delta\vec{v}$. Replacing $\delta \vec{v}\rightarrow \vec{v}$ in Eq.~(\ref{eq:variation_G_incompressiblity}), we obtain
\begin{equation}
\langle \funcd{G}{\vec{v}}, \vec{v}\rangle = \int_\Omega p \nab \cdot \vec{v}\:\diff V = G,
\end{equation}
that is, the constraint (\ref{eq:incompressibility_constraint}) satisfies Eq.~(\ref{eq:app:linear_constraint}) with $f(G)=G$. In the present case, we can also identify a corresponding functional derivative of $G$,~i.e., a spatio-temporal field that is associated with $\funcd{G}{\vec{v}}$. To this end, we employ partial integration in Eq.~(\ref{eq:variation_G_incompressiblity}) and obtain
\begin{equation}
\delta G = -\int_\Omega \delta\vec{v}\cdot\nab p \:\diff V+\int_{\partial\Omega}p\vec{n}\cdot\delta\vec{v}\:\diff S,
\end{equation}
with the outer boundary normal $\vec{n}$. We can then identify the contributions -$\nab p$ in $\Omega$ and $p\vec{n}$ on $\partial\Omega$ as components of the functional derivative. 

\textit{Example 2: No-flux boundary conditions.} Even simpler than the previous example are boundary conditions that constrain some of the thermodynamic fluxes to vanish at the system boundary. For instance, the no-flux boundary condition
\begin{equation}
\vec{n}\cdot\vec{j}=0\hspace{0.25cm}\text{at}\hspace{0.25cm}\partial\Omega,
\end{equation}
with the boundary normal vector $\vec{n}$ translates to the constraint
\begin{equation}
G = \int_{\partial\Omega} \lambda\vec{n}\cdot\vec{j}\:\diff S,
\end{equation}
with the Lagrange multiplier $\lambda$. This directly yields
\begin{equation}
\langle \funcd{G}{\vec{j}}, \vec{j}\rangle = \int_{\partial\Omega} \lambda\vec{n}\cdot\vec{j}\:\diff S = G,
\end{equation}
such that Eq.~(\ref{eq:app:linear_constraint}) is fulfilled with $f(G)=G$. This straightforwardly extends also to constraints of the form $G = \int_{\partial\Omega} \vec{\lambda}\cdot\vec{j}\:\diff S$ with the vector-valued Lagrange multiplier $\vec{\lambda}$. When the flux $\vec{j}$ represents a liquid velocity, this corresponds to no-slip and no-penetration boundary conditions at a wall.

\textit{Example 3: Orientation-rotation constraints for polymer solutions.} Common coarse-grained description of polymer solutions incorporate the polymer orientation $\vec{u}$ as a unit-vector field \citep{Doi2011jpcm},~i.e., one has
\begin{equation}
\vec{u}\cdot\vec{u} = 1,
\end{equation}
which yields by differentiation with respect to time
\begin{equation}
 \vec{u}\cdot\partial_t \vec{u}=0. \label{eq:unit_vector_constraint}
\end{equation}
Eq.~(\ref{eq:unit_vector_constraint}) can be incorporated as a constraint in OVP,
\begin{equation}
G = \int_\Omega \lambda\vec{u}\cdot\partial_t \vec{u} \:\diff V,
\end{equation}
with the Lagrange multiplier $\lambda$. Interpreting $\partial_t \vec{u}$ as a flux, we obtain again
\begin{equation}
\langle \funcd{G}{(\partial_t\vec{u})}, \partial_t\vec{u}\rangle = G,
\end{equation}
corresponding to $f(G)=G$ in Eq.~(\ref{eq:app:linear_constraint}).

\section{Applications of Eq.~(\ref{eq:generic_uni_const_chemostatting_passive_condition}) and determination of reference potentials}\label{app:reaction_network_example}
We illustrate the application of the relation [Eq.~(\ref{eq:generic_uni_const_chemostatting_passive_condition})  in the main text] 
\begin{equation}
\mu_y^\mathrm{c}=\sum_{\kappa_\mathrm{b}} \mu_{\kappa_\mathrm{b}}^\mathrm{ref}\ell_{\kappa_\mathrm{b} y} \label{eq:app:generic_uni_const_chemostatting_passive_condition}
\end{equation}
for the chemostatted chemical potentials, and further show how to determine the reference potentials according to 
\begin{equation}
\mu^\mathrm{ref}_{\kappa_\mathrm{b}}= \sum_{y_\mathrm{p}} \mu_{y_\mathrm{p}}^\mathrm{c}\hat{\ell}_{y_\mathrm{p} \kappa_\mathrm{b}},\label{eq:app:mu_ref_potential_species}
\end{equation}
see Eq.~(\ref{eq:mu_ref_potential_species}) in the main text.

\textit{Example 1.} We consider a system comprising four chemical species with the reaction network (cf. Sections \ref{sec:film_w_autocat_surfs} and \ref{sec:gel_example})
\begin{equation}
\begin{aligned}
2C_1+C_2 &\stackrel{\alpha=1}{\leftrightharpoons} 3C_1, \\
C_1 &\stackrel{\alpha=2}{\leftrightharpoons} C_3, \\
C_2 &\stackrel{\alpha=3}{\leftrightharpoons} C_4,
\end{aligned}\label{eq:reaction_network_app}
\end{equation}
where species $C_1, C_2$ are internal species and $C_3, C_4$ are external chemostatted species. We assume corresponding uniform constant chemical potentials $\mu_3^\mathrm{c}, \mu_4^\mathrm{c}$. The stoichiometric matrix of (\ref{eq:reaction_network_app}) is given by
\begin{equation}
\tensg{\nu}=(\nu^+_{i\alpha}-\nu^-_{i\alpha}) =\begin{array}{ccc}
&
\begin{array}{c@{\hspace{0.5cm}}c@{\hspace{0.5cm}}c}
\color{gray!90}{1} & \color{gray!90}{2} & \color{gray!90}{3}
\end{array}
\\[2mm]
\begin{array}{c}
\color{gray!90}{C_1}\\
\color{gray!90}{C_2}\\
\color{gray!90}{C_3}\\
\color{gray!90}{C_4}
\end{array}
&
\left(
\begin{array}{ccc}
-1 & 1 & 0\\
1 & 0 & 1\\
0 & -1 & 0\\
0 & 0 & -1
\end{array}
\right)
\end{array},\label{eq:nu_matrix_example}
\end{equation}
where columns and rows correspond to the reaction and species indices, respectively. We do not specify any other properties of the system other than the ones given above. In particular, we do not give the exact balance equations of the chemical species. They could be of reaction-diffusion type (Section \ref{sec:chemostats_RD}), capture the advection-diffusion-reaction dynamics of surfactants (Section \ref{sec:stokes_reactive_surfs}) or of species dissolved in a gel (Section \ref{sec:gel}), or take any other shape. However, we assume that the reaction network (\ref{eq:reaction_network_app}) captures all interconversion processes between species and we work within the general assumptions stated in Section \ref{sec:chemostats_general}. In particular, the system is closed without chemostatting.

The stoichiometric matrix (\ref{eq:nu_matrix_example}) only has one linearly independent left zero-eigenvector given by
\begin{equation}
\vecg{\ell}_1 = (\ell_{1i}) = (1,1,1,1). \label{eq:ell_example}
\end{equation}
It represents conservation of the total mass,\footnote{Strictly speaking, Eq.~(\ref{eq:total_mass_example}) is the total particle number. It is however directly proportional to the total mass since (\ref{eq:reaction_network_app}) implies identical masses per particle for all species.}
\begin{equation}
L_1[\vecg{c}] = \sum_i\ell_{1i}N_i[c_i],\label{eq:total_mass_example}
\end{equation}
when the system is closed. Here, $\vecg{c}=(c_1, c_2, c_3, c_4)^\mathrm{T}$ are the chemical concentrations (particle number densities), $N_i[c_i]$ the respective particle numbers. When chemostatting the chemical potentials of species $C_3$ and $C_4$ with chemostatted values $\mu_3^\mathrm{c}$ and $\mu_4^\mathrm{c}$, the total mass (\ref{eq:total_mass_example}) is no longer conserved since $\ell_{13}$ and $\ell_{14}$ are nonzero [see the general discussion below Eq.~(\ref{eq:generic_L_dot_chemostats})]. It is therefore a broken conservation law. In the present case, there are no unbroken conservation laws. That is, in terms of the subspaces discussed in Sections \ref{sec:chemostats_RD} and \ref{sec:chemostats_general}, we simply have $\mathcal{L}=\mathcal{L}_\mathrm{b}$ since $\mathcal{L}_\mathrm{u}$ only contains the null element. Further, $\mathcal{L}_\mathrm{b}$ is one-dimensional. We therefore choose Eq.~(\ref{eq:total_mass_example}) as its only basis element. Eq.~(\ref{eq:app:generic_uni_const_chemostatting_passive_condition}) then simply becomes
\begin{equation}
\begin{aligned}
\mu_3^\mathrm{c} &= \mu_{1}^\mathrm{ref}\ell_{13}=\mu_1^\mathrm{ref}, \\
\mu_4^\mathrm{c} &= \mu_{1}^\mathrm{ref}\ell_{14}=\mu_1^\mathrm{ref},
\end{aligned}
\end{equation}
that is, for $\mu^\mathrm{c}_3 = \mu^\mathrm{c}_4$ the system relaxes to thermodynamic equilibrium as captured by the decrease of the semi-grand free energy $F_\mathrm{s}=F-\mu^\mathrm{ref}_1 L_1 =F-\mu^\mathrm{c}_3 L_1 = F-\mu^\mathrm{c}_4 L_1$. As explained in Sections \ref{sec:chemostats_general_muref} and \ref{sec:chemostats_general_second_law}, in the general (possibly nonrelaxational) case we should choose the reference potentials according to Eq.~(\ref{eq:app:mu_ref_potential_species}). To this end, we need to identify a set of potential species. Here, this is rather straightforward as we have
\begin{equation}
\tensg{\ell}=(\ell_{\kappa_\mathrm{b} y})= (\ell_{1 3}, \ell_{1 4}) = (1,1).\label{eq:ell_kappa_b_y_first_example}
\end{equation}
We may simply remove either the first or the second column (species $C_3$ or $C_4$) from (\ref{eq:ell_kappa_b_y_first_example}) to obtain a $1\times 1$ matrix given by $\tensg{\tilde{\ell}}=(\ell_{\kappa_\mathrm{b} y_\mathrm{p}})=(1)$ that is trivially square and invertible. This remaining column then corresponds to the only potential species. Eq.~(\ref{eq:app:mu_ref_potential_species}) then yields the reference potential
\begin{equation}
\mu_1^\mathrm{ref} = \mu^\mathrm{c}_{y_\mathrm{p}},
\end{equation}
where $\mu^\mathrm{c}_{y_\mathrm{p}}$ is either $\mu_3^\mathrm{c}$ or $\mu_4^\mathrm{c}$ depending on which column we choose to retain in (\ref{eq:ell_kappa_b_y_first_example}). 

\textit{Example 2.} We consider a reaction network of four species,
\begin{equation}
\begin{aligned}
C_1 &\stackrel{\alpha=1}{\leftrightharpoons} C_2, \\
C_3 &\stackrel{\alpha=2}{\leftrightharpoons} C_4, 
\end{aligned}\label{eq:reaction_network_app_2}
\end{equation}
with the stoichiometric matrix
\begin{equation}
\tensg{\nu}=(\nu^+_{i\alpha}-\nu^-_{i\alpha}) =\begin{array}{cc}
&
\begin{array}{c@{\hspace{0.5cm}}c}
\color{gray!90}{1} & \color{gray!90}{2}
\end{array}
\\[2mm]
\begin{array}{c}
\color{gray!90}{C_1}\\
\color{gray!90}{C_2}\\
\color{gray!90}{C_3}\\
\color{gray!90}{C_4}
\end{array}
&
\left(
\begin{array}{ccc}
1 & 0\\
-1 & 0 \\
0 & 1\\
0 & -1
\end{array}
\right)
\end{array}.\label{eq:nu_matrix_example_2}
\end{equation}
The stoichiometric matrix (\ref{eq:nu_matrix_example_2}) has two linearly independent left zero-eigenvectors,~e.g.,
\begin{equation}
\begin{aligned}
\vecg{\ell}_1 &= (1,1,0,0), \\
\vecg{\ell}_2 &= (0,0,1,1),
\end{aligned}\label{eq:ell_app_example_2}
\end{equation}
corresponding to conservation of the particle numbers
\begin{equation}
\begin{aligned}
L_1[\vecg{c}] &= N_1[c_1]+N_2[c_2], \\
L_2[\vecg{c}] &= N_3[c_3]+N_4[c_4].
\end{aligned}\label{eq:cons_laws_app_example_2}
\end{equation}
We assume uniform constant chemostatting of $C_2$ and $C_4$ with the respective chemostatted chemical potentials $\mu_2^\mathrm{c}$ and $\mu_4^\mathrm{c}$. Then $L_1[\vecg{c}]$ and $L_2[\vecg{c}]$ are both (independent) broken conservation laws since $\ell_{12}\neq 0$ but $\ell_{14}=0$, and $\ell_{24}\neq 0$ but $\ell_{22}= 0$. We choose them as basis elements for $\mathcal{L}_\mathrm{b}$ and Eq.~(\ref{eq:app:generic_uni_const_chemostatting_passive_condition}) becomes
\begin{equation}
\begin{aligned}
\mu_2^\mathrm{c} &= \mu_1^\mathrm{ref}, \\
\mu_4^\mathrm{c} &= \mu_2^\mathrm{ref}.
\end{aligned}\label{eq:passive_condition_example_2}
\end{equation}
Since $\mu_1^\mathrm{ref}$ and $\mu_2^\mathrm{ref}$ are independent coefficients, Eq.~(\ref{eq:passive_condition_example_2}) is always fulfilled,~i.e., the system always relaxes to thermodynamic equilibrium as captured by the decrease of the semi-grand free energy $F_\mathrm{s} = F-\sum_{\kappa_\mathrm{b}=1}^{2}\mu_{\kappa_\mathrm{b}}^\mathrm{ref}L_{\kappa_\mathrm{b}} = F-\mu_2^\mathrm{c}L_1-\mu_4^\mathrm{c} L_2$. We can arrive at the same conclusion also from the identification of the potential species. Because we have 
\begin{equation}
\tensg{\ell}=(\ell_{\kappa_\mathrm{b} y}) =\left(\begin{array}{cc}
\ell_{12} & \ell_{14} \\ 
\ell_{22} & \ell_{24}
\end{array} \right)=\left(\begin{array}{cc}
1 & 0 \\ 
0 & 1
\end{array} \right),
\end{equation}
we see that $\tensg{\ell}$ is already square and invertible  and both $C_2$ and $C_4$ are potential species. According to Eq.~(\ref{eq:app:mu_ref_potential_species}) the reference potentials are then simply given by Eq.~(\ref{eq:passive_condition_example_2}), as we have already seen. However, even without invoking Eq.~(\ref{eq:passive_condition_example_2}) we see that the system always relaxes to thermodynamic equilibrium because there are no force species, see Eq.~(\ref{eq:generic_Wdot_nc_uni_const_2}). This is indeed a general consequence of Eqs.~(\ref{eq:potential_species_linear_superposition})-(\ref{eq:generic_Wdot_nc_uni_const_2}): when there are as many external species as independent broken conservation laws, $n_\mathrm{e} = n_\mathrm{b}$, there are no force species and the system cannot be driven out of equilibrium by uniform constant chemostatting \cite{APFE2021jcp, AAFE2024jcp}.

\textit{Remark.} In the foregoing examples, it is rather straightforward to find a basis of $\mathcal{L}_\mrm{b}$,~i.e., a set of independent broken conservation laws. In particular, we have always first identified a basis of the full space of conservation laws $\mathcal L$, introduced chemostatting afterwards, and then directly identified a subset of this basis of $\mathcal L$ as a basis of $\mathcal L_\mrm{b}$. While in practice this procedure may work, caution is required in the general case. We can see this from considering again the chemical reaction network (\ref{eq:reaction_network_app_2}) from Example 2. If instead of Eqs.~(\ref{eq:cons_laws_app_example_2}) we choose the left-kernel basis
\begin{equation}
\begin{aligned}
\vecg{\ell}_1 &= (1,1,1,1), \\
\vecg{\ell}_2 &= (0,0,1,1),
\end{aligned}\label{eq:ell_app_example_2_alt}
\end{equation}
corresponding to conserved quantities
\begin{equation}
\begin{aligned}
L_1[\vecg{c}] &= \sum_i \ell_{1i}N_i[c_i], \\
L_2[\vecg{c}] &= N_3[c_3]+N_4[c_4],
\end{aligned}\label{eq:cons_laws_app_example_2_alt}
\end{equation}
we see that chemostatting only species $C_4$ already renders both $L_1[\vecg{c}]$ and $L_2[\vecg{c}]$ broken. However, this does not imply that $L_1[\vecg{c}]$ and $L_2[\vecg{c}]$ are \textit{independent} broken conservation laws which would yield $\dim \mathcal L_\mrm{b}=2$. This would in fact be impossible since we have $n_\mrm e \geq n_\mrm b=\dim\mathcal L_\mrm b$ as discussed in Section \ref{sec:chemostats_general_muref} with $n_\mrm e=1$ in the present case. That is, in general one may not simply pick a basis of $\mathcal L$ and \enquote{read off} a basis of $\mathcal L_\mrm b$ in the chemostatted case without further care. Instead, for a given basis of $\mathcal L$, to obtain a basis of $\mathcal L_\mrm b$ one should consider general linear combinations of its basis elements,
\begin{equation}
L[\vecg{c}] = \sum_\kappa d_\kappa L_\kappa[\vecg{c}],\label{app:linear_combination_L}
\end{equation}
for which the coefficients of all external species should vanish. This yields the condition
\begin{equation}
\sum_\kappa d_\kappa  \ell_{\kappa y}= 0,\label{app:left_kernel_ell_kappa_y}
\end{equation}
that is, the row vectors $\vecg d = (d_\kappa)$ are in the left-kernel of the matrix $\tensg{\ell}_* = (\ell_{\kappa y})$. We can then find a basis of the subspace of \textit{unbroken} conservation laws $\mathcal L_\mrm u$ as a set of linear combinations (\ref{app:linear_combination_L}) where the coefficient vectors $\vecg d$ form a basis of the left-kernel of $\tensg{\ell}_*$. This basis of $\mathcal L_\mrm u$ can then be extended by standard procedures to a basis of the full space $\mathcal L$ where the remaining basis elements form a basis of $\mathcal L_\mrm b$,~i.e., they are the independent broken conservation laws. Note that we did not need to do this in the previous examples since in Example 1 there is only one independent conservation law for the closed system which is obviously broken when chemostatting is introduced. Formally, this corresponds to $\dim\mathcal L_\mrm u =0$ and $\mathcal{L} = \mathcal L_\mrm b$. In Example 2, for our choice of the left-kernel basis (\ref{eq:ell_app_example_2}) there is no linear combination $\vecg{\ell}_1$ and $\vecg{\ell}_2$ that fulfills Eq.~(\ref{app:left_kernel_ell_kappa_y}). That is, we again have $\dim\mathcal L_\mrm u =0$ and consequently $\mathcal{L} = \mathcal L_\mrm b$ such that the conservation laws (\ref{eq:cons_laws_app_example_2}) also form a basis of $\mathcal L_\mrm b$. This reflects that the reaction network (\ref{eq:reaction_network_app_2}) actually decomposes into two independent subnetworks $C_1 \leftrightharpoons C_2$ and $C_3 \leftrightharpoons C_4$ with only one independent conservation law, respectively. Our choice of the left-kernel basis (\ref{eq:ell_app_example_2}) directly corresponds to the conservation laws of these subnetworks. As in Example 1, these conservation laws are obviously independently broken once one of the species in each subnetwork is chemostatted.

\section{Marangoni-driven microswimmers -- Detailed calculations}\label{app:swimmers_calculations}
In this Appendix, we provide the derivation of Eq.~(\ref{eq:swimmer_Fdot}) in Section \ref{sec:swimmers}. We further show that the general formulation of the second law of thermodynamics in Section \ref{sec:chemostats_general} applies.

For the derivation of Eq.~(\ref{eq:swimmer_Fdot}), we begin by differentiating Eq.~(\ref{eq:F_swimmer}) with respect to time. Employing the appropriate Reynolds transport theorems for the bulk domains and the interface, we obtain 
\begin{align}
\ddt{F} =& \int_{\Omega_1} f_1'\partial_tc_1\:\diff V+\int_{\Omega_2} f_2'\partial_tc_2\diff V+\int_{\partial\Omega} f_\Gamma'\partial_t\Gamma\:\diff S \nonumber\\
&+\int_{\Omega_1} \div(f_1\vec{v}_1)\:\diff V+\int_{\Omega_2} \div(f_2\vec{v}_2)\:\diff V\label{eq:swimmer_Fdot_1}\\
&+\int_{\partial\Omega} \nab_\mathrm{s}\cdot(f_\Gamma\vec{v}_1)\:\diff V,\nonumber
\end{align}
where the final three terms result from the motion of the domains. We have used that the bulk domains $\Omega_1$ and $\Omega_2$ move with the respective liquid velocities $\vec{v}_1$ and $\vec{v}_2$, and that the interface velocity is $\vec{v}_1$ (which is also equal to $\vec{v}_2$ at the interface). Using the balance equations  (\ref{eq:swimmer_balance_eqs}) for $c_1$ and $c_2$, Eq.~(\ref{eq:swimmer_Fdot_1}) becomes
\begin{align}
\ddt{F} =& -\int_{\Omega_1} f_1'\div\vec{j}_1\:\diff V-\int_{\Omega_2} f_2'\div\vec{j}_2\diff V \nonumber\\
&+ \int_{\Omega_1} (f_1-c_1f'_1)\div\vec{v}_1\diff V+ \int_{\Omega_2} (f_2-c_2f'_2)\div\vec{v}_2\diff V\nonumber\\
&+\int_{\partial\Omega} f_\Gamma'\partial_t\Gamma\:\diff S+\int_{\partial\Omega} \nab_\mathrm{s}\cdot(f_\Gamma\vec{v}_1)\:\diff V.\label{eq:swimmer_Fdot_2}
\end{align}
We next use partial integration and the boundary conditions (\ref{eq:swimmer_imposed_BCs}) on $\vec{j}_1, \vec{j}_2$ to re-express the first four terms in Eq.~(\ref{eq:swimmer_Fdot_2}). The final two terms can be simplified analogously to the calculation in Section \ref{sec:stokes_reactive_surfs}. Taken together, we obtain 
\begin{align}
\ddt{F} =& \int_{\Omega_1} \nab\mu_1\cdot\vec{j}_1\:\diff V+\int_{\Omega_2} \nab\mu_2\cdot\vec{j}_2\:\diff V\nonumber\\
&+\int_{\Omega_1} \vec{v}_1\cdot\nab p_\mathrm{osm,1}\:\diff V+\int_{\Omega_1} \vec{v}_2\cdot\nab p_\mathrm{osm,2}\:\diff V\nonumber\\
&-\int_{\partial\Omega}\left[p_\mathrm{osm,1}\vec{v}_1-p_\mathrm{osm,2}\vec{v}_2\right]\cdot\vec{n}\:\diff S\label{eq:swimmer_Fdot_3}\\
&+\int_{\partial\Omega}\left[-\vec{v}_1\cdot(2\sigma\kappa\vec{n}+\nab_\mathrm{s}\sigma)+\vec{j}_\Gamma\cdot\nab_\mathrm{s} \mu_\Gamma\right]\diff S\nonumber\\
&-\int_{\partial\Omega}\left[(\mu_1-\mu_\Gamma)\omega_1+(\mu_2-\mu_\Gamma)\omega_2\right]\diff S\nonumber
\end{align}
where we have identified the chemical potentials $\mu_i=f_i'$  ($i=1,2,\Gamma$), the osmotic pressures $p_\mathrm{osm,i}=c_if'_i-f_i$ ($i=1,2$) and the surface tension $\sigma = f_\Gamma-\Gamma f_\Gamma'$. Eq.~(\ref{eq:swimmer_Fdot_3}) corresponds to Eq.~(\ref{eq:swimmer_Fdot}) in the main text.

We now transition to the open setting with chemostatting. Using the balance equations (\ref{eq:swimmer_chemostatting_bulk}) and the boundary conditions (\ref{eq:swimmer_chemostatting_interface}), we obtain for the time derivative of the free energy,
\begin{align}
\ddt{F} =& \:\text{Terms in Eq.~(\ref{eq:swimmer_Fdot_3})}\: +\underbrace{\int_{\Omega_1}\mu_1 I_1^\mathrm{bulk}\diff V+\int_{\partial\Omega}\mu_1 I_1^\mathrm{surf}\diff S}_{=\langle\vecg{\mu}_2, \vecg{I}_1 \rangle_1}\nonumber\\
&+\underbrace{\int_{\Omega_2}\mu_2I_2^\mathrm{bulk}\diff V+\int_{\partial\Omega}\mu_2I_2^\mathrm{surf}\diff S}_{=\langle\vecg{\mu}_2, \vecg{I}_2 \rangle_2},\label{eq:Fdot_swimmer_chemostats}
\end{align}
where the last four terms are the only additional ones compared to Eq.~(\ref{eq:swimmer_Fdot_3}). They correspond to the chemostatting contribution in Eq.~(\ref{eq:generic_Fdot_chemostats}). Here, the bilinear forms $\langle \cdot, \cdot\rangle_y$ are defined as the sum of a volume and a surface integral with $\langle \vecg{u}, \vecg{v}\rangle_y = \int_{\Omega_y}u^\mathrm{bulk}v^\mathrm{bulk}\diff V+\int_{\partial\Omega}u^\mathrm{surf}v^\mathrm{surf}\diff S$ where $\vecg{u}=(u^\mathrm{bulk},u^\mathrm{surf})$ and $\vecg{v}=(v^\mathrm{bulk},v^\mathrm{surf})$ have both a bulk and a surface contribution. We have for the chemical potentials $\vecg{\mu}_y=(\mu_y, \mu_y\big\vert_{\partial\Omega})$ and for the chemostat currents $\vecg{I}_y=(I_y^\mathrm{bulk}, I_y^\mathrm{surf})$. The Rayleighian is now 
\begin{equation}
R = \ddt{F}+\Phi-\sum_{l=1}^3 \hat{G}_l - \sum_{y=1}^2G_y, \label{eq:Rayleighian_microswimmer_chemostats} 
\end{equation}
where $\ddt{F}, \Phi$ and $\hat{G}_l$ are given by Eqs.~(\ref{eq:Fdot_swimmer_chemostats}), (\ref{eq:swimmer_phi_sum})-(\ref{eq:swimmer_phis}) and (\ref{eq:swimmer_constraints}), respectively. For the chemostat constraints we employ
\begin{equation}
\begin{aligned}
G_y =& \int_{\Omega_y}\mu_y^{c, \mathrm{bulk}}\xt[I_y^\mathrm{bulk}-I_y^\mathrm{c,bulk}\xt]\:\diff V\\
&+\int_{\Omega_y}\mu_y^{c, \mathrm{surf}}\xt[I_y^\mathrm{surf}-I_y^\mathrm{c,surf}\xt]\:\diff S,
\end{aligned}
\end{equation}
where $\mu_y^{c, \mathrm{bulk}}\xt$ and $\mu_y^{c, \mathrm{surf}}\xt$ are independent Lagrange multipliers defined in the bulk and at the interface, respectively. Correspondingly, $I_y^\mathrm{c,bulk}\xt$ and $I_y^\mathrm{c,surf}\xt$ are the imposed chemostat currents. Note that $G_y$ have the form (\ref{eq:generic_chemostat_constraints}). Minimizing the Rayleighian (\ref{eq:Rayleighian_microswimmer_chemostats}) with respect to all fluxes and Lagrange multipliers then yields the same minimum conditions as in Eq.~(\ref{eq:swimmer_minimum_R}) and additionally
\begin{equation}
\begin{aligned}
I_y^\mathrm{bulk} &= I_y^\mathrm{c,bulk}\xt, \hspace{0.25cm} \mu_y = \mu_y^{c,\mathrm{bulk}}\xt,\hspace{0.25cm}\text{in $\Omega_y(t)$,}\\
I_y^\mathrm{surf} &= I_y^\mathrm{c,surf}\xt, \hspace{0.25cm} \mu_y = \mu_y^{c,\mathrm{surf}}\xt,\hspace{0.25cm}\text{on $\partial\Omega(t)$,}
\end{aligned}
\end{equation}
for $y=1,2$. That is, the chemostat currents are equal to their imposed values and the corresponding Lagrange multipliers take on the values of the chemical potentials of the external species. For uniform constant chemostatting, the resulting model equations reduce to Eqs.~(\ref{eq:swimmer_reduced_model}) as explained in the main text. 

Next, we apply the general results from Section \ref{sec:chemostats_general}. We have already verified that Eqs.~(\ref{eq:generic_Fdot_chemostats})-(\ref{eq:chemical_conservation_law_general}) hold. For the chemical conservation laws of the system, we consider the stoichiometric matrix of the reactions (\ref{eq:swimmer_transfer_reactions}),
\begin{equation}
\tensg{\nu} = (\nu_{i\alpha}^+-\nu_{i\alpha}^-) =\begin{array}{cc}
&
\begin{array}{c@{\hspace{0.5cm}}c}
\color{gray!90}{1} & \color{gray!90}{2}
\end{array}
\\[2mm]
\begin{array}{c}
\color{gray!90}{C_1}\\
\color{gray!90}{C_2}\\
\color{gray!90}{\Gamma}
\end{array}
&
\left(
\begin{array}{ccc}
1 & 0\\
0 & 1 \\
-1 & -1 
\end{array}
\right)
\end{array}, \label{eq:swimmers_nu_matrix}
\end{equation}
which only has one linearly independent left zero-eigenvector,
\begin{equation}
\vecg{\ell}_1 =(\ell_{11}, \ell_{12}, \ell_{1\Gamma}) =(1,1,1).
\end{equation}
For the closed system with $I_y^\mathrm{bulk}=I_y^\mathrm{surf}=0$, it corresponds to conservation of the total mass
\begin{equation}
\begin{aligned}
L_1[c_1, c_2, \Gamma] &= \ell_{11}N_1[c_1]+\ell_{12}N_2[c_2]+\ell_{1\Gamma}N_\Gamma[\Gamma]\\
&= \int_{\Omega_1}c_1\:\diff V+\int_{\Omega_2}c_2\:\diff V+\int_{\partial\Omega}\Gamma\:\diff S,
\end{aligned}\label{eq:swimmer_total_mass}
\end{equation}
with the particle numbers $N_y[c_y] = \int_{\Omega_y}c_y\:\diff V$ for $y=1,2$ and $N_\Gamma[\Gamma] = \int_{\partial\Omega}\Gamma\:\diff S$.
By using the balance equations (\ref{eq:swimmer_chemostatting_bulk}), the mass transfer boundary conditions in (\ref{eq:swimmer_chemostatting_interface}) and the appropriate Reynolds transport theorems for the bulk domains and the interface, it can be directly verified that we have $\ddt{L}_1[c_1, c_2, \Gamma] =0$ for vanishing chemostat currents. Further, Eq.~(\ref{eq:swimmer_total_mass}) is the only independent chemical conservation law. With chemostatting, we instead find
\begin{equation}
\begin{aligned}
\ddt{L}_1 =& \int_{\Omega_1}\ell_{11}I^\mathrm{bulk}_1\:\diff V + \int_{\partial\Omega}\ell_{11}I^\mathrm{surf}_1\:\diff S\\
&+ \int_{\Omega_2}\ell_{12}I^\mathrm{bulk}_2\:\diff V+\int_{\partial\Omega}\ell_{12}I^\mathrm{surf}_2\:\diff S\\
=&\int_{\Omega_1}I^\mathrm{bulk}_1\:\diff V + \int_{\Omega_2}I^\mathrm{bulk}_2\:\diff V \\
&+ \int_{\partial\Omega}(I^\mathrm{surf}_1+I^\mathrm{surf}_2)\:\diff S,
\end{aligned}\label{eq:swimmer_M1_dot}
\end{equation}
and $L_1[c_1, c_2, \Gamma]$ is therefore the only independent broken conservation law. There are no unbroken chemical conservation laws. For the vector spaces discussed in Sections \ref{sec:chemostats_RD} and \ref{sec:chemostats_general} we therefore have $\mathcal{L} =\mathcal{L}_\mathrm{b}$ and we choose $L_1[c_1, c_2, \Gamma]$ as the only basis element of $\mathcal
{L}_\mathrm{b}$. Because Eq.~(\ref{eq:swimmer_M1_dot}) has the form (\ref{eq:generic_L_dot_chemostats}) our results from Section \ref{sec:chemostats_general} apply. In particular, note that we have
\begin{equation}
\tensg{\ell}=(\ell_{\kappa_\mathrm{b} y}) = (\ell_{1 1}, \ell_{1 2}) = (1,1).\label{eq:ell_kappa_b_y_swimmer}
\end{equation}
and we can choose either $C_1$ or $C_2$ as potential species such that $\tensg{\tilde{\ell}}=(\ell_{\kappa_\mathrm{b} y_\mathrm{p}})_{\kappa_\mathrm{b},y_\mathrm{p}}$ becomes square and invertible (see Section \ref{sec:chemostats_general_muref} for the general discussion, also see Appendix \ref{app:reaction_network_example} for related examples). There is only one reference potential and Eq.~(\ref{eq:mu_ref_potential_species}) becomes
\begin{equation}
\mu_1^\mathrm{ref} = \mu^\mathrm{c}_1, \label{eq:mu_ref_swimmer}
\end{equation}
for uniform constant chemostatting and where $\mu^\mathrm{c}_1 = \mu_1^{c,\mathrm{bulk}} = \mu_1^{c,\mathrm{surf}}$ is the chemostatted value of $\mu_1$. In Eq.~(\ref{eq:mu_ref_swimmer}) we have chosen $C_1$ as potential species. Then, $C_2$ is the only force species and from Eq.~(\ref{eq:generic_Wdot_nc_uni_const_2}) we see that the system relaxes to thermodynamic equilibrium when $\mu_2^\mathrm{c} = \mu_1^\mathrm{c}$. The corresponding semi-grand free energy is [see Eq.~(\ref{eq:generic_Fs_w_y_p})]
\begin{equation}
F_\mathrm{s} = F - \mu_1^\mathrm{c}L_1, \label{eq:F_s_swimmer}
\end{equation}
where $F$ is given by Eq.~(\ref{eq:F_swimmer}). Because we impose incompressibility of both liquids and the concentrations $c_1$ and $c_2$ are constant and uniform (see Section \ref{eq:chemostats_swimmers}), Eq.~(\ref{eq:F_s_swimmer}) can be further simplified in the final model,
\begin{align}
F_\mathrm{s} =& \int_{\Omega_1} f_1(c_1)\:\diff V+\int_{\Omega_2} f_2\:(c_2)\diff V+\int_{\partial\Omega} f_\Gamma(\Gamma)\:\diff S \nonumber\\
& -\mu_1^\mathrm{c}\left(\int_{\Omega_1}c_1\:\diff V+\int_{\Omega_2}c_2\:\diff V+\int_{\partial\Omega}\Gamma\:\diff S\right)\label{eq:F_s_swimmer_simple}\\
=& \int_{\partial\Omega} [f_\Gamma(\Gamma)-\mu_1^\mathrm{c}\Gamma]\:\diff S + \mathrm{const.},\nonumber
\end{align}
where we have used Eqs.~(\ref{eq:F_s_swimmer}), (\ref{eq:F_swimmer}) and (\ref{eq:swimmer_total_mass}) in the first line. In the second line, we have used that for any constant $k$ one has $\frac{\diff}{\diff t}\int_{\Omega_i} k \:\diff V =\int_{\Omega_i} k\nab\cdot \vec{v}_i \:\diff V =0$ with $i=1,2$ due to the Reynolds transport theorem and incompressibility $\nab\cdot \vec{v}_i=0$. Both $F_\mrm{s}$ and $F$ are shown in Fig.~\ref{fig:swimmer_passive}.

\vspace{1em}
\section{Chemically fueled poroelastic gel - Detailed calculations}\label{app:Rayleigian_gel}
\vspace{-0.45em}
Here, we explicitly calculate the expression for $\ddt{F}$ used in the minimization of Eq.~(\ref{eq:Rayleighian_gel}) in Section \ref{sec:gel_general} of the main text. We also show that the formulation of the second law of thermodynamics for chemostatted open systems in Section \ref{sec:chemostats_general} applies.

 We first compute the variations of Eqs.~(\ref{eq:F_el_chem}) separately. For the elastic contribution we have
\begin{widetext}
\begin{equation}
\begin{aligned}
\delta F_\mrm{el} &= \int_\Omega \left[K(\nab\cdot\vec{u}+g_\mathrm{cm})\nab\cdot\delta\vec{u}+\frac{1}{2G}\underline{S}:\delta
\underline{S}+\sum_i K(\nab\cdot\vec{u}+g_\mathrm{cm})\frac{\partial g_\mathrm{cm}}{\partial c_i}\delta c_i\right]\diff V\\
&= \int_\Omega \left[K(\nab\cdot\vec{u}+g_\mathrm{cm})\underline{\mathds{1}}+\underline{S}\right]:\nab(\delta\vec{u})+\left[\sum_i K(\nab\cdot\vec{u}+g_\mathrm{cm})\frac{\partial g_\mathrm{cm}}{\partial c_i}\delta c_i\right]\:\diff V\\
&=\int_\Omega \left[-(\nab\cdot \underline{\sigma})\cdot\delta\vec{u}+\sum_i K(\nab\cdot\vec{u}+g_\mathrm{cm})\frac{\partial g_\mathrm{cm}}{\partial c_i}\delta c_i\right]\:\diff V 
\end{aligned}\label{eq:deltaF_el}
\end{equation}
\end{widetext}
where we have used the symmetry of $\underline{S}$ and the property ${\underline{S}:\underline{\mathds{1}}=\tr \underline{S}= 0}$ in the second line, and partial integration in the third line. There, we have also introduced the elastic stress tensor $\underline{\sigma} = K(\nab\cdot\vec{u}+g_\mathrm{cm})\underline{\mathds{1}}+\underline{S}$. Note that the boundary term from partial integration vanishes due to the Dirichlet boundary conditions on $\vec{u}$. The variation of the chemical part is simply
\begin{equation}
\delta F_\mathrm{chem} = \int_\Omega \sum_i \frac{\partial f_\mathrm{chem}}{\partial c_i}\delta c_i\:\diff V. \label{deltaF_chem}
\end{equation}
We then obtain
\begin{equation}
\begin{aligned}
\ddt{F} =& \int_\Omega \biggl\lbrace-(\nab\cdot \underline{\sigma})\cdot\partial_t \vec{u}+\sum_i \mu_i\partial_t c_i\biggl\rbrace\:\diff V,\\
=&\int_\Omega \biggl\lbrace-(\nab\cdot \underline{\sigma})\cdot\partial_t \vec{u}\\
&+\sum_i \left[(c_i\nab\mu_i)\cdot\vec{w}+(\nab\mu_i)\cdot \vec{j}_i\right]\\
&-\sum_\alpha (A^+_\alpha-A^-_\alpha)\omega_\alpha +\sum_y \mu_yI_y\biggl\rbrace\:\diff V,
\end{aligned}\label{eq:Fdot_gel}
\end{equation}
where we have introduced the chemical potentials
\begin{equation}
\mu_i = K(\nab\cdot\vec{u}+g_\mathrm{cm})\frac{\partial g_\mathrm{cm}}{\partial c_i} + \frac{\partial f_\mathrm{chem}}{\partial c_i}
\end{equation}
in the first line and the partial affinities
\begin{equation}
A^\pm_\alpha = \sum_i \nu^\pm_{i\alpha}\mu_i
\end{equation}
in the second line. We have used the balance equations (\ref{eq:balance_eqs_c_gel}) and partial integration in the second line. The boundary terms from partial integration vanish due to the boundary conditions (\ref{eq:gel_neumann_BC}),~(\ref{eq:gel_dirichlet_BC}).

We note that Eq.~(\ref{eq:Fdot_gel}) has the form (\ref{eq:generic_Fdot_chemostats}) where the bilinear forms $\langle \cdot, \cdot\rangle_y$ are simply volume integrals over the product of two fields. Further, the Rayleighian and the constraints introduced in Section \ref{sec:gel_general} fulfill the requirements discussed in Section \ref{sec:chemostats_general}. To verify that the results from Section \ref{sec:chemostats_general} apply, we consider the chemical conservation laws of the gel system.  For the closed system with $I_y=0$, using the balance equations (\ref{eq:balance_eqs_c_gel}) and the boundary conditions (\ref{eq:gel_neumann_BC}),~(\ref{eq:gel_dirichlet_BC}), we find that they are simply given as
\begin{equation}
L[\vecg{c}] = \sum_i \ell_i N_i[c_i],
\end{equation}
with $\vecg{c}=(c_i)$ the particle numbers are $N_i[c_i] = \int_{\Omega} c_i\:\diff V$ and where $\vecg{\ell}=(\ell_i)$ are left zero-eigenvectors of the stoichiometric matrix $\tensg{\nu}= (\nu^+_{i\alpha}-\nu^-_{i\alpha})$. With chemostatting, we have
\begin{equation}
\ddt{L}[\vecg{c}] = \sum_y \int_{\Omega} \ell_y I_y\:\diff V
\end{equation}
with $\ell_y\neq 0$ for some external species index $y$ for any broken conservation law. Therefore, Eq.~(\ref{eq:generic_L_dot_chemostats}) holds and Eqs.~(\ref{eq:generic_Fs_w_y_p})-(\ref{eq:w_nc_w_driv_general}) apply. The application to the autocatalytic reaction network employed in Section \ref{sec:gel_example} is shown in Example 1 of Appendix \ref{app:reaction_network_example}. In particular, for uniform constant chemostatting the gel is passive when $\mu_3^\mathrm{c} = \mu_4^\mathrm{c}$ as captured by the monotonic decrease of the semi-grand free energy
\begin{equation}
F_\mathrm{s} = F - \mu_3^\mathrm{c} L_1, \label{eq:Fs_gel_example}
\end{equation}
where $F$ is given by Eqs.~(\ref{eq:F_gel})-(\ref{eq:S_tens}) and (\ref{eq:f_cm_example})-(\ref{eq:f_chem_example}) and with the broken conservation law
\begin{equation}
L_1[\vecg{c}] = \sum_{i=1}^4N_i[c_i] = \sum_{i=1}^4 \int_{\Omega} c_i\:\diff V.
\end{equation}
In Section \ref{sec:gel_example} the concentrations of the external species $c_3$ and $c_4$ are uniform and constant as explained in the main text. Then, Eq.~(\ref{eq:Fs_gel_example}) can be further simplified as 
\begin{equation}
F_\mathrm{s} = F - \mu_3^\mathrm{c}\int_{\Omega} (c_1+c_2)\:\diff V+\mathrm{const.}\label{eq:Fs_gel_simple}
\end{equation}
Both $F_\mrm{s}$ and $F$ are shown in Fig.~\ref{fig:gel_passive}.

\end{document}